\documentclass[11pt,a4paper]{article}
\usepackage[T1]{fontenc}
\usepackage[utf8]{inputenc}
\usepackage{lmodern}
\usepackage[margin=27mm]{geometry}
\usepackage{setspace}
\usepackage{graphicx,float}
\usepackage{amsmath,amssymb}
\usepackage{booktabs,tabularx}
\usepackage{placeins}
\usepackage{microtype}
\usepackage{needspace}
\usepackage[font=small,labelfont=bf,labelsep=period]{caption}
\usepackage[authoryear,round]{natbib}
\usepackage{xurl}
\usepackage[colorlinks=true,citecolor=blue,urlcolor=blue,linkcolor=black]{hyperref}
\title{\bfseries Energy neutrality is not climate neutrality:\\[3pt]how nutrient removal shapes emissions\\from sludge digestion and aeration control}
\author{Chenchen Zhou$^{\mathrm{a},1}$, Jos\'e Matias$^{\mathrm{a},*}$\\[8pt]
\small\begin{minipage}{0.97\textwidth}\raggedright
$^{\mathrm{a}}$Chemical and Biochemical Reactor Engineering and Safety (CREaS), Department of Chemical Engineering, KU Leuven, Jan Pieter de Nayerlaan 5, 2860 Sint-Katelijne-Waver, Belgium\\[3pt]
$^{*}$Corresponding author. E-mail address: jose.matias@kuleuven.be (J. Matias).\\
$^{1}$Present address: Department of Chemical Engineering, Norwegian University of Science and Technology (NTNU), 7491 Trondheim, Norway.
E-mail address: chenchen.zhou@ntnu.no (C. Zhou).
\end{minipage}}
\date{}
\hypersetup{pdftitle={Energy neutrality is not climate neutrality: how nutrient removal shapes emissions from sludge digestion and aeration control},pdfauthor={Chenchen Zhou and Jos\'e Matias},bookmarksnumbered=true}
\begin{document}
\maketitle

\begin{abstract}
\setstretch{1.05}
The revised EU Urban Wastewater Treatment Directive sets a national energy neutrality target for wastewater treatment by 2045, without increasing methane and nitrous oxide (N$_2$O) emissions. Anaerobic digestion with cogeneration and lower aeration reduce electricity purchases, but both change the organic carbon, iron and N$_2$O flows of nutrient removal.
Using Benchmark Simulation Model No.~2 driven by realistic dynamic influent, weather and power-grid data, we evaluate sludge routes, carbon dosing locations and aeration strategies across 24 simulations held to identical effluent criteria, isolating how biological and control mechanisms govern net operating emissions. Although digestion met annual energy demand, it raised operating emissions by 538\,t\,CO$_2$e per year in the reference case because nitrogen returned in dewatering liquor drove external carbon supply emissions far above avoided grid emissions. To generalize beyond the reference case, we derive analytical break-even thresholds showing that the preferred sludge route depends primarily on external carbon per kWh avoided, which places the break-even grid intensity at 0.16--0.46\,kg\,CO$_2$e\,kWh$^{-1}$, whereas aeration strategies depend on the N$_2$O emission factor. Tracing internal carbon and oxygen flows reveals that moving external carbon to the anoxic zone cuts emissions 4.5--10.5 times more than ammonium-based aeration control by bypassing phosphorus-accumulating organisms, at the cost of more iron precipitation, while lower aeration saves emissions mainly by reducing external carbon use, as less oxygen is recycled to the anoxic zone. Energy neutrality therefore does not guarantee lower emissions. The climate benefit of energy recovery depends on how plant-wide control coordinates carbon allocation, iron dosing and N$_2$O-aware aeration under effluent constraints.
\end{abstract}


\clearpage
\section{Introduction}
\label{sec:introduction}

The revised European Urban Wastewater Treatment Directive requires wastewater treatment plants (WWTPs) treating at least 10\,000 population equivalent to audit their energy use \citep{eu2024uwwtd}. By 2045, renewable energy generated by or on behalf of these plants must match their total annual energy use at national level. This energy neutrality target sits alongside the EU goal of balancing greenhouse gas (GHG) emissions and removals by 2050 \citep{eu2021climatelaw}. The Directive also requires monitoring of methane (CH$_4$) and nitrous oxide (N$_2$O) and states that measures to reach energy neutrality should not increase these emissions.

Plants usually approach this target by recovering energy from sludge through anaerobic digestion and by using less air for biological treatment. Both also change nutrient removal: lower aeration can increase N$_2$O emissions \citep{boiocchi2022impact}, and both change how much organic carbon a plant must buy for denitrification.

\begin{figure}[htbp]
\centering
\includegraphics[width=\textwidth]{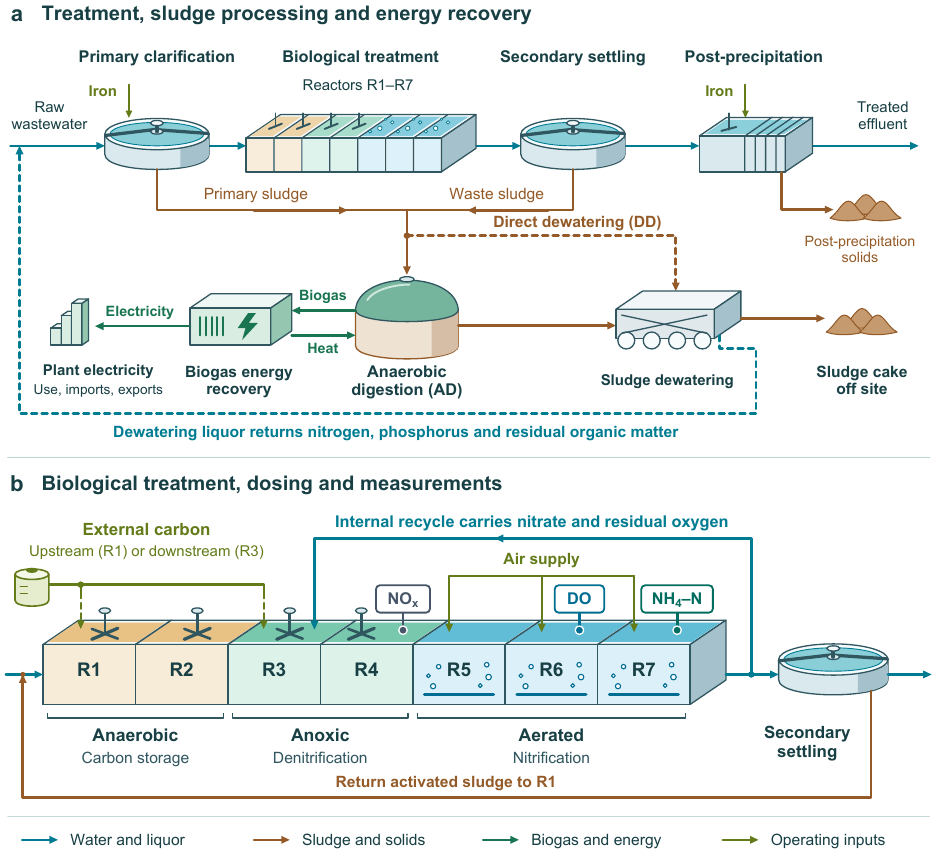}
\caption{Plant flows (a) and biological reactors R1--R7 (b). In each run, external carbon entered at either R1 (upstream) or R3 (downstream). The sensors measure nitrate plus nitrite (NO$_x$) in R4, dissolved oxygen (DO) in R6 and ammonium nitrogen (NH$_4$--N) in R7.}
\label{fig:treatment_energy_control}
\end{figure}

Two return flows link these measures to nutrient removal (Fig.~\ref{fig:treatment_energy_control}). Dewatering liquor carries nitrogen released during digestion back to the plant inlet. The internal recycle carries nitrate and residual oxygen from the aerated reactors back to the anoxic zone.

Sludge is either dewatered directly without energy recovery (direct dewatering, DD) or digested anaerobically before dewatering (AD) \citep{nopens2010bsm2}. Digestion converts part of the organic matter into biogas but releases nitrogen and phosphorus bound in the sludge, and the dewatering liquor returns them to the water line \citep{floresalsina2025supernatants}. The plant gains an energy source but must remove part of the same nitrogen again. Where the influent supplies too little readily biodegradable carbon for denitrification, this extra nitrogen must be met with a purchased substrate (external carbon).

Aeration determines how much oxygen enters the internal recycle. Heterotrophs in the anoxic zone consume this oxygen before they reduce nitrate, using carbon that would otherwise serve denitrification \citep{epa2010nutrient}. Lowering the dissolved oxygen (DO) setpoint saves electricity \citep{pasini2021do} but risks incomplete nitrification. Ammonium-based aeration control (ABAC) raises the setpoint only when measured ammonium increases \citep{rieger2014ammonia}.
\Needspace{5\baselineskip}
The dosing point decides which organisms reach the external carbon first. In the anaerobic zone, phosphorus-accumulating organisms (PAOs) can store it and use it later for phosphate uptake \citep{solon2017phosphorus}. In the anoxic zone, denitrifiers receive it directly, which may lower the dose needed for nitrogen removal but shift phosphorus removal towards iron salts.

Two bodies of work address the climate effect of these choices. Carbon footprint inventories and life-cycle assessments attribute emissions to their sources and compare plants or sludge management options \citep{gustavsson2013carbon,maktabifard2020energy}. Across six Polish plants, moving towards energy neutrality was associated with a larger total footprint, and direct emissions dominated at plants that recovered energy from biogas \citep{maktabifard2020energy}. These assessments take chemical use as an observed or fixed input. A life-cycle assessment of sludge management options, for example, assumed that the returned liquor was treated with the same removal efficiency as the influent, so its treatment did not depend on the sludge route \citep{yoshida2018sludge}.

Plant-wide models capture these responses. The Benchmark Simulation Model No.~2 (BSM2) links wastewater and sludge treatment \citep{nopens2010bsm2}, and extensions add phosphorus, sulfur and iron transformations \citep{solon2017phosphorus} and GHG emissions \citep{floresalsina2014balancing}. Model studies have shown that effluent quality, cost and emissions respond differently to the same change \citep{sweetapple2014multiobjective}, that controlling nitrogen intermediates can cut N$_2$O at the cost of more aeration \citep{solis2022plantwide}, and that changes in returned nutrient loads propagate through the plant \citep{floresalsina2025supernatants}. In an industrial plant, greater anaerobic carbon recovery lowered the carbon-to-nitrogen ratio and raised N$_2$O emissions, so that energy self-sufficiency coexisted with higher emissions \citep{lei2026netzero}. That energy recovery can raise emissions is therefore known. Less clear is which emissions change when an operating decision is made: an inventory shows which sources are largest, not which changes decide between two options. In particular, it remains unclear how much the additional demand for external carbon contributes, and how far operating and control choices can shift the conditions under which energy recovery and lower aeration reduce emissions.

This study determines when energy recovery and aeration savings reduce the net operating emissions of a nutrient-removal plant, covering direct N$_2$O releases, grid electricity purchases and the supply of external carbon and iron salts. Extending earlier inventories and plant-wide assessments that either hold chemical efficiency fixed or trade effluent quality against emissions, we evaluate anaerobic digestion with cogeneration, direct dewatering, carbon dosing points and aeration strategies under identical regulatory effluent criteria using Benchmark Simulation Model No.~2 driven by realistic dynamic influent, weather and power-grid data. First, we isolate and quantify the carbon-dosing bottleneck of energy recovery, decomposing operating emission differences by source and tracing internal oxygen carryover and substrate competition between phosphorus-accumulating organisms and denitrifying heterotrophs. Second, we derive analytical break-even equations for grid carbon intensity, external carbon supply and N$_2$O emission factors, providing a generalizable rule to determine where strategy rankings reverse across different power grids, wastewater compositions and sludge-disposal boundaries. Third, we establish how operational levers and feedback structures govern these trade-offs, comparing carbon dosing location against ammonium-based aeration control, separating compliance-securing loops from resource-saving ones, and identifying the manipulated variables and constraints a plant-wide controller would need.

\section{Materials and methods}
\label{sec:methods}

\subsection{Study design and comparisons}
\label{sec:comparisons}

We ran 24 simulations of a benchmark municipal plant driven by high-resolution weather and power-grid records from Flanders, Belgium, and by influent generated from local rainfall and pollutant-load data. This regional dataset provides realistic sub-hourly dynamics and a low-carbon electricity mix, while the analytical break-even equations extend the results to other grids and influent compositions. 

To test how the organic carbon already in the wastewater affects each comparison, we varied the acetate concentration. Most comparisons used the original influent and an acetate-enriched influent. We call carbon addition to the first anaerobic reactor (R1) \emph{upstream dosing} and addition to the first anoxic reactor (R3) \emph{downstream dosing}.
\Needspace{6\baselineskip}
The reference DO setpoint was 2.0\,mg\,O$_2$\,L$^{-1}$, as in BSM2 \citep{nopens2010bsm2}. We call the original influent with upstream dosing and a fixed DO setpoint of 2.0 the \emph{reference case}, for either sludge route. With ABAC, the ammonium concentration in the last aerated reactor determined the setpoint within a range of 1.5--2.7\,mg\,O$_2$\,L$^{-1}$. Table~\ref{tab:questions} summarizes the comparisons. Supplementary Information (SI) Table~S1 lists the individual runs.

\begin{table}[!htbp]
\centering\small
\caption{Operating decisions tested in the 24 simulations. Some runs contribute to several comparisons.}
\label{tab:questions}
\setlength{\tabcolsep}{4pt}\renewcommand{\arraystretch}{1.09}
\begin{tabularx}{\linewidth}{@{}>{\raggedright\arraybackslash}p{4.25cm}>{\raggedright\arraybackslash}p{4.55cm}>{\raggedright\arraybackslash}X@{}}
\toprule
Question & What changed? & What stayed the same?\\
\midrule
Does digestion lower operating emissions? & Digestion before dewatering (AD) versus direct dewatering (DD) & Influent, dosing point and aeration strategy within each pair$^{a}$\\
\addlinespace
How does the dosing point affect carbon and iron use? & Upstream dosing (R1) versus downstream dosing (R3) & Sludge route, influent and fixed DO setpoint of 2.0\\
\addlinespace
How does lowering aeration affect carbon use and emissions? & DO setpoint lowered from 2.2 to 2.0 at five influent acetate levels & AD, upstream dosing and the same influent within each pair\\
\addlinespace
Can ABAC limit ammonium peaks while retaining the savings? & ABAC versus a fixed DO setpoint of 2.0 or 1.5 & AD, upstream dosing and the same influent within each pair\\
\bottomrule
\end{tabularx}
\par\smallskip{\footnotesize\raggedright DO setpoints are in mg\,O$_2$\,L$^{-1}$. $^{a}$At a fixed DO setpoint of 2.0, we compared AD and DD for both influents at both dosing points (four pairs). At 2.2 and under ABAC, we compared the routes only with upstream dosing.\par}

\end{table}

The DO setpoint was lowered from 2.2 to the reference of 2.0\,mg\,O$_2$\,L$^{-1}$ at five acetate levels to see whether more carbon in the wastewater reduced the benefit of a modest change in aeration. We then compared ABAC with the reference and with a lower fixed setpoint of 1.5. The latter performed best among six fixed setpoints in preliminary emissions tests (SI, Section~S4). This comparison shows whether ABAC can limit ammonium peaks while retaining the savings from lower aeration.

\subsection{Plant-wide model and regional inputs}
\label{sec:plant_model}

The original BSM2 links wastewater treatment and sludge processing \citep{nopens2010bsm2}. Its activated sludge model describes carbon and nitrogen removal. To quantify the emissions associated with both nitrogen and phosphorus removal, we combined the phosphorus--sulfur--iron extension of BSM2 \citep{solon2017phosphorus} with its greenhouse gas extension \citep{floresalsina2014balancing} and resolved nitrogen intermediates and N$_2$O formation as in \citet{solis2022plantwide} (Table~\ref{tab:model}).

The water line uses the seven-reactor anaerobic--anoxic--oxic (A$^2$/O) layout of \citet{solis2022plantwide}. Two anaerobic reactors (R1--R2) precede the two anoxic (R3--R4) and three aerated reactors (R5--R7) of the original layout (Fig.~\ref{fig:treatment_energy_control}b and SI, Table~S2). The internal recycle carries nitrate and residual oxygen from R7 to R3. Return sludge enters R1 from the secondary settler and can carry nitrate into the nominally anaerobic zone.

Upstream dosing served as the reference because it allows PAOs to store some of the external carbon for phosphorus uptake. With downstream dosing, the carbon enters R3 together with nitrate from the internal recycle. R3 corresponds to the first anoxic reactor in the original five-reactor benchmark (SI, Section~S4.2).

\begin{table}[!htbp]
\centering\small
\caption{Model components and regional inputs used in the comparisons.}
\label{tab:model}
\setlength{\tabcolsep}{4pt}
\begin{tabularx}{\textwidth}{@{}>{\raggedright\arraybackslash}p{3.7cm}>{\raggedright\arraybackslash}p{5.0cm}>{\raggedright\arraybackslash}X@{}}
\toprule
Component & Model or data source & Role in this study \\
\midrule[2pt]
\multicolumn{3}{@{}c@{}}{\emph{Water line: nutrient removal and N$_2$O}} \\\midrule[0.1pt]
Plant layout and evaluation & BSM2 \citep{nopens2010bsm2} with the A$^2$/O layout of \citet{solis2022plantwide} & Seven reactors in three zones (Fig.~\ref{fig:treatment_energy_control}b), a secondary settler and a storm tank \\\midrule[0.1pt]
Biological nutrient removal & ASM2d \citep{henze1999asm2d} & Tracks how microbes use organic carbon for nitrogen and phosphorus removal \\\midrule[0.1pt]
Chemical phosphorus removal & P--S--Fe model \citep{solon2017phosphorus} & Iron binds phosphate at primary clarification, where it also enhances particle removal, and after biological treatment \\\midrule[0.25pt]
Nitrogen intermediates and N$_2$O & BSM2 greenhouse gas model \citep{floresalsina2014balancing} with the pathways of \citet{solis2022plantwide} & Resolves nitrogen intermediates to estimate direct N$_2$O emissions \\
\midrule[2pt]
\multicolumn{3}{@{}c@{}}{\emph{Sludge line and energy recovery}} \\\midrule[0.1pt]
Digestion and sludge interfaces & ADM1 \citep{batstone2002adm1} with P--S--Fe reactions and sludge interfaces (SI, Section~S2.1) & Tracks nutrients released during digestion and returned in dewatering liquor \\\midrule[0.1pt]
Digester heat balance & Heat losses and reaction heat (SI, Section~S2.3) & Calculates the heat required to maintain 35\,$^\circ$C \\\midrule[0.1pt]
Energy equipment & BSM2 energy model (SI, Section~S2.3) & Matches CHP and boiler output to electricity and heat demand using gas and heat storage \\
\midrule[2pt]
\multicolumn{3}{@{}c@{}}{\emph{Regional inputs (Flanders, Belgium)}} \\\midrule[0.1pt]
Influent & BSM2 influent generator adapted to ASM2d (SI, Section~S3) & Local rainfall forcing and loads scaled to Flemish plants \citep{vmm2026loads} \\\midrule[0.1pt]
Wastewater temperature & Air temperature and rainfall (SI, Section~S3) & Smoothed air temperature with rainfall cooling \\\midrule[0.1pt]
Grid intensity & Belgian generation by fuel \citep{elia2026ods201} & Production mix every 15 minutes with life-cycle factors by technology (SI, Section~S5) \\
\bottomrule[2pt]
\end{tabularx}
\par\smallskip{\footnotesize\raggedright ASM2d, Activated Sludge Model No.~2d; ADM1, Anaerobic Digestion Model No.~1; P--S--Fe, phosphorus--sulfur--iron; CHP, combined heat and power. SI, Sections~S2, S3 and S5 give the equations and data. Fig.~S1 shows the complete layout.\par}
\end{table}

Ammonia oxidation and denitrification capacities were matched to those of Activated Sludge Model No.~2d (ASM2d), and the N$_2$O pathway constants of \citet{lei2025aerationcarbon} were retained. Only the aerated reactors release N$_2$O and nitric oxide in the model, through gas transfer that varies with aeration (SI, Section~S2).

Both sludge routes use the same particulate capture fraction and solids concentration in dewatered sludge. Both return the separated liquid without further treatment. We tracked heat and electricity supply and demand every five minutes because an annual energy surplus can coexist with electricity purchases during periods of low generation.

Three inputs were adapted to Flanders: wastewater flow and composition, wastewater temperature and grid intensity (Table~\ref{tab:model}). We used local rainfall and public data on pollutant loads at Flemish plants to simulate daily, weekly and seasonal changes in wastewater flow and composition. We estimated wastewater temperature from air temperature and rainfall (SI, Section~S3). The original influent averaged 20\,000\,m$^3$\,d$^{-1}$. Flow-weighted concentrations were 674\,mg\,L$^{-1}$ chemical oxygen demand (COD), 56.0\,mg\,L$^{-1}$ total nitrogen (TN), 10.6\,mg\,L$^{-1}$ total phosphorus (TP) and 27.1\,mg\,L$^{-1}$ ammonium.

To test whether carbon in the wastewater could replace purchased carbon, we varied only the influent acetate concentration. The enriched influent contained 2.76 times as much acetate as the original, increasing mean COD by 7.0\%. SI Section~S3 explains how we chose this concentration and lists all five levels tested.

All components run in bsm2e, a plant-wide simulator we developed in Python, in which the water line, sludge line, heat balance and energy dispatch advance together at five-minute steps. Returned liquor, chemical doses and electricity purchases therefore respond to the same disturbances and controller actions. The process models are written in CasADi \citep{andersson2019casadi}. We simulated each plant from 1 January 2023 through 31 August 2024 (evaluation periods in SI, Table~S3).
\subsection{Feedback control and aeration strategies}
\label{sec:nutrient_control}

We designed the regulatory layer (Table~\ref{tab:control}) so that all 24 runs met the same effluent criteria without retuning, keeping the benchmark loops where they existed.

\begin{table}[!htbp]
\centering\small
\caption{Regulatory control loops, identical in all 24 simulations.}
\label{tab:control}
\setlength{\tabcolsep}{4pt}
\begin{tabularx}{\textwidth}{@{}>{\raggedright\arraybackslash}p{2.6cm}>{\raggedright\arraybackslash}p{3.8cm}>{\raggedright\arraybackslash}p{3.4cm}>{\raggedright\arraybackslash}X@{}}
\toprule
Purpose & Manipulated variable & Measured variable & Target or rule \\
\midrule
Nitrogen removal & External carbon dose (R1 or R3) & Effluent TN & PI, 10\,mg\,N\,L$^{-1}$ \\
 & Internal recycle flow & NO$_x$ in R4 & PI, 4\,mg\,N\,L$^{-1}$ \\
\addlinespace
Phosphorus removal & Iron dose, primary clarification & Orthophosphate load & Feedforward, Fe:P 1.3\,mol\,mol$^{-1}$, 50--250\,kg\,Fe\,d$^{-1}$ \\
 & Iron dose, post-precipitation & Phosphate load and effluent TP & Feedforward with PI correction, 0.7\,mg\,P\,L$^{-1}$ \\
\addlinespace
Sludge solids & Return sludge flow & Solids fraction in the settler & PI, 0.115 \\
 & Waste sludge flow & Solids inventory & PI, 65.5\,t TSS \\
\addlinespace
Aeration & $K_La$ in R5--R7 & DO in R6 & PI, fixed setpoint or set by ABAC \\
 & DO setpoint (ABAC) & NH$_4$--N in R7 & Eq.~(\ref{eq:nh4_do}), 1.5--2.7\,mg\,O$_2$\,L$^{-1}$ \\
\bottomrule
\end{tabularx}
\par\smallskip{\footnotesize\raggedright PI, proportional--integral. The DO loop follows BSM2 \citep{nopens2010bsm2}, the internal-recycle loop BSM2-GHG \citep{floresalsina2014balancing} and the ammonium cascade \citet{rieger2014ammonia}. Gains, time constants and bounds are given in SI, Table~S4.\par}
\end{table}

In each run, the entire external carbon dose entered at one dosing point. Because the primary iron dose never fell below 50\,kg\,Fe\,d$^{-1}$, primary clarification operated with chemically enhanced particle removal throughout every run, so less particulate organic matter reached the biological reactors (SI, Section~S4.3). After biological treatment, the TP feedback let chemical precipitation compensate for changes in biological phosphorus removal.

\begin{figure}[!htbp]
\centering
\includegraphics[width=\textwidth]{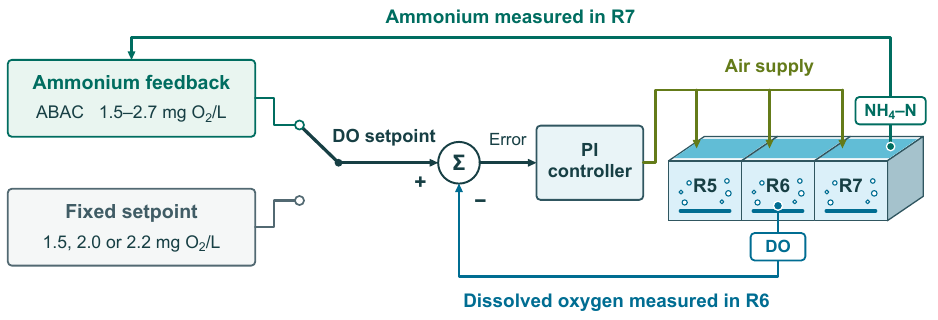}
\caption{Aeration control structure. Both strategies use the same DO feedback loop; the switch selects a fixed setpoint or one adjusted by ammonium feedback (ABAC, shown).}
\label{fig:control_structure}
\end{figure}

Both aeration strategies used the same PI controller (Fig.~\ref{fig:control_structure}). It compared the DO setpoint with the measured concentration in R6 and adjusted the air supply to R5--R7. In the model, this changed the oxygen transfer coefficient ($K_La$) in each aerated reactor.

With a fixed DO setpoint, the setpoint stayed at 1.5, 2.0 or 2.2\,mg\,O$_2$\,L$^{-1}$ throughout the run, and the controller varied the air supply to hold DO in R6 at that value. Figures and tables label these runs fixed 1.5, fixed 2.0 and fixed 2.2. Under ABAC, the setpoint itself varied: at each step $k$ it depended on ammonium in R7 according to
\begin{equation}
 r_{\mathrm{DO},k}=\operatorname{sat}_{[1.5,\,2.7]}
 \left[2.0+K_N\left(\widetilde S_{\mathrm{NH_4},7,k}-0.8\right)\right],
 \qquad K_N=1.0,
 \label{eq:nh4_do}
\end{equation}
where $\widetilde S_{\mathrm{NH_4},7,k}$ averages the current and one-day filtered ammonium readings (mg\,N\,L$^{-1}$). The setpoint rises above 2.0\,mg\,O$_2$\,L$^{-1}$ when this average exceeds 0.8\,mg\,N\,L$^{-1}$. The gain $K_N$ is in mg\,O$_2$ per mg\,N. The function $\operatorname{sat}$ limits the setpoint to 1.5--2.7\,mg\,O$_2$\,L$^{-1}$ (SI, Section~S4).

To see what each feedback loop contributes, we replaced one loop at a time with a constant action in 14-day tests of AD at a fixed DO setpoint of 2.0. Each constant was the loop's mean action in a separate period. Each test started from a plant state saved on day 239 or 395 (SI, Section~S12.1).

\subsection{Performance assessment}
\label{sec:assessment}

\subsubsection{Effluent quality and evaluation periods}
\label{sec:assessment_compliance}

Following the BSM2 convention, the final 52 weeks of each 609-day run were evaluated \citep{nopens2010bsm2}. Unless stated otherwise, annual quantities are totals over these 364 days ($245\leq t<609$).

The first 28 days were examined separately because solids accumulated during startup.
To assess sensitivity to the evaluation period, all 581 days after startup and the full 609 days were also analyzed (SI, Table~S3).

Table~\ref{tab:criteria} distinguishes daily tests from tests over the entire evaluation period. We compared each flow-weighted daily mean with its threshold. For each longer-term test, either the flow-weighted mean concentration or the removal percentage could satisfy the criterion. We applied both types of test to the final 52 weeks and to the period after startup.

We drew the secondary treatment values and the long-term TN and TP criteria from the revised Directive for plants serving at least 10\,000 but fewer than 150\,000 population equivalent (PE) in eutrophication-sensitive areas \citep{eu2024uwwtd}. We used the benchmark ammonium threshold \citep{solon2017phosphorus} but applied it to daily means. Five-minute maxima describe short peaks and do not determine whether a day passes.

\begin{table}[!htbp]
\centering\small
\caption{Effluent criteria used in the simulations.}
\label{tab:criteria}
\begin{tabular}{@{}lcc@{}}
\toprule
 & Daily threshold & Period mean \\
Parameter & (mg\,L$^{-1}$) & (mg\,L$^{-1}$) or minimum removal \\
\midrule
BOD$_5$ & 25 & 25 or 70--90\% \\
COD & 125 & 125 or 75\% \\
TSS & 35 & 35 or 90\% \\
NH$_4$--N & 4$^{a}$ & -- \\
TN & -- & 10 or 80\% \\
TP & -- & 0.7 or 87.5\% \\
\bottomrule
\end{tabular}
\par\smallskip{\footnotesize\raggedright $^{a}$Benchmark effluent limit \citep{solon2017phosphorus}; other values are from the revised Directive \citep{eu2024uwwtd}. BOD$_5$, five-day biochemical oxygen demand; TSS, total suspended solids.\par}
\end{table}

\subsubsection{Energy and greenhouse gas accounting}
\label{sec:assessment_ghg}

Electricity demand, combined heat and power (CHP) generation, grid purchases and exports were tracked separately. We counted emissions from grid purchases and tested credits for exports separately. We calculated aeration energy from $K_La$ using the BSM2 expression \citep{nopens2010bsm2}.

Operating emissions comprise direct gas releases, purchased electricity and the supply of external carbon and iron salts, whereas off-site sludge treatment was assessed separately. For iron salts, two production routes $s$ were considered, recovery from steel pickling acid (PA) and production from primary iron oxide (IO).
Operating emissions in kg carbon dioxide equivalents (CO$_2$e) are
\begin{align}
 G_{\mathrm{op}}^{s}={}&267M_{\mathrm{N_2O}}+25.3M_{\mathrm{CH_4}}
 +\sum_{k\in W}\gamma_kE_{\mathrm{imp},k}\Delta t \nonumber\\
 &+\frac{1.54}{1.5}M_C+e_{\mathrm{Fe}}^{s}M_{\mathrm{Fe}},
 \label{eq:GHG_operating_subtotal}
\end{align}
\noindent The terms cover N$_2$O and CH$_4$ released during treatment, grid purchases $E_{\mathrm{imp},k}$ valued at the intensity $\gamma_k$ of each quarter hour, the external carbon dose $M_C$ (kg COD) and the iron dose $M_{\mathrm{Fe}}$ (kg Fe) (SI, Section~S5). The factor $e_{\mathrm{Fe}}^{s}$ depends on how the iron salt was produced \citep{incopa2014coagulants}.

Direct gas emissions use corrected 100-year global warming potentials \citep{ipcc2025errata}. $M_{\mathrm{CH_4}}=0$, because flare slip is taken as zero and fugitive losses from the digester, gas storage, and CHP unit are not included.

The external carbon dose was expressed in COD units to compare compounds with different oxygen demands.
While the reactor model uses acetate, supply-chain emissions were estimated from the production and transport of methanol supplying the same COD.
Each kg of methanol supplies 1.5\,kg\,COD, so 1.54\,kg\,CO$_2$e per kg of methanol corresponds to 1.03\,kg\,CO$_2$e per kg COD \citep[see also SI, Table~S5]{shahabadi2008thesis}.
No supply-chain emissions were assigned to acetate already in the wastewater.

Both iron production factors were applied to the same simulated doses.
Single estimates use PA (0.978\,kg\,CO$_2$e per kg Fe), and the SI also reports results for IO (2.86\,kg\,CO$_2$e per kg Fe).

Off-site emissions were estimated separately for dewatered sludge (cake) using the simulated mass of suspended solids, $M_{\mathrm{cake}}$ (kg), as its dry mass.
For both routes, this mass was multiplied by 0.322\,kg\,CO$_2$e per kg of dry solids to cover incineration, fuel use and transport \citep[see also SI, Section~S5]{tonini2019phosphorus}, excluding disposal of solids from chemical precipitation after biological treatment.

\subsubsection{Break-even and sensitivity analysis}
\label{sec:assessment_sensitivity}

A break-even value is the point at which the two alternatives have equal operating emissions. We varied the emission factors while keeping the simulated flows and control actions fixed (SI, Section~S10).

\textit{Sludge routes.} To determine how carbon-intensive grid electricity must be for the savings from AD to offset its extra emissions, let $\Delta$ denote AD minus DD and $e$ the supply emissions per kg COD of purchased carbon. With no modeled methane losses, the break-even grid intensity is
\begin{equation}
 g^\ast(e)=\frac{e\,\Delta M_C+\Delta G_{\mathrm{Fe}}^{s}+\Delta G_{\mathrm{N_2O}}}
 {E_{\mathrm{imp}}^{\mathrm{DD}}-E_{\mathrm{imp}}^{\mathrm{AD}}}.
 \label{eq:grid_threshold}
\end{equation}
The numerator sums the changes in emissions from carbon supply, iron supply and N$_2$O. The denominator, $E_{\mathrm{av}}=E_{\mathrm{imp}}^{\mathrm{DD}}-E_{\mathrm{imp}}^{\mathrm{AD}}$, is the grid purchase that digestion avoids (kWh). Digestion increased total electricity use, so $E_{\mathrm{av}}$ is not an electricity saving. Above this constant grid intensity, AD emits less. Dividing each term by $E_{\mathrm{av}}$ expresses $g^\ast$ as the sum of three contributions per kWh of avoided purchases: carbon supply $e\,\Delta M_C/E_{\mathrm{av}}$, iron supply $\Delta G_{\mathrm{Fe}}^{s}/E_{\mathrm{av}}$ and direct emissions $\Delta G_{\mathrm{N_2O}}/E_{\mathrm{av}}$. To test how far this decomposition depends on the simulated N$_2$O level, we found the factor by which N$_2$O emissions of both routes would have to increase for the N$_2$O contribution to equal the carbon contribution. We also solved for the break-even carbon supply factor using the actual timing of purchases and the time-varying Belgian grid intensity.

\textit{Aeration strategies.} We multiplied the simulated N$_2$O emissions of both strategies by the same factor $n$. For a difference between strategies, the break-even multiplier and its equivalent reference emission factor are
\begin{equation}
 n^\ast=-\frac{\Delta G_{\mathrm{other}}}{\Delta G_{\mathrm{N_2O}}},\qquad
 \mathrm{EF}_{\mathrm{ref}}^\ast=n^\ast\,\mathrm{EF}_{\mathrm{ref}} .
 \label{eq:n2o_threshold}
\end{equation}
Here $\Delta G_{\mathrm{other}}$ includes all operating emissions except N$_2$O. For each influent, $\mathrm{EF}_{\mathrm{ref}}$ is the percentage of influent nitrogen emitted as N$_2$O-N in AD at a fixed DO setpoint of 2.0 with upstream dosing.

\textit{Differences in nutrient removal.} To compare routes at equal effluent concentrations, we priced a TN gap with the stoichiometric minimum carbon requirement, a lower bound, and a TP gap with the equivalent post-precipitation Fe dose (SI, Section~S7.3).

\subsubsection{Carbon use in the biological reactors}

For each combination of influent and dosing point in AD at a fixed DO setpoint of 2.0, we tracked how much carbon PAOs stored as polyhydroxyalkanoate (PHA) and how much polyphosphate they formed. We also calculated nitrogen gas production by PAOs and other denitrifying bacteria. PHA storage includes carbon from both the wastewater and the external dose (SI, Section~S7.2).

We also summed the oxygen carried back to the anoxic zone and recalculated daily carbon uptake with only the local DO changed (SI, Section~S8).

\FloatBarrier

\section{Results}
\label{sec:results}

All 24 simulations met the treatment criteria in the final 52 weeks and the period after startup (Table~\ref{tab:criteria}). Daily exceedances occurred only for ammonium during startup (SI, Table~S6). Even so, five-minute ammonium peaks exceeded 4\,mg\,N\,L$^{-1}$ in every run during the final 52 weeks (SI, Table~S7). In the main evaluation period, mean TN ranged from 7.32 to 9.92\,mg\,N\,L$^{-1}$ and mean TP from 0.356 to 0.623\,mg\,P\,L$^{-1}$.

\subsection{Digestion reduces grid purchases but raises emissions from carbon dosing}
\label{sec:route_results}

\begin{figure}[htbp]
\centering
\includegraphics[width=\textwidth]{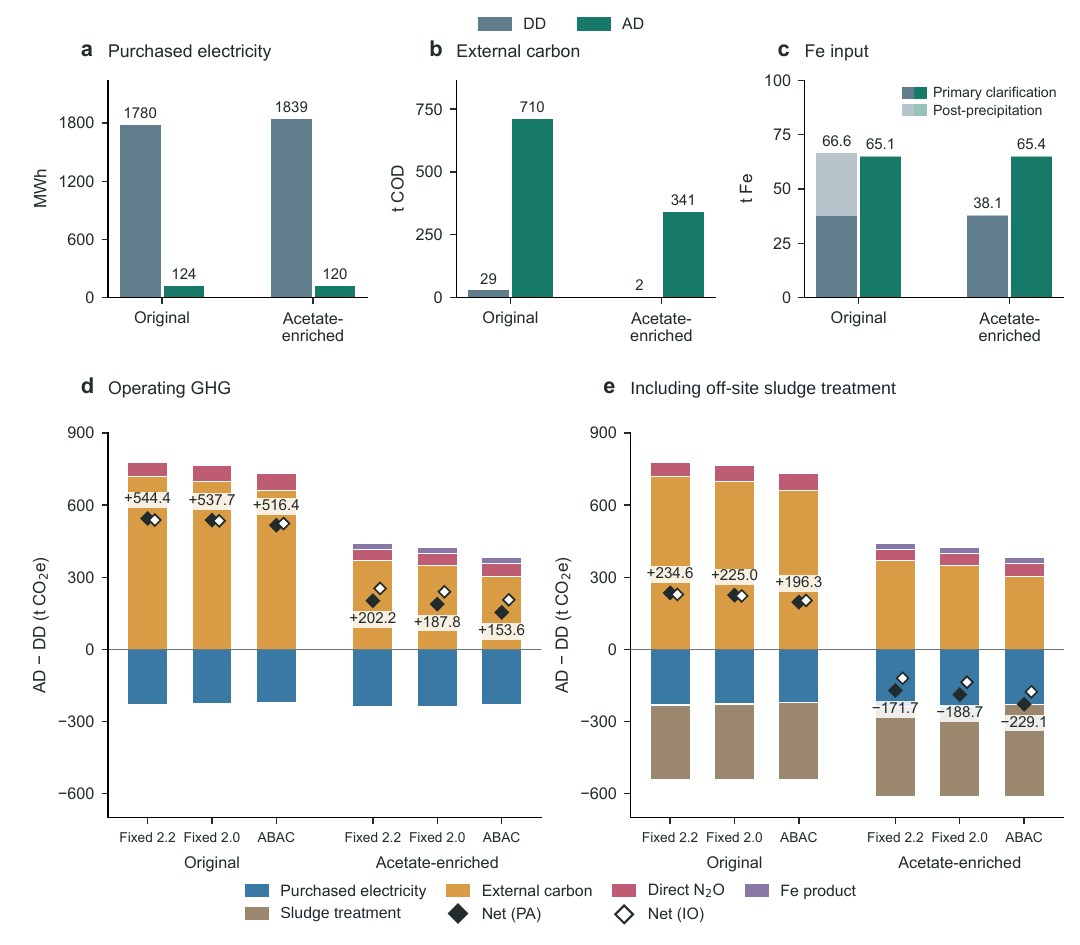}
\caption{Digestion versus direct dewatering with upstream dosing (R1). Panels (a--c) show plant totals at a fixed DO setpoint of 2.0\,mg\,O$_2$\,L$^{-1}$. Diamonds show AD minus DD emissions before (d) and after (e) adding off-site sludge treatment. Positive values favor DD. PA and IO denote iron production routes.}
\label{fig:route_ghg}
\end{figure}

Digestion achieved annual energy self-sufficiency but did not remove the need for grid electricity. In the reference case, the AD plant generated 2533\,MWh of electricity against a demand of 2296\,MWh. Biogas also supplied all the heat required for digestion. This surplus held even though AD used 516\,MWh more electricity than DD. Aeration accounted for about half of that difference. Generation and demand did not always coincide, so the plant supplied 94.6\% of its electricity use on site and still bought 124\,MWh from the grid, compared with 1780\,MWh for DD (Fig.~\ref{fig:route_ghg}a).

Despite this reduction in grid purchases, AD increased operating emissions by 538\,t\,CO$_2$e relative to DD. The increase arose from the carbon required to remove the returned nitrogen. The additional external carbon accounted for 699\,t\,CO$_2$e, more than three times the 228\,t\,CO$_2$e avoided through lower grid purchases. Direct N$_2$O emissions added a further 68\,t\,CO$_2$e, while the change in Fe contributed little (Fig.~\ref{fig:route_ghg}d). Carbon supply made up 79\% of the operating emissions of AD but only 8\% of those of DD. In AD, N$_2$O emissions corresponded to 0.067\% of influent nitrogen, well below the IPCC default of 1.6\% \citep{ipcc2019refinement}. Section~\ref{sec:discussion_control_roles} examines how this level affects the comparison.

\begin{figure}[htbp]
\centering
\includegraphics[width=\textwidth]{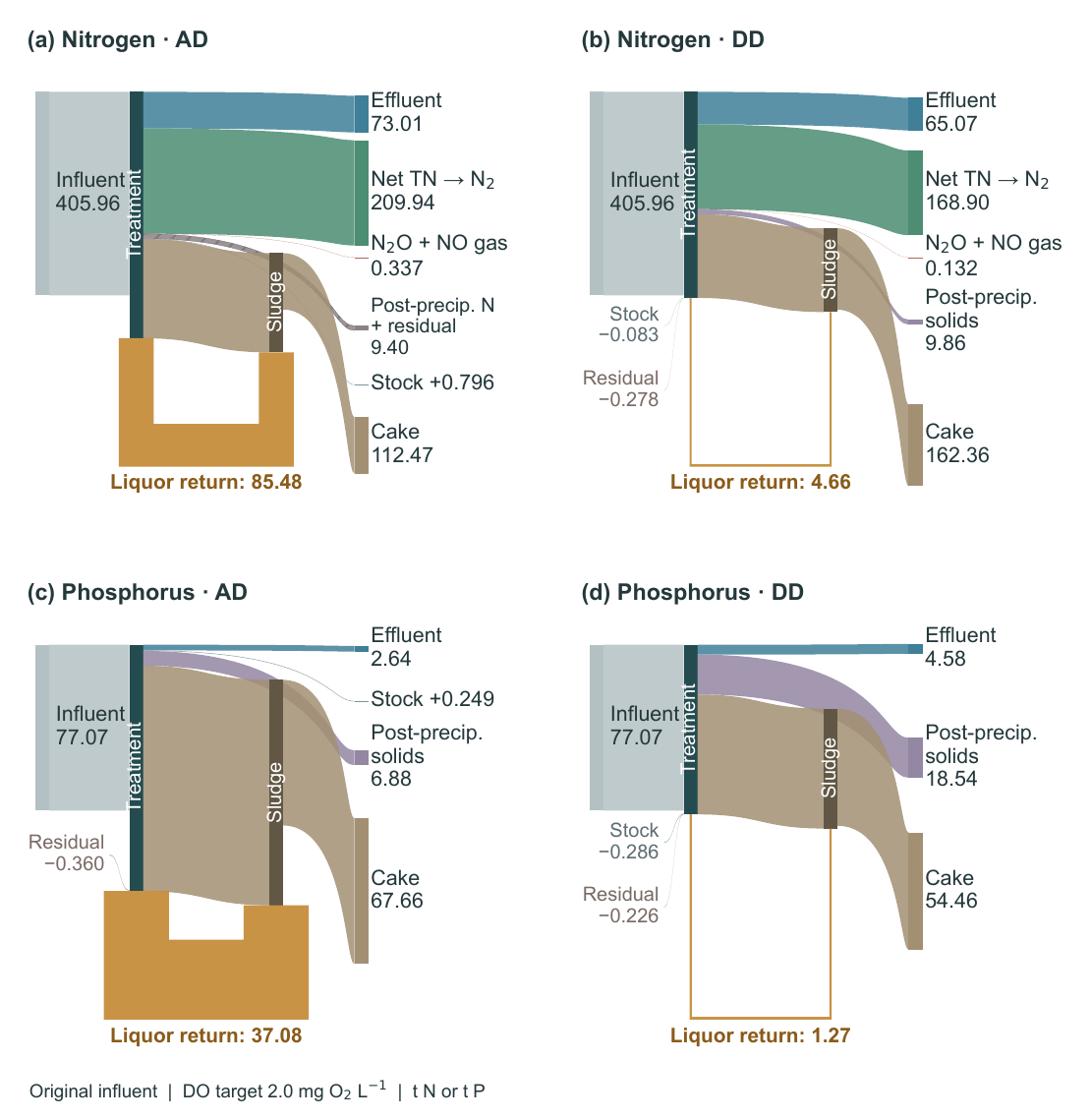}
\caption{Nitrogen and phosphorus flows in the reference case (original influent, upstream dosing, fixed DO setpoint of 2.0\,mg\,O$_2$\,L$^{-1}$). Lower loops show loads returned in dewatering liquor. Stock denotes the 52-week change in inventory.}
\label{fig:nutrient_flows}
\end{figure}

\Needspace{7\baselineskip}
Digestion returned an additional 80.8\,t\,N to the water line. Dewatering liquor carried 85.5\,t\,N back to the AD plant, including 83.2\,t as ammonium, compared with 4.7\,t of total N in DD (Fig.~\ref{fig:nutrient_flows}a,b). The TN controller responded by increasing the external carbon dose from 29 to 710\,t\,COD (Fig.~\ref{fig:route_ghg}b), about 8.4\,kg\,COD per kg of additional returned nitrogen (SI, Section~S7.3). More phosphorus also returned with AD, but the total Fe dose changed little. Nearly all Fe was added in primary clarification, while post-precipitation Fe fell from 29.0 to 0.07\,t (Figs.~\ref{fig:route_ghg}c and \ref{fig:nutrient_flows}c,d).

\Needspace{9\baselineskip}
With upstream dosing and acetate-enriched influent, the extra carbon dose required by AD relative to DD fell by half, and the operating emissions gap narrowed to 188\,t\,CO$_2$e. AD also emitted more at a fixed DO setpoint of 2.2 and under ABAC for both influents, with the smallest difference under ABAC (Fig.~\ref{fig:route_ghg}d and SI, Table~S8). AD left less sludge for disposal, so applying the same off-site treatment factor per tonne of dry sludge reduced the gap and, with enriched influent, reversed it under all three aeration strategies (Fig.~\ref{fig:route_ghg}e).
\FloatBarrier

Matching effluent concentrations would widen the gap. With the original influent, lowering mean effluent TN in AD from 9.90 to the DD value of 8.83\,mg\,N\,L$^{-1}$ would add at least 62\,t\,CO$_2$e. Matching the lower TP concentration of AD would add only 4.7\,t\,CO$_2$e to DD through extra Fe use.

\FloatBarrier
\Needspace{10\baselineskip}
\subsection{More acetate in the wastewater reduces the external dose}
\label{sec:carbon_process}

Purchased carbon accounted for most of the emissions gap. We evaluated how much of the external dose the acetate in the wastewater could replace. Starting from AD in the reference case, enriching the influent supplied an additional 339\,t\,COD, while the TN controller cut the external dose by 368\,t\,COD (Fig.~\ref{fig:route_ghg}b). Together, the wastewater and the external dose supplied about 29\,t\,COD less than before. Yet the ammonium load returned from dewatering fell only from 83.2 to 82.4\,t\,N, and net nitrogen gas formation changed by less than 1\,t\,N (SI, Table~S9).

\begin{figure}[htbp]
\centering
\includegraphics[width=\textwidth]{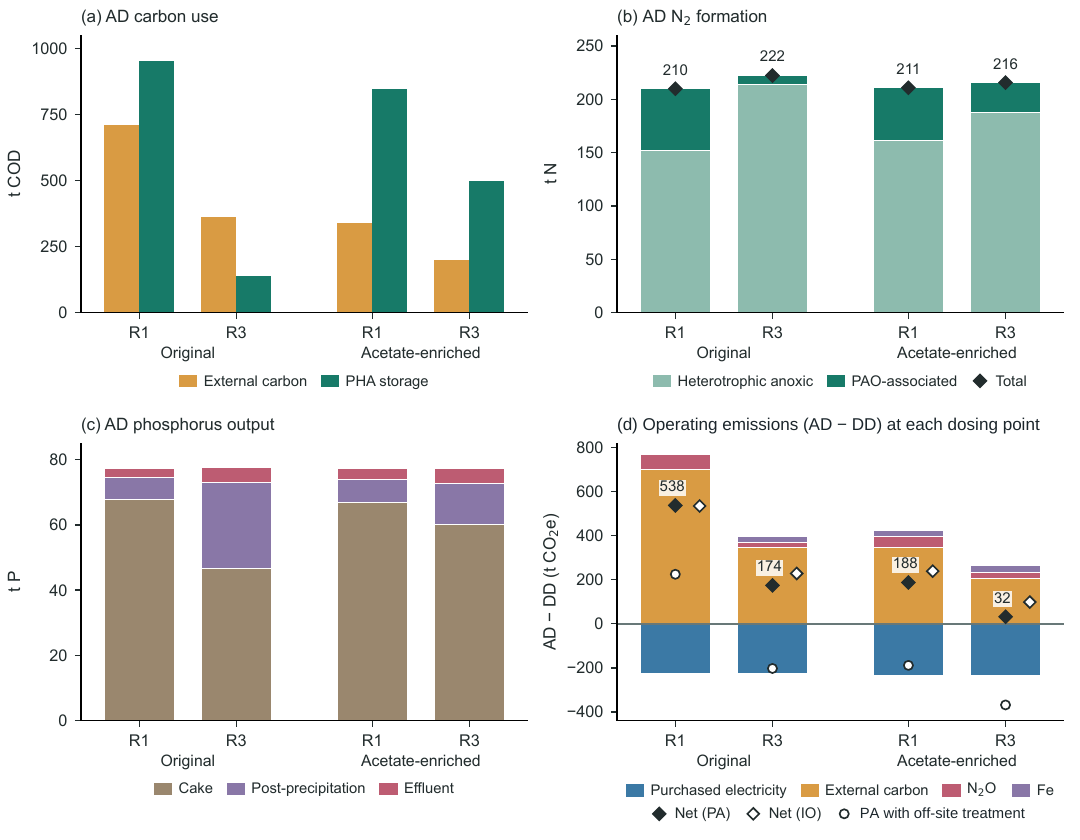}
\caption{Upstream (R1) versus downstream (R3) dosing at a fixed DO setpoint of 2.0\,mg\,O$_2$\,L$^{-1}$. Panels (a--c) show AD alone. PHA storage includes both carbon sources. Panel (d) compares AD with DD at each dosing point. Circles include off-site sludge treatment.}
\label{fig:dosing_point}
\end{figure}

With upstream dosing, enrichment changed how the microorganisms used carbon. PAOs stored less acetate as PHA, and denitrifying heterotrophs compensated for the decline in nitrogen removal by PAOs (Fig.~\ref{fig:dosing_point}a,b, upstream dosing). PAOs also formed less polyphosphate. Post-precipitation Fe rose from 0.07 to 0.85\,t and mean effluent TP from 0.358 to 0.420\,mg\,P\,L$^{-1}$ (SI, Table~S9).

\Needspace{5\baselineskip}

DD initially used very little external carbon, so the controller could make only a small cut in dosing. More carbon therefore reached the anaerobic zone, and post-precipitation Fe fell (Fig.~\ref{fig:route_ghg}b,c). In AD, competition for carbon in the first reactor motivated dosing where nitrate enters.
\FloatBarrier

\subsection{Downstream dosing reduces external carbon use but increases iron demand}
\label{sec:dosing_point}

In the digestion plant, switching from upstream dosing (R1) to downstream dosing (R3) cut external carbon use by 49\% with the original influent and 41\% with enriched influent. Mean effluent TN barely changed (SI, Table~S9). With direct access to the added carbon where nitrate entered, denitrifying heterotrophs accounted for a larger share of nitrogen removal. Total nitrogen gas production rose even as PAOs stored less carbon (Fig.~\ref{fig:dosing_point}a,b).

The trade-off was weaker biological phosphorus removal. With the original influent, more phosphorus had to be captured with iron salts after biological treatment (Fig.~\ref{fig:dosing_point}c). Even with 50\% more iron, mean effluent TP rose from 0.358 to 0.612\,mg\,P\,L$^{-1}$ (SI, Table~S9).

Adding acetate to the wastewater increased carbon storage by PAOs with downstream dosing but reduced it with upstream dosing (Fig.~\ref{fig:dosing_point}a). With downstream dosing, the increase in storage reduced the need for iron (SI, Table~S9).

In the digestion plant, downstream dosing reduced operating emissions despite the extra iron demand. Lower emissions from carbon supply and direct N$_2$O releases outweighed the increase from iron production. With PA iron, annual savings were 368\,t\,CO$_2$e with the original influent and 156\,t\,CO$_2$e with enriched influent (SI, Table~S9).

In the direct dewatering plant, downstream dosing saved only about 5\,t\,CO$_2$e under those conditions. Switching both plants to downstream dosing therefore narrowed the operating emissions gap between digestion and direct dewatering by 57--83\% across the scenarios (Fig.~\ref{fig:dosing_point}d and SI, Table~S9). Digestion still had higher operating emissions in all four combinations of influent and dosing point.

\Needspace{5\baselineskip}
Matching effluent TN would widen the remaining gap. With enriched influent and downstream dosing, DD achieved a lower mean TN using almost no external carbon. Reducing the AD effluent to the same TN concentration would add at least 141\,t\,CO$_2$e to AD (SI, Table~S10).

\FloatBarrier
\subsection{Lower aeration cuts emissions mainly by reducing external carbon use}
\label{sec:carbon_sweep}

Lowering aeration offered a way to reduce external carbon use while retaining upstream dosing. It could reduce the oxygen carried back to the anoxic zone, leaving more organic carbon available for denitrification.

Across all five acetate levels, lowering the DO setpoint from 2.2 to 2.0\,mg\,O$_2$\,L$^{-1}$ in AD cut the external dose by 18.9--23.1\,t\,COD. Mean effluent TN changed by less than 0.01\,mg\,N\,L$^{-1}$ in every pair.

Less oxygen returned to the anoxic zone. With the original influent, the oxygen carried from R7 to R3 fell from 58.4 to 51.3\,t\,O$_2$ while the dose fell by 21.5\,t\,COD (SI, Table~S11). When we changed only the local DO at otherwise identical reactor states, aerobic carbon uptake in R3 and R4 fell by 20.5\,kg\,COD\,d$^{-1}$ and uptake for denitrification rose by 13.7\,kg\,COD\,d$^{-1}$ (SI, Table~S12). More of the available carbon thus supported nitrogen removal, so the plant could buy less.

\begin{figure}[!htbp]
\centering
\includegraphics[width=\textwidth]{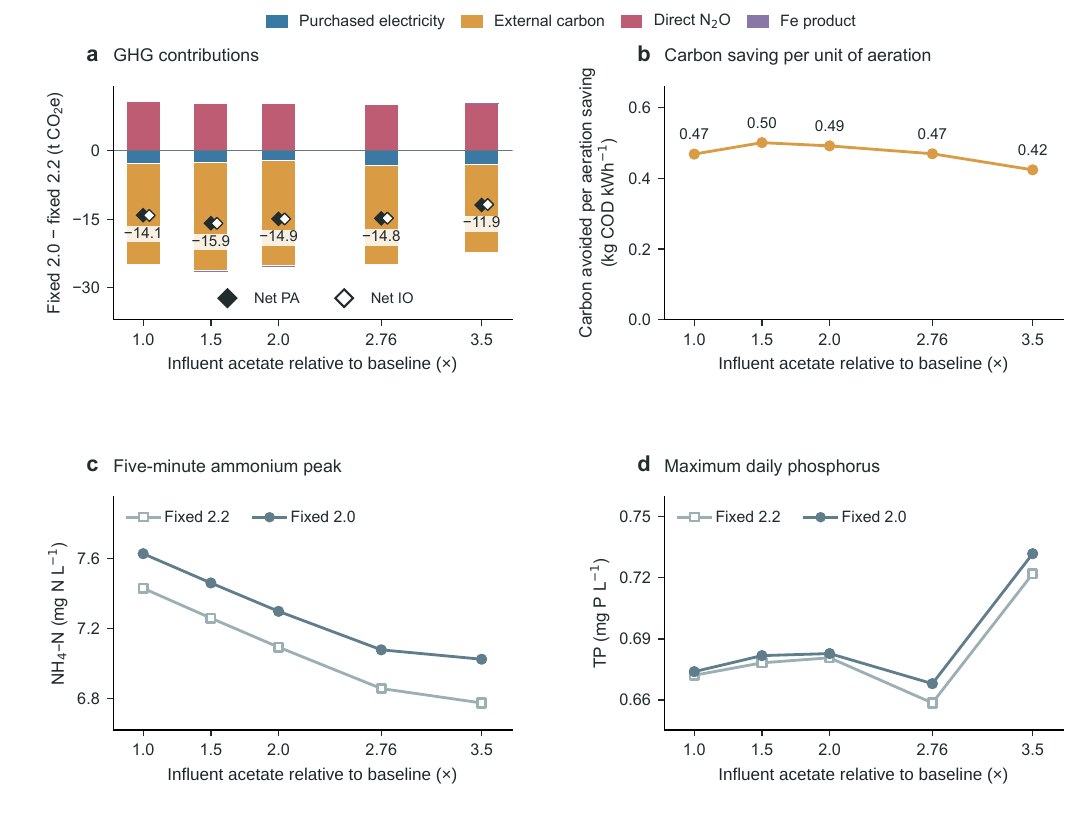}
\caption{Effect of lowering the DO setpoint from 2.2 to 2.0\,mg\,O$_2$\,L$^{-1}$ in AD across five influent acetate levels. Panel (d) shows the highest daily mean TP. The TP criterion applies to the full evaluation period.}
\label{fig:carbon_sweep}
\end{figure}

Lower carbon purchases avoided 19.4--23.7\,t\,CO$_2$e. Because on-site generation already covered most electricity demand, lower grid purchases saved only 2.0--3.2\,t\,CO$_2$e (Fig.~\ref{fig:carbon_sweep}a). The plant saved the least carbon per unit of aeration electricity at the highest acetate level (Fig.~\ref{fig:carbon_sweep}b).

Higher N$_2$O emissions offset 40--47\% of the gross savings from carbon and electricity. Net operating emissions fell by 11.9--15.9\,t\,CO$_2$e across the five acetate levels. The smallest saving occurred at the highest acetate level.

Across the five pairs, mean effluent ammonium rose by 0.034--0.039\,mg\,N\,L$^{-1}$. Lowering the setpoint also increased five-minute ammonium peaks, whereas the maximum daily mean TP changed little (Fig.~\ref{fig:carbon_sweep}c,d). During startup, the lower setpoint increased emissions and the number of daily ammonium exceedances. Over the period after startup it saved 15.3--23.5\,t\,CO$_2$e.
\FloatBarrier

\subsection{ABAC limits ammonium peaks while retaining the savings from lower aeration}
\label{sec:control_results}

\begin{figure}[!htbp]
\centering
\includegraphics[width=0.94\textwidth]{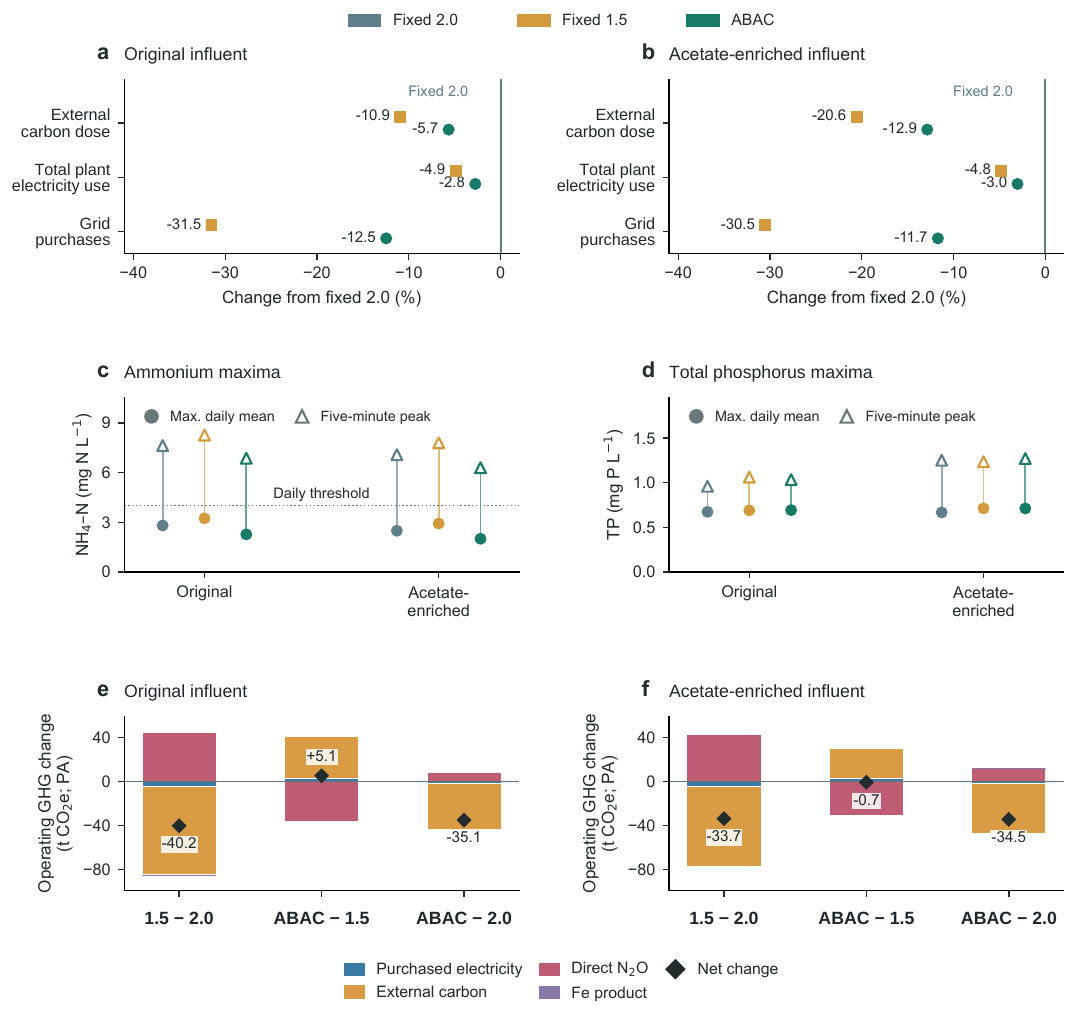}
\caption{Aeration strategies in AD with upstream dosing. Changes in (a,b) are relative to a fixed DO setpoint of 2.0\,mg\,O$_2$\,L$^{-1}$. In (c,d), circles show maximum daily means and triangles show five-minute peaks. The ammonium threshold applies to daily means. In (e,f), negative values favor the first strategy in each pair (PA iron factor).}
\label{fig:final_control}
\end{figure}

Like a lower fixed setpoint, ABAC reduced emissions mainly by saving external carbon. In the digestion plant with upstream dosing, it reduced annual operating emissions by 34--35\,t\,CO$_2$e relative to a fixed DO setpoint of 2.0\,mg\,O$_2$\,L$^{-1}$. Lower grid purchases contributed little, and higher N$_2$O emissions offset part of the savings (Fig.~\ref{fig:final_control}e,f and SI, Table~S13). Moving the carbon dose to R3 saved 4.5--10.5 times as much (Section~\ref{sec:dosing_point} and SI, Table~S17).

\Needspace{7\baselineskip}
A lower fixed DO setpoint of 1.5\,mg\,O$_2$\,L$^{-1}$ achieved similar savings. The advantage of ABAC became clearer when we compared effluent ammonium peaks.

With the original influent, ABAC reduced the five-minute ammonium peak from 8.26 to 6.86\,mg\,N\,L$^{-1}$ relative to the lower fixed setpoint. Peaks also fell with the enriched influent (SI, Table~S7). Maximum daily means fell in both cases, but TP peaks showed no consistent improvement (Fig.~\ref{fig:final_control}c,d). ABAC raised the DO setpoint during ammonium peaks (SI, Fig.~S2), and its mean setpoint of 1.65--1.67\,mg\,O$_2$\,L$^{-1}$ lay between the two fixed setpoints (SI, Table~S13).

Compared with the lower fixed setpoint, ABAC reduced N$_2$O emissions but used more external carbon and electricity (Fig.~\ref{fig:final_control}a,b,e,f). The net change in operating emissions was $+5.1$\,t\,CO$_2$e with the original influent and $-0.7$\,t\,CO$_2$e with the enriched influent. The sign also depended on the evaluation period (SI, Table~S13). The extra resources did not coincide in time. About 80\% of the extra electricity was used in the 12--13\% of the time when ammonium in R7 exceeded 0.8\,mg\,N\,L$^{-1}$, whereas about three quarters of the extra carbon was dosed when ammonium was below this value (SI, Section~S12.2).

\subsection{Some feedback loops secure compliance, others set its cost}
\label{sec:loop_results}

Each 14-day test replaced one feedback loop with its mean action (Section~\ref{sec:nutrient_control}). With a constant air supply, daily mean ammonium reached 5.2 and 5.5\,mg\,N\,L$^{-1}$ on three consecutive days of high load with the original and enriched influent, against 1.5 and 1.4\,mg\,N\,L$^{-1}$ under feedback (SI, Table~S18). A constant carbon dose, set separately for each influent, was too low for the original influent in the second window, so TN removal fell to 79.5\% and the TN criterion was missed. For the enriched influent it was too high, adding 2.7--2.9\,t\,CO$_2$e in 14 days. A constant internal recycle and a constant TP correction met all criteria, but raised operating emissions through N$_2$O by 0.12--0.68\,t\,CO$_2$e or used 8--103\,kg more iron, respectively.

\FloatBarrier
\subsection{Carbon per kWh of avoided purchases sets the break-even grid intensity}
\label{sec:breakeven}

\begin{figure}[htbp]
\centering
\includegraphics[width=\textwidth]{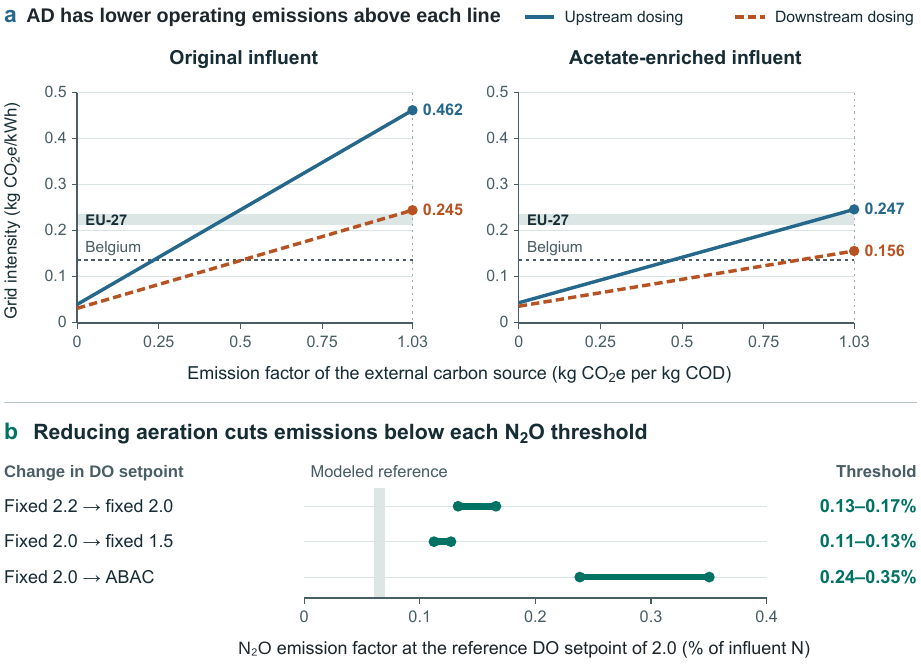}\\[2pt]
\includegraphics[width=\textwidth]{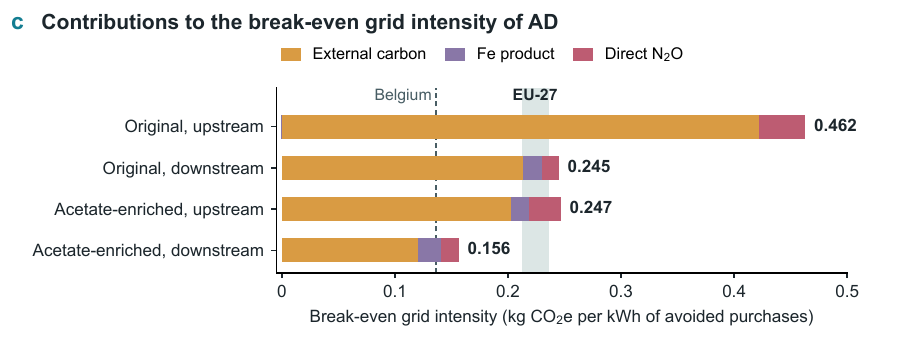}
\caption{Break-even conditions for operating emissions (PA iron). (a,c) Fixed DO setpoint of 2.0\,mg\,O$_2$\,L$^{-1}$; dots in (a) mark the carbon supply factor used here. (b) Bars span influents when the N$_2$O emissions of both strategies are scaled proportionally; shading shows the simulated range for AD with upstream dosing. (c) Terms of Eq.~(\ref{eq:grid_threshold}) per kWh of avoided purchases; numbers give their sum.}
\label{fig:breakeven}
\end{figure}

\textit{Sludge treatment.} The carbon bought per kWh of avoided purchases set the grid intensity at which digestion broke even. At a fixed DO setpoint of 2.0, digestion reduced grid purchases by a similar amount in all four combinations of influent and dosing point (1.63--1.72\,GWh). Yet the emissions from the additional carbon supply per kWh of avoided purchases varied more than threefold, from 0.12 to 0.42\,kg\,CO$_2$e (Fig.~\ref{fig:breakeven}c). With PA iron, this term made up 77--91\% of the break-even intensity. N$_2$O emissions of both routes would have to rise 7--15-fold, to about 0.4--0.7\% of influent nitrogen in AD, before the N$_2$O term equalled the carbon term (SI, Table~S16). Because digestion emitted more N$_2$O in every pair, such an increase would widen the gap rather than reverse it.

With the original influent, switching from upstream to downstream dosing nearly halved the grid intensity at which digestion broke even. Enriching the influent with acetate had a similar effect. Even with both changes, the threshold of 0.156\,kg\,CO$_2$e\,kWh$^{-1}$ remained above the Belgian mean of about 0.14\,kg\,CO$_2$e\,kWh$^{-1}$. Across the tested aeration strategies and iron products, break-even grid intensities ranged from 0.16 to 0.46\,kg\,CO$_2$e\,kWh$^{-1}$.\par The carbon supply factor mattered as much as the grid. On the Belgian grid, digestion would break even if this factor fell by 77\% with the original influent and upstream dosing, but by only 16--54\% in the other three combinations (SI, Table~S9). A published factor for methanol of 0.669\,kg\,CO$_2$e\,kg$^{-1}$ \citep{junker2025unepdhi}, 57\% below ours, would therefore favor digestion in three of the four combinations.

Two changes in accounting could also reverse the ranking on the Belgian grid with PA iron. Crediting exported electricity favored digestion only with enriched influent and downstream dosing (SI, Section~S10).

Counting off-site treatment of dewatered sludge favored digestion in three of the four cases because digestion left less sludge to treat. Direct dewatering retained its advantage only with the original influent and upstream dosing (Figs.~\ref{fig:route_ghg}e and \ref{fig:dosing_point}d).
\FloatBarrier

\textit{Aeration.} Lower aeration saved electricity and carbon but increased N$_2$O emissions. We calculated how large that increase would have to be to erase the savings. With the original influent, lowering the DO setpoint from 2.2 to 2.0 saved 24.8\,t\,CO$_2$e before accounting for N$_2$O. The extra N$_2$O offset 10.7\,t\,CO$_2$e. An increase 2.32 times as large would cancel the saving (Eq.~\ref{eq:n2o_threshold} and SI, Table~S14).

Fig.~\ref{fig:breakeven}b expresses these thresholds as the fraction of incoming nitrogen released as N$_2$O-N in AD with upstream dosing. Relative to a fixed setpoint of 2.0, the threshold was higher for ABAC (0.24--0.35\%) than for a fixed setpoint of 1.5 (0.11--0.13\%).

ABAC emitted less N$_2$O than the lower fixed setpoint with both influents. Scaling up N$_2$O emissions for both strategies therefore favored ABAC in this comparison (SI, Fig.~S3 and Table~S15).

\section{Discussion}
\label{sec:discussion}

\subsection{External carbon links the climate effects of digestion and aeration}
\label{sec:discussion_neutrality}

Meeting annual energy demand did not make the plant climate neutral. In the reference case, operating emissions still totaled 921\,t\,CO$_2$e (SI, Table~S9), mostly from producing the carbon purchased for nitrogen removal, which an energy balance omits. Establishing climate neutrality would require accounting for greenhouse gas removals as well as emissions.

The two return flows in Fig.~\ref{fig:treatment_energy_control} help explain why digestion and lower aeration, which both reduced electricity purchases, had opposite effects on emissions. Digestion returned more nitrogen in dewatering liquor, increasing the carbon dose. Lower aeration returned less oxygen to the anoxic zone, allowing bacteria to use more of the available carbon for denitrification. In both cases the change in emissions from carbon supply exceeded the savings from electricity purchases.

Inventories of full-scale plants have linked energy neutrality to larger carbon footprints and attributed this mainly to direct emissions \citep{maktabifard2020energy}. Our results identify a second route. Digestion raises the nitrogen load the plant must denitrify, and the carbon bought for this purpose can outweigh the electricity the plant no longer buys, even when N$_2$O changes little. Life-cycle assessments that treat the returned liquor with fixed removal efficiencies \citep{yoshida2018sludge} cannot capture this term. Even under the same effluent criteria, it varied with the carbon in the wastewater and the point where purchased carbon was added. Where earlier plant-wide studies showed that energy self-sufficiency can coexist with higher emissions \citep{lei2026netzero}, the decomposition here locates the cause in one term that scales with the returned nitrogen.

\subsection{European grids lie on both sides of the break-even grid intensity}
\label{sec:discussion_conditions}

Because the threshold depends mainly on the carbon bought per kWh of avoided purchases, it moves with influent composition and dosing point rather than with the purchases avoided. For European comparisons, we used annual life-cycle grid intensities \citep{ember2026yearly}. In both 2023 and 2024, grid intensities fell below the break-even range in Sweden, France and Belgium and above it in Poland. The Netherlands, Germany and the EU-27 average fell within it. These average intensities attribute emissions to the electricity a plant buys, which suits operating-emission accounting. What the grid avoids when a plant buys less depends instead on the marginal generator, which is more carbon-intensive where it is fossil-fired. Fig.~\ref{fig:breakeven}a applies unchanged to such marginal values.

At these intermediate intensities, wastewater composition and dosing point can determine which route emits less. At 0.20\,kg\,CO$_2$e\,kWh$^{-1}$, for example, digestion would reduce operating emissions only with acetate-enriched influent and downstream dosing (Fig.~\ref{fig:breakeven}c). As grids decarbonize, each kWh of avoided purchases avoids fewer emissions, so reducing the carbon dose or choosing a supplier with lower emissions becomes more important.

Sidestream nitrogen removal from dewatering liquor, common at digesting plants, would reduce the nitrogen returned to the main line and with it the carbon term, lowering the break-even intensity. The benefit of sending less sludge off site depends on its disposal or reuse \citep{ravi2022sludge}. Downstream dosing also produces extra solids from chemical phosphorus removal.

\subsection{The dosing point shifts phosphorus removal between biology and iron salts}
\label{sec:discussion_carbon}

The dosing location explains why extra influent acetate had opposite effects on PAO carbon storage. With upstream dosing, the TN controller cut the external dose by more than the extra acetate supplied, leaving less carbon for PAOs. With downstream dosing, the extra acetate reached PAOs before the wastewater reached the dosing point. PAOs could therefore store more carbon even as the external dose fell.

Biomass management also affects carbon use. In systems with separate sludge populations for nitrification and phosphorus removal, denitrifying PAOs can use stored carbon to remove both nitrogen and phosphorus \citep{kuba1996dephosphatation}.
In our single-sludge layout, downstream dosing removed more nitrogen per unit of external carbon than upstream dosing. Process rates reveal this redistribution between PAOs and denitrifying heterotrophs, which total dosing volumes alone cannot show \citep{solon2017phosphorus}. Comparisons across plants should therefore specify which organisms have access to the dose first, not only the reactor that receives it.

\subsection{\texorpdfstring{N$_2$O}{N2O} decides the aeration ranking, carbon supply the sludge-route ranking}
\label{sec:discussion_control_roles}
\label{sec:discussion_transfer}

The sludge-route ranking was robust to N$_2$O but not to the carbon supply factor. Because digestion released more N$_2$O in every pair, scaling N$_2$O in both routes widens the gap. At the IPCC default of 1.6\% \citep{ipcc2019refinement}, N$_2$O would become the largest term, and the break-even intensities would rise to 0.65--1.40\,kg\,CO$_2$e\,kWh$^{-1}$ (SI, Table~S16). The carbon supply factor is uncertain in both directions. A lower published factor would favor digestion in three of four combinations (Section~\ref{sec:breakeven}), whereas counting the fossil CO$_2$ released when methanol is oxidized in the plant, 1.375\,kg per kg by stoichiometry, would widen the gap.

For aeration, N$_2$O decides the ranking. ABAC produced more N$_2$O than a fixed setpoint of 2.0 but less than a fixed setpoint of 1.5, consistent with the sensitivity of nitrification to oxygen availability \citep{kampschreur2009n2o}. When we scaled N$_2$O at a fixed setpoint of 2.0 to the IPCC default and applied the same multiplier to the other two strategies, the fixed setpoint of 2.0 gave the lowest operating emissions, followed by ABAC and the fixed setpoint of 1.5 (SI, Table~S15). Full-scale emission factors vary with operating conditions and the duration of monitoring campaigns \citep{vasilaki2019n2o}. The monitoring required by the revised Directive \citep{eu2024uwwtd}, if it spans changes in the DO setpoint, would show which case applies to a given plant.

Two further assumptions shift the thresholds in known directions. We excluded methane losses from digesters, gas storage and CHP units, which plants with digestion should measure \citep{daelman2012methane}; including them would add emissions only to digestion. Iron dosing at primary clarification enhanced particle removal in the model (Section~\ref{sec:nutrient_control}), so less influent carbon reached denitrification. A plant without chemically enhanced primary treatment would need less purchased carbon, which would shrink the carbon term.

For another plant, the carbon term can be estimated from the nitrogen load returned in dewatering liquor, the external carbon dose needed at the chosen dosing point and the grid purchases that digestion would avoid. The 8.4\,kg\,COD per kg of returned nitrogen found here reflects this plant's influent, primary treatment, layout and controller.

For treatment plants of at least 150\,000\,PE, the revised Directive tightens the total nitrogen requirement to 8\,mg\,N\,L$^{-1}$ or 80\% removal \citep{eu2024uwwtd}. In the reference case, AD and DD met the removal criterion (82\% and 84\%) although mean TN exceeded 8\,mg\,N\,L$^{-1}$ (Fig.~\ref{fig:nutrient_flows}a,b). Meeting the concentration target would raise the carbon demand most with AD.

\subsection{Implications for plant-wide control}
\label{sec:discussion_control}

The break-even analysis shows that an objective based on electricity purchases alone would favor digestion and lower aeration in exactly the cases where they raise emissions. A plant-wide control problem should therefore price carbon, iron and N$_2$O alongside electricity, and its boundary should include the sludge line and energy supply, because digestion changes both the electricity balance and the nitrogen load. Effluent requirements, with their averaging periods, are constraints, unlike indices that weigh effluent quality against operating cost and emissions \citep{floresalsina2014balancing}.

Decentralized feedback loops met the treatment criteria in all 24 simulations, but the substitution tests show two roles (Section~\ref{sec:loop_results}). Under the tested loads, feedback on DO and carbon kept the plant compliant, whereas feedback on the internal recycle and TP lowered the N$_2$O and iron that compliance required. Carbon feedback did both. Judging a loop only by whether the plant still complies without it would miss the second role.

Each loop meets its target with a margin, and the margin is paid for in a shared resource. A fixed DO setpoint high enough to limit ammonium peaks consumed more carbon throughout the year, whereas ABAC limited the peaks \citep{rieger2014ammonia} while keeping most of the saving of a lower setpoint. At equal daily mean effluent ammonium, ammonium feedback has used 1--3.5\% less air than a fixed DO setpoint \citep{amand2013optimal}. The loops also draw on the same resources at different times. Under ABAC, most extra electricity was used during ammonium peaks, whereas most extra carbon was dosed when ammonium was low (Section~\ref{sec:control_results}). A loop that sees only its own error cannot weigh these costs, and separate margins may add up when several loops respond to the same disturbance. The choice of manipulated variables matters as much as the feedback law. Moving the dosing point saved 4.5--10.5 times as much as ABAC. With pumps at both dosing points, dividing the dose requested by the TN controller becomes a control allocation problem. The best split changes with conditions. Upstream dosing preserves biological phosphorus removal when acetate is scarce, whereas downstream dosing needed little extra iron with enriched influent (SI, Table~S9).

Coordination does not require a single centralized controller. Nonlinear model predictive control based on a plant-wide model could predict returned loads and coordinate the carbon split, iron dosing, DO and CHP dispatch under the effluent constraints. It would also show how much coordination can achieve, a benchmark for simpler structures. Advanced regulatory control can capture part of this benefit with simple elements \citep{skogestad2023advanced}: the ammonium cascade tested here, feedforward from the returned load and influent acetate to the carbon dose, split-range allocation between dosing points, and an override as chemical phosphorus removal approaches capacity. Which architecture to implement depends on its gain relative to the cost of analyzers, model maintenance and operation \citep{olsson2012ica,skogestad2004control}. The open question is how much of the benefit of plant-wide optimization a few coordinated regulatory loops can recover under realistic uncertainty.

\Needspace{22\baselineskip}
\section{Conclusions}
\label{sec:conclusions}

Energy neutrality does not guarantee climate neutrality in nutrient-removal wastewater treatment.
In the modeled Flemish plant, anaerobic digestion with cogeneration met annual energy demand but increased net operating emissions on a low-carbon grid. More nitrogen returned in dewatering liquor raised the external carbon dose, and supplying this carbon emitted more than lower grid purchases avoided.

Analytical break-even equations generalize this trade-off beyond the reference grid and wastewater composition. Because digestion avoided similar grid purchases across every combination of influent and dosing point, the external carbon bought per kWh avoided set the break-even grid intensity, which influent composition and dosing point shifted almost threefold. A more carbon-intensive grid, an external carbon source with lower supply emissions or including the smaller mass of sludge sent off site can shift the balance toward digestion, whereas higher N$_2$O emissions favor direct dewatering further.

Tracing internal carbon and oxygen flows shows which operating levers can reconcile energy recovery with lower emissions. In the digestion plant, moving the carbon dose from the anaerobic to the anoxic zone gave denitrifiers direct access to the substrate and cut emissions 4.5--10.5 times more than ABAC, while shifting phosphorus removal from PAOs to iron salts. Lower aeration also cut emissions mainly by saving external carbon, as less oxygen returned to the anoxic zone, rather than by saving electricity.
ABAC limited the ammonium peaks of a low fixed setpoint while retaining most of its savings, yet kept its advantage over a fixed setpoint of 2.0\,mg\,L$^{-1}$ only while N$_2$O stayed below 0.24--0.35\% of influent nitrogen. Replacing individual feedback loops with constant actions further distinguishes compliance-securing loops (dissolved oxygen and external carbon) from resource-saving loops (internal recycle and post-precipitation phosphorus), indicating which effluent limits a plant-wide controller must hold as constraints and which loops it could coordinate to save resources.

Two directions follow for experiments and plant design. Pilot tests should dose the carbon sources plants actually buy at both dosing points and measure PHA storage, denitrification and iron demand, because the model dosed acetate. Plant design and control studies should weigh the organic carbon that primary treatment routes to digestion against the carbon then bought for denitrification, using dynamic split-range dosing between anaerobic and anoxic zones to balance biological phosphorus uptake against emissions from carbon and iron supply.

Meeting both energy and climate targets therefore requires looking beyond energy recovery to how plant-wide control coordinates carbon allocation, aeration and nutrient removal under strict effluent constraints.

\section*{CRediT authorship contribution statement}
\textbf{Chenchen Zhou:} Conceptualization, Methodology, Software, Investigation, Formal analysis, Visualization, Writing -- original draft, Writing -- review \& editing.
\textbf{Jos\'e Matias:} Conceptualization, Methodology, Supervision, Funding acquisition, Writing -- review \& editing.

\section*{Declaration of competing interest}
The authors declare that they have no known competing financial interests or personal relationships that could have appeared to influence the work reported in this paper.

\Needspace{10\baselineskip}
\section*{\raggedright Declaration of generative AI and AI-assisted \mbox{technologies} in the manuscript preparation process}
The authors used Claude (Anthropic) and Codex (OpenAI) to improve the manuscript's readability and refine its language.
After using these tools, the authors reviewed and edited the content as needed and take full responsibility for the content of the published article.

\section*{Funding}
The postdoctoral fellowship of C.Z. was funded by KU Leuven through project ZKE5508.

\section*{Data availability}
The data plotted in the figures are included as ancillary CSV files with this preprint. The bsm2e simulator, configurations and inputs will be released on GitHub and archived on Zenodo upon acceptance, and are available to reviewers on request.


\begin{thebibliography}{99}

\bibitem[Åmand and Carlsson(2013)]{amand2013optimal}
Åmand, L., Carlsson, B., 2013.
The optimal dissolved oxygen profile in a nitrifying activated sludge process -- comparisons with ammonium feedback control.
Water Science and Technology 68(3), 641--649.
\url{https://doi.org/10.2166/wst.2013.287}.

\bibitem[Andersson et~al.(2019)]{andersson2019casadi}
Andersson, J.A.E., Gillis, J., Horn, G., Rawlings, J.B., Diehl, M., 2019.
CasADi: a software framework for nonlinear optimization and optimal control.
Mathematical Programming Computation 11(1), 1--36.
\url{https://doi.org/10.1007/s12532-018-0139-4}.

\bibitem[Bani Shahabadi(2008)]{shahabadi2008thesis}
Bani Shahabadi, M., 2008.
Estimation of Greenhouse Gas Emissions from Industrial Wastewater Treatment Plants.
Master of Applied Science thesis (Civil Engineering), Concordia University, Montreal, Quebec, Canada.
\url{https://spectrum.library.concordia.ca/975930/1/MR45331.pdf}.

\bibitem[Batstone et~al.(2002)]{batstone2002adm1}
Batstone, D.J., Keller, J., Angelidaki, I., Kalyuzhnyi, S.V., Pavlostathis, S.G., Rozzi, A., Sanders, W.T.M., Siegrist, H., Vavilin, V.A., 2002.
The IWA Anaerobic Digestion Model No 1 (ADM1).
Water Science and Technology 45(10), 65--73.
\url{https://doi.org/10.2166/wst.2002.0292}.

\bibitem[Boiocchi and Bertanza(2022)]{boiocchi2022impact}
Boiocchi, R., Bertanza, G., 2022.
Evaluating the potential impact of energy-efficient ammonia control on the carbon footprint of a full-scale wastewater treatment plant.
Water Science and Technology 85(5), 1673--1687.
\url{https://doi.org/10.2166/wst.2022.052}.

\bibitem[Daelman et~al.(2012)]{daelman2012methane}
Daelman, M.R.J., van Voorthuizen, E.M., van Dongen, U.G.J.M., Volcke, E.I.P., van Loosdrecht, M.C.M., 2012.
Methane emission during municipal wastewater treatment.
Water Research 46(11), 3657--3670.
\url{https://doi.org/10.1016/j.watres.2012.04.024}.

\bibitem[Elia Transmission Belgium(n.d.)]{elia2026ods201}
Elia Transmission Belgium, n.d.
Total generation -- aggregated by fuel type (ODS201).
Elia Open Data Portal, accessed 16 October 2026.
\url{https://opendata.elia.be/explore/dataset/ods201/}.

\bibitem[Ember(2026)]{ember2026yearly}
Ember, 2026.
Yearly electricity data -- Europe.
Dataset (CC BY 4.0), accessed 8 November 2026.
\url{https://ember-energy.org/data/yearly-electricity-data/}.

\bibitem[European Parliament and Council(2021)]{eu2021climatelaw}
European Parliament and Council of the European Union, 2021.
Regulation (EU) 2021/1119 of 30 June 2021 establishing the framework for achieving climate neutrality and amending Regulations (EC) No 401/2009 and (EU) 2018/1999 (`European Climate Law').
Official Journal of the European Union, L 243, 9 July 2021, 1--17.
\url{https://eur-lex.europa.eu/eli/reg/2021/1119/oj/eng}.

\bibitem[European Parliament and Council(2024)]{eu2024uwwtd}
European Parliament and Council of the European Union, 2024.
Directive (EU) 2024/3019 of 27 November 2024 concerning urban wastewater treatment (recast).
Official Journal of the European Union, L, 2024/3019, 12 December 2024.
Articles~11 and~21; Annex~I; recital~24.
\url{https://eur-lex.europa.eu/eli/dir/2024/3019/oj/eng}.

\bibitem[Flores-Alsina et~al.(2014)]{floresalsina2014balancing}
Flores-Alsina, X., Arnell, M., Amerlinck, Y., Corominas, L., Gernaey, K.V., Guo, L., Lindblom, E., Nopens, I., Porro, J., Shaw, A., Snip, L., Vanrolleghem, P.A., Jeppsson, U., 2014.
Balancing effluent quality, economic cost and greenhouse gas emissions during the evaluation of (plant-wide) control/operational strategies in WWTPs.
Science of the Total Environment 466--467, 616--624.
\url{https://doi.org/10.1016/j.scitotenv.2013.07.046}.

\bibitem[Flores-Alsina et~al.(2025)]{floresalsina2025supernatants}
Flores-Alsina, X., Vangsgaard, A.K., Uri-Carre\~no, N., Nielsen, P.H., Gernaey, K.V., 2025.
Holistic assessment of management strategies and technological solutions handling anaerobic digester supernatants in wastewater treatment plants.
Chemical Engineering Journal 508, 160934.
\url{https://doi.org/10.1016/j.cej.2025.160934}.

\bibitem[Gustavsson and Tumlin(2013)]{gustavsson2013carbon}
Gustavsson, D.J.I., Tumlin, S., 2013.
Carbon footprints of Scandinavian wastewater treatment plants.
Water Science and Technology 68(4), 887--893.
\url{https://doi.org/10.2166/wst.2013.318}.

\bibitem[Henze et~al.(1999)]{henze1999asm2d}
Henze, M., Gujer, W., Mino, T., Matsuo, T., Wentzel, M.C., Marais, G.v.R., van Loosdrecht, M.C.M., 1999.
Activated Sludge Model No.2d, ASM2D.
Water Science and Technology 39(1), 165--182.
\url{https://doi.org/10.2166/wst.1999.0036}.

\bibitem[INCOPA(2014)]{incopa2014coagulants}
INCOPA, 2014.
Life Cycle Analysis of Leading Coagulants: Executive Summary.
Prepared by J.
Homa and E.
Hoffmann, Karlsruhe Institute of Technology; study completed April 2013, revised May 2014.
\url{https://www.incopa.org/wp-content/uploads/2019/02/INCOPA_LCA_Executive_Summary_web.pdf}.

\bibitem[IPCC(2019)]{ipcc2019refinement}
IPCC, 2019.
2019 Refinement to the 2006 IPCC Guidelines for National Greenhouse Gas Inventories, Volume 5, Chapter 6: Wastewater Treatment and Discharge.
Intergovernmental Panel on Climate Change, Geneva.
\url{https://www.ipcc-nggip.iges.or.jp/public/2019rf/vol5.html}.

\bibitem[IPCC(2025)]{ipcc2025errata}
IPCC, 2025.
Climate Change 2021: The Physical Science Basis.
Errata, version 7 October 2025, corrected Table 7.15, p.3.
\url{https://www.ipcc.ch/report/ar6/wg1/downloads/report/IPCC_AR6_WGI_Errata.pdf}.

\bibitem[Junker et~al.(2025)]{junker2025unepdhi}
Junker, A.L., Polesel, F., Dalkvist, T., 2025.
Wastewater Treatment Solutions for Climate Mitigation: A Practical Guide. Monitoring, Managing and Reducing Greenhouse Gas Emissions from Wastewater Treatment Plants.
UNEP-DHI Centre on Water and Environment.
\url{https://unepdhi.org/wp-content/uploads/sites/2/2025/12/Wastewater-Treatment-Solutions-for-Climate-Mitigation-A-Practical-Guide-final.pdf}.

\bibitem[Kampschreur et~al.(2009)]{kampschreur2009n2o}
Kampschreur, M.J., Temmink, H., Kleerebezem, R., Jetten, M.S.M., van Loosdrecht, M.C.M., 2009.
Nitrous oxide emission during wastewater treatment.
Water Research 43(17), 4093--4103.
\url{https://doi.org/10.1016/j.watres.2009.03.001}.

\bibitem[Kuba et~al.(1996)]{kuba1996dephosphatation}
Kuba, T., van Loosdrecht, M.C.M., Heijnen, J.J., 1996.
Phosphorus and nitrogen removal with minimal COD requirement by integration of denitrifying dephosphatation and nitrification in a two-sludge system.
Water Research 30(7), 1702--1710.
\url{https://doi.org/10.1016/0043-1354(96)00050-4}.

\bibitem[Lei et~al.(2025)]{lei2025aerationcarbon}
Lei, T., Whale-Obrero, J., Larsen, S.B., Kjellberg, K., Gernaey, K.V., Flores-Alsina, X., 2025.
Dynamically predicting nitrous oxide emissions in a full-scale industrial activated sludge reactor under multiple aeration patterns and COD/N ratios.
Water Research 278, 123379.
\url{https://doi.org/10.1016/j.watres.2025.123379}.

\bibitem[Lei et~al.(2026)]{lei2026netzero}
Lei, T., Whale-Obrero, J., Larsen, S.B., Cai, S., Kjellberg, K., Gernaey, K.V., Flores-Alsina, X., 2026.
Towards operational net-zero pathways in industrial wastewater treatment systems using digital decision support tools.
Water Research 296, 125639.
\url{https://doi.org/10.1016/j.watres.2026.125639}.

\bibitem[Maktabifard et~al.(2020)]{maktabifard2020energy}
Maktabifard, M., Zaborowska, E., Makinia, J., 2020.
Energy neutrality versus carbon footprint minimization in municipal wastewater treatment plants.
Bioresource Technology 300, 122647.
\url{https://doi.org/10.1016/j.biortech.2019.122647}.

\bibitem[Nopens et~al.(2010)]{nopens2010bsm2}
Nopens, I., Benedetti, L., Jeppsson, U., Pons, M.-N., Alex, J., Copp, J.B., Gernaey, K.V., Rosen, C., Steyer, J.-P., Vanrolleghem, P.A., 2010.
Benchmark Simulation Model No. 2: Finalisation of plant layout and default control strategy.
Water Science and Technology 62(9), 1967--1974.
\url{https://doi.org/10.2166/wst.2010.044}.

\bibitem[Pasini et~al.(2021)]{pasini2021do}
Pasini, F., Garrido-Baserba, M., Sprague, T., Cambiaso, P., Rosso, D., 2021.
Quantification of energy and cost reduction from decreasing dissolved oxygen levels in full-scale water resource recovery facilities.
Water Environment Research 93(12), 3090--3102.
\url{https://doi.org/10.1002/wer.1660}.

\bibitem[Olsson(2012)]{olsson2012ica}
Olsson, G., 2012.
ICA and me -- A subjective review.
Water Research 46(6), 1585--1624.
\url{https://doi.org/10.1016/j.watres.2011.12.054}.

\bibitem[Ravi et~al.(2022)]{ravi2022sludge}
Ravi, R., Beyers, M., Bruun, S., Meers, E., 2022.
Life cycle assessment of struvite recovery and wastewater sludge end-use: A Flemish illustration.
Resources, Conservation \& Recycling 182, 106325.
\url{https://doi.org/10.1016/j.resconrec.2022.106325}.

\bibitem[Rieger et~al.(2014)]{rieger2014ammonia}
Rieger, L., Jones, R.M., Dold, P.L., Bott, C.B., 2014.
Ammonia-Based Feedforward and Feedback Aeration Control in Activated Sludge Processes.
Water Environment Research 86(1), 63--73.
\url{https://doi.org/10.2175/106143013X13596524516987}.

\bibitem[Skogestad(2004)]{skogestad2004control}
Skogestad, S., 2004.
Control structure design for complete chemical plants.
Computers \& Chemical Engineering 28(1--2), 219--234.
\url{https://doi.org/10.1016/j.compchemeng.2003.08.002}.

\bibitem[Skogestad(2023)]{skogestad2023advanced}
Skogestad, S., 2023.
Advanced control using decomposition and simple elements.
Annual Reviews in Control 56, 100903.
\url{https://doi.org/10.1016/j.arcontrol.2023.100903}.

\bibitem[Sol\'{i}s et~al.(2022)]{solis2022plantwide}
Sol\'{i}s, B., Guisasola, A., Flores-Alsina, X., Jeppsson, U., Baeza, J.A., 2022.
A plant-wide model describing GHG emissions and nutrient recovery options for water resource recovery facilities.
Water Research 215, 118223.
\url{https://doi.org/10.1016/j.watres.2022.118223}.

\bibitem[Solon et~al.(2017)]{solon2017phosphorus}
Solon, K., Flores-Alsina, X., Kazadi Mbamba, C., Ikumi, D., Volcke, E.I.P., Vaneeckhaute, C., Ekama, G., Vanrolleghem, P.A., Batstone, D.J., Gernaey, K.V., Jeppsson, U., 2017.
Plant-wide modelling of phosphorus transformations in wastewater treatment systems: Impacts of control and operational strategies.
Water Research 113, 97--110.
\url{https://doi.org/10.1016/j.watres.2017.02.007}.

\bibitem[Sweetapple et~al.(2014)]{sweetapple2014multiobjective}
Sweetapple, C., Fu, G., Butler, D., 2014.
Multi-objective optimisation of wastewater treatment plant control to reduce greenhouse gas emissions.
Water Research 55, 52--62.
\url{https://doi.org/10.1016/j.watres.2014.02.018}.

\bibitem[Tonini et~al.(2019)]{tonini2019phosphorus}
Tonini, D., Saveyn, H.G.M., Huygens, D., 2019.
Environmental and health co-benefits for advanced phosphorus recovery.
Nature Sustainability 2, 1051--1061.
\url{https://doi.org/10.1038/s41893-019-0416-x}.

\bibitem[U.S. EPA(2010)]{epa2010nutrient}
United States Environmental Protection Agency, 2010.
Nutrient Control Design Manual.
EPA/600/R-10/100, August 2010.
Office of Research and Development, National Risk Management Research Laboratory.
\url{https://19january2021snapshot.epa.gov/sites/static/files/2019-02/documents/nutrient-control-design-manual.pdf}.

\bibitem[Vasilaki et~al.(2019)]{vasilaki2019n2o}
Vasilaki, V., Massara, T.M., Stanchev, P., Fatone, F., Katsou, E., 2019.
A decade of nitrous oxide (N$_2$O) monitoring in full-scale wastewater treatment processes: A critical review.
Water Research 161, 392--412.
\url{https://doi.org/10.1016/j.watres.2019.04.022}.

\bibitem[VMM(2026)]{vmm2026loads}
Vlaamse Milieumaatschappij (VMM), 2026.
Influent- en effluentvrachten van RWZI's [Influent and effluent loads of urban wastewater treatment plants].
Indicator page, data for 2011--2025, accessed 2 November 2026.
\url{https://vmm.vlaanderen.be/feiten-cijfers/water/riolering-en-waterzuivering/indicator-influent-en-effluentvrachten-van-rwzis}.

\bibitem[Yoshida et~al.(2018)]{yoshida2018sludge}
Yoshida, H., ten Hoeve, M., Christensen, T.H., Bruun, S., Jensen, L.S., Scheutz, C., 2018.
Life cycle assessment of sewage sludge management options including long-term impacts after land application.
Journal of Cleaner Production 174, 538--547.
\url{https://doi.org/10.1016/j.jclepro.2017.10.175}.

\end{thebibliography}
\end{document}


\begin{center}
{\Large\bfseries Supplementary Information\par}
\vspace{14pt}
{\large\bfseries Energy neutrality is not climate neutrality: how nutrient removal shapes emissions from sludge digestion and aeration control\par}
\vspace{14pt}
Chenchen Zhou$^{\mathrm{a},1}$, Jos\'e Matias$^{\mathrm{a},*}$\\[8pt]
\small\begin{minipage}{0.92\textwidth}\raggedright
$^{\mathrm{a}}$Chemical and Biochemical Reactor Engineering and Safety (CREaS), Department of Chemical Engineering, KU Leuven, Jan Pieter de Nayerlaan 5, 2860 Sint-Katelijne-Waver, Belgium\\[3pt]
$^{*}$Corresponding author. E-mail address: jose.matias@kuleuven.be (J. Matias).\\
$^{1}$Present address: Department of Chemical Engineering, Norwegian University of Science and Technology (NTNU), 7491 Trondheim, Norway.
E-mail address: chenchen.zhou@ntnu.no (C. Zhou).
\end{minipage}
\end{center}
\vspace{15pt}
\pdfbookmark[1]{Contents}{contents}
\tableofcontents
\medskip
\noindent\rule{\textwidth}{0.4pt}
\smallskip
\noindent The supplementary material contains 19 tables, 3 figures and 11 numbered equations. The data plotted in the figures are included as ancillary CSV files with this preprint.
\clearpage

\section{Simulation design}
\label{sec:design}
Table~1 in the main text asks four questions about 24 simulations. Each pair shares the same influent and control settings except for the change being tested. The plant either digests sludge before dewatering (AD) or dewaters it directly (DD). Upstream dosing adds external carbon to the first anaerobic reactor (R1). Downstream dosing adds it to the first anoxic reactor (R3). The controllers adjust the actual chemical doses in each simulation.

The controller varies air supply to maintain dissolved oxygen (DO) in R6. Throughout the tables, fixed values of 2.2, 2.0 or 1.5 denote DO setpoints in mg\,O$_2$\,L$^{-1}$. Under ammonium-based aeration control (ABAC), ammonium in R7 determines that setpoint. The acetate factor multiplies only influent acetate. Factors of 1 and 2.76 denote the original and enriched influents, respectively (Section~\ref{sec:si_initialization}).

Each occupied cell of Table~\ref{tab:main_design} represents one simulation. Letters identify the comparisons using that run. For example, AD with the original influent, upstream dosing and a DO setpoint of 2.0 contributes to all four comparisons. There are 20 runs with upstream dosing and four with downstream dosing. Applying two emission factors for iron production to the same doses adds no simulations.

\begin{table}[ht!]
\centering\small
\caption{Simulation matrix for the four comparisons in main-text Table~1.}
\label{tab:main_design}
\begin{tabular}{@{}llccccc@{}}
\toprule
 & & \multicolumn{5}{c}{Influent acetate factor} \\
\cmidrule(l){3-7}
Sludge route & DO control & 1 & 1.5 & 2.0 & 2.76 & 3.5 \\
\midrule
\multicolumn{7}{@{}l}{\emph{Upstream dosing (R1)}} \\
AD & Fixed 2.2 & R, C & C & C & R, C & C \\
AD & Fixed 2.0 & R, L, C, D & C & C & R, L, C, D & C \\
AD & Fixed 1.5 & D & -- & -- & D & -- \\
AD & ABAC & R, D & -- & -- & R, D & -- \\
\addlinespace
DD & Fixed 2.2 & R & -- & -- & R & -- \\
DD & Fixed 2.0 & R, L & -- & -- & R, L & -- \\
DD & ABAC & R & -- & -- & R & -- \\
\midrule
\multicolumn{7}{@{}l}{\emph{Downstream dosing (R3)}} \\
AD & Fixed 2.0 & L & -- & -- & L & -- \\
DD & Fixed 2.0 & L & -- & -- & L & -- \\
\bottomrule
\end{tabular}
\par\smallskip{\footnotesize\raggedright \textbf{R} compares AD with DD. \textbf{L} compares downstream with upstream dosing. \textbf{C} compares DO setpoints of 2.0 and 2.2. \textbf{D} compares ABAC with fixed DO setpoints of 2.0 and 1.5. Dashes mark untested combinations. DO setpoints are in mg\,O$_2$\,L$^{-1}$. The acetate factor multiplies only the acetate concentration.\par}
\end{table}

The principal comparison covers the final 364 days of each run. Unless otherwise stated, reported loads and emissions are totals for that period. Chemical oxygen demand (COD) expresses the oxygen equivalent of organic matter. A tonne of COD therefore denotes oxygen demand rather than the mass of elemental carbon. TN, TP and TSS denote total nitrogen, total phosphorus and total suspended solids, respectively.

We calculated emissions for each simulation using two alternative iron coagulants. Paired results marked PA/IO refer to the pickling-acid and iron-oxide products, respectively (Section~\ref{sec:si_ghg}). Off-site treatment of dewatered sludge is reported separately from operating emissions.

\section{Plant-wide process model}
\label{sec:si_model}

\subsection{Plant configuration and component balances}

\begin{figure}[!htb]
\centering
\begin{tikzpicture}[x=0.86cm,y=0.70cm,>=stealth,
 process/.style={draw,rounded corners=2pt,align=center,font=\scriptsize,
 text width=2.15cm,minimum height=0.8cm,inner sep=4pt},
 flow/.style={->,thick}, liquid/.style={->,densely dashed},
 every node/.style={font=\scriptsize}]
\node[anchor=west,font=\small\bfseries] at (-2.05,3.9) {(a) Water and sludge routes};
\node[process] (pri) at (0,0) {Primary\\clarification\\(Fe dosing)};
\node[process] (bio) at (3.6,0) {Reactors\\1--2 anaerobic\\3--4 anoxic\\5--7 aerated};
\node[process] (sec) at (7.2,0) {Secondary\\settler};
\node[process] (ter) at (10.8,0) {Post-\\precipitation\\(Fe dosing and\\separation)};
\draw[flow] (-2.05,0)--(pri);
\node[left] at (-2.05,0) {Influent};
\draw[flow] (pri)--(bio);
\draw[flow] (bio)--(sec);
\draw[flow] (sec)--(ter);
\draw[flow] (ter)--(12.7,0) node[right] {Effluent};
\node[process] (storm) at (0,2) {Storm tank};
\draw[liquid] (-2.05,0)--(-2.05,2)--(storm);
\fill (-2.05,2) circle (1.3pt);
\draw[liquid] (-2.05,2)--(-2.05,3.15)--(9,3.15)--(9,0);
\node at (6.9,3.45) {Bypass not stored};
\fill (9,0) circle (1.5pt);
\draw[liquid] (storm.east)--(1.8,2)--(1.8,1)--(pri.north east);
\draw[liquid] (sec.south west)--(5.9,-1.55)--(3.6,-1.55)--(bio.south);
\node[fill=white] at (5.05,-1.55) {Return sludge};
\draw[liquid] (bio.north east)--([yshift=13pt]bio.north east)--([yshift=13pt]bio.north west)--(bio.north west);
\node[align=center] at (4.9,2.3) {Internal recycle: reactor 7 $\to$ reactor 3};
\node[process] (feed) at (0,-2.6) {Combined\\sludge feed};
\node[process] (thick) at (7.2,-2.6) {Waste sludge\\thickener};
\draw[flow] (pri.south)--(feed.north) node[midway,right] {Primary sludge};
\draw[flow] (sec.south)--(thick.north);
\draw[flow] (thick.west)--(feed.east) node[midway,above] {Thickened waste sludge};
\node[process] (ad) at (3.6,-5) {AD route:\\digestion};
\node[process] (dewater) at (7.2,-5) {Dewatering};
\node[process] (store) at (10.8,-5) {Dewatering liquor\\storage};
\draw[flow] (feed.south east)--(ad.north west);
\draw[flow] (ad)--(dewater);
\draw[flow] (feed.south)--(0,-6.4)--(7.2,-6.4)--(dewater.south);
\node[fill=white] at (3.6,-6.4) {DD route};
\draw[liquid] (dewater)--(store);
\draw[flow] (dewater.south east)--(8.8,-7.1)--(12.7,-7.1)
 node[right] {To disposal};
\draw[flow] (ter.south east)--(12.7,-1.4)--(12.7,-7.1);
\node[fill=white,align=left] at (12.7,-2.8) {Post-\\precipitation\\sludge};
\draw[liquid] (store.south)--(10.8,-8.5)--(-2.05,-8.5)--(-2.05,-1)--(pri.south west);
\node[fill=white] at (7.9,-8.5) {Liquid returns to primary clarification};
\draw[liquid] (thick.south west)--(5.7,-3.85)--(-2.05,-3.85);
\node[fill=white] at (3.5,-3.85) {Thickener overflow};
\node[anchor=west,font=\small\bfseries] at (-2.05,-10) {(b) AD heat and electricity coupling};
\node[process] (thermal) at (0,-12.1) {Digester temperature\\and reactions};
\node[process,text width=2.65cm] (energy) at (5.4,-12.1) {Gas storage, CHP,\\boiler and flare};
\node[process] (power) at (10.8,-12.1) {Electricity use,\\grid purchases\\and exports};
\draw[flow] (thermal.east)--(energy.west) node[midway,above] {Biogas};
\draw[liquid] (energy.north)--(5.4,-10.9)--(0,-10.9)--(thermal.north);
\node[fill=white] at (2.8,-10.9) {Delivered heat};
\draw[flow] (energy.east)--(power.west) node[midway,above] {CHP power};
\draw[<->,thick] (power.south)--(10.8,-13.7)
 node[below] {Grid (purchases / exports)};
\end{tikzpicture}
\caption{Water and sludge flows (a) and energy recovery with digestion (b). The lower dashed path returns dewatering liquor to primary clarification in both routes. Other dashed arrows show recycle, bypass or delivered heat. CHP denotes combined heat and power.}
\label{fig:si_plant_boundary}
\end{figure}
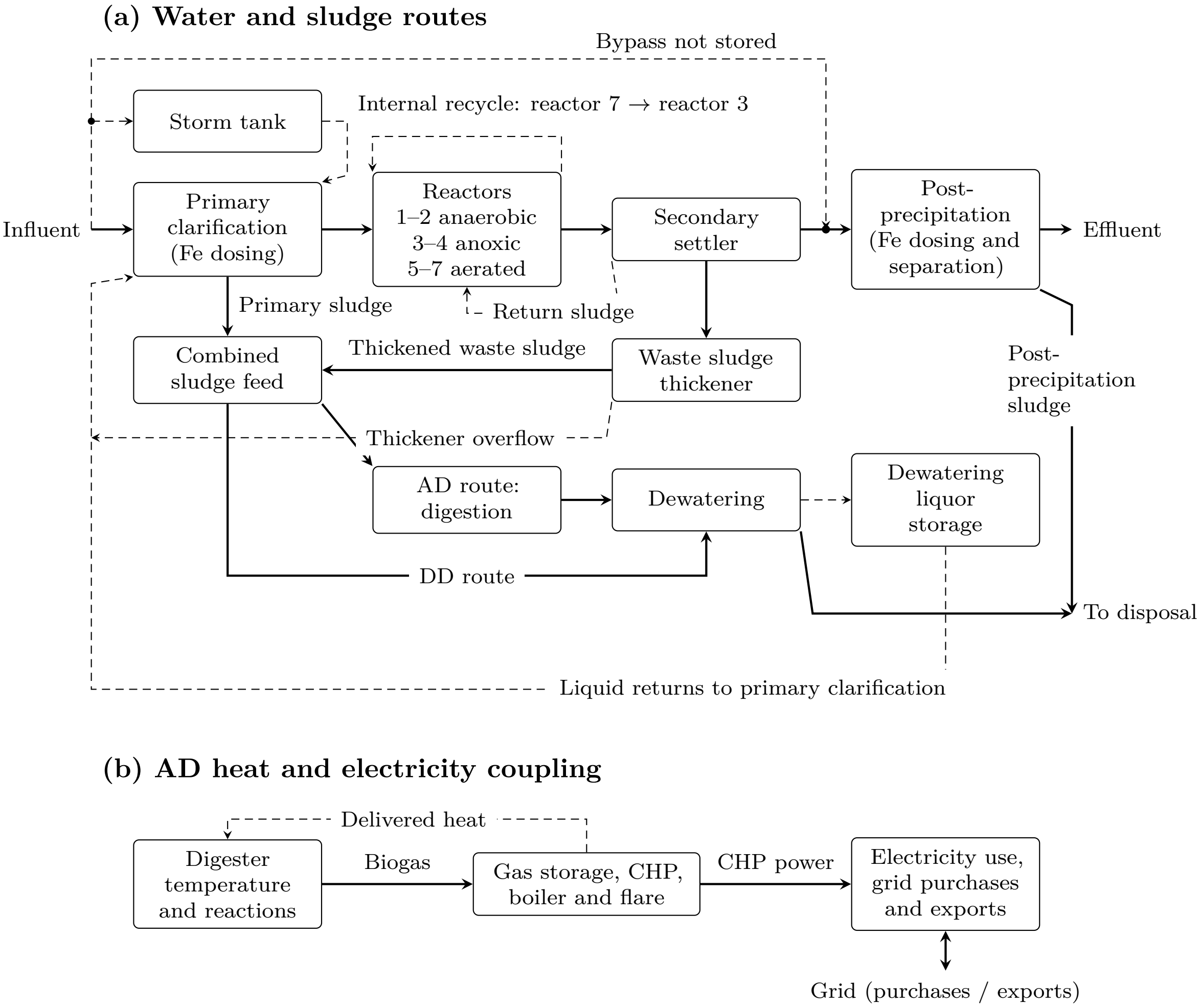

Both routes use the same water line (Table~\ref{tab:si_physical} and Fig.~\ref{fig:si_plant_boundary}). With AD, digestion releases nutrients before dewatering. The separated liquid returns these nutrients to primary clarification.

The original Benchmark Simulation Model No.~2 (BSM2) links activated sludge treatment and digestion based on Anaerobic Digestion Model No.~1 (ADM1) \citep{nopens2010bsm2,batstone2002adm1}. To represent biological phosphorus removal, we used an Activated Sludge Model No.~2d (ASM2d) formulation \citep{henze1999asm2d} with phosphorus, sulfur and iron transformations \citep{floresalsina2016psfe,solon2017phosphorus}. We resolved individual nitrogen reactions to quantify N$_2$O production \citep{solis2022plantwide,lei2025aerationcarbon}.

The anaerobic--anoxic--oxic (A$^2$/O) layout follows BSM2-PSFe-GHG \citep{solis2022plantwide}. Two anaerobic reactors totaling 2000\,m$^3$ precede the original anoxic and aerated zones of 3000 and 9000\,m$^3$, respectively. The zone names describe their design functions. Return sludge from the settler can bring nitrate into R1, so the layout alone does not establish that oxygen, nitrate and nitrite remain negligible throughout R1 and R2 \citep{epa2010nutrient}.

The 57-component system replaces the lumped activated-sludge reactions. It tracks dissolved hydroxylamine (NH$_2$OH), nitric oxide (NO), nitrite (NO$_2^-$) and nitrous oxide (N$_2$O), along with ammonia- and nitrite-oxidizing biomass (AOB and NOB). These components move with the process streams. We integrate the hydraulic delay, seven reactors, ten-layer settler, internal recycle and return sludge together. Each reactor uses the same DO value for reaction rates, aeration feedback and gas transfer.

Particulate settling follows the layered solids-flux model of \citet{takacs1991settler}; dissolved components follow the liquid phase.

The sludge interfaces convert components between model definitions while conserving carbon, nitrogen and phosphorus \citep{nopens2009asmadm,solon2017phosphorus}. We track the four dissolved nitrogen intermediates separately through thickening, liquid storage and primary returns. When their individual concentrations are restored, the corresponding nitrogen is taken from the stream total to avoid counting it twice.

The AD interface converts sludge to ADM1 components without adding digestion reactions for these intermediates. DD separates sludge directly in the activated-sludge representation.

In both routes, dissolved components leave with the dewatering liquor and cake water at their feed concentration, while particulate components follow the fixed capture fraction.

Iron binds phosphate at the point of dosing. We disabled water-line iron redox reactions and the aging, sorption and release reactions of hydrous ferric oxides. Sulfur reactions and solids separation remain active.

\subsubsection{Gas transfer}
Gas transfer uses $K_La_i(T)=K_La_{O_2,15}\,1.024^{T-15}\sqrt{D_i/D_{O_2}}$ and the corresponding dissolved-gas equilibrium concentration.
The diffusivities follow the model code of \citet{lei2025aerationcarbon}: $D_{O_2}=2.12\times10^{-9}$, $D_{N_2O}=1.77\times10^{-9}$ and $D_{NO}=8.7\times10^{-11}$\,m$^2$\,s$^{-1}$.
N$_2$O and NO atmospheric partial pressures are zero, so their equilibrium concentrations are zero; unaerated reactors have zero aeration-driven stripping.

\begin{table}[!htbp]
\centering\small
\caption{Physical settings shared by all simulations.}
\label{tab:si_physical}
\begin{tabularx}{\textwidth}{@{}p{4.5cm}>{\raggedright\arraybackslash}X@{}}
\toprule
Item & Setting \\
\midrule
Reactor volumes, 1--7 & 1000, 1000, 1500, 1500, 3000, 3000 and 3000\,m$^3$ \\
Reactor functions & 1--2 anaerobic; 3--4 anoxic; 5--7 aerated \\
Recycles & Internal recycle: reactor 7 to reactor 3; return sludge: settler underflow to reactor 1 \\
Secondary clarification & Ten-layer settler; dissolved and particulate components retained separately \\
Digester liquid volume & 3400\,m$^3$ \\
Dewatering, both routes & Particulate capture 0.98; cake target 280\,kg dry solids\,m$^{-3}$ \\
Measurements & No P-measurement deadband or fixed delay; post-precipitation response time constant zero \\
\bottomrule
\end{tabularx}
\par\smallskip{\footnotesize\raggedright The seven-reactor layout follows \citet{solis2022plantwide}. The volumes of R3--R7 and the digester, the capture fraction and the cake solids concentration follow BSM2 \citep{gernaey2014benchmarking}.\par}
\end{table}

\FloatBarrier
\subsection{Nitrification and denitrification kinetics}

We split the benchmark reactions into individual nitrogen steps while keeping overall treatment capacity close to the benchmark. Stoichiometry follows \citet{lei2025aerationcarbon}.

\subsubsection{Temperature dependence of ammonia oxidation}
The maximum growth rate $\mu_A$ and decay rate $b_A$ of the benchmark autotroph set the AOB rates. At 10\,$^\circ$C we use 0.35 and 0.05\,d$^{-1}$, respectively \citep{henze1999asm2d}. At 15\,$^\circ$C we use 0.61 and 0.09\,d$^{-1}$. These nominal values, yields and affinities come from the modified ASM2d parameter set \citep{watertap17modified}. WaterTAP lists the rates at 20\,$^\circ$C. Here we follow the benchmark convention and assign them to 15\,$^\circ$C.

For comparison, exponential interpolation from the 10\,$^\circ$C values to $\mu_A(20)=1.0$ and $b_A(20)=0.15$\,d$^{-1}$ gives 0.5916 and 0.0866\,d$^{-1}$ at 15\,$^\circ$C. The adopted values are 3.1\% and 3.9\% higher. For temperature $T$ in $^\circ$C we calculate each rate separately,

\begin{equation}
 p(T)=p(15)\exp\!\left[\frac{\ln[p(15)/p(10)]}{5}(T-15)\right],
 \qquad p\in\{\mu_A,b_A\}.
\end{equation}
\subsubsection{Oxidation of nitrogen intermediates}
Let $q_{\mathrm{AMO}}$ govern ammonia oxidation to hydroxylamine, $\mu_{\mathrm{HAO}}$ the hydroxylamine-oxidation growth process and $q_{\mathrm{HAO}}$ the subsequent NO-oxidation process.
Their mapped coefficients are
\begin{equation}
 q_{\mathrm{AMO}}(T)=\frac{\mu_A(T)}{Y_{\mathrm{AOB}}},\quad
 q_{\mathrm{HAO}}(T)=q_{\mathrm{AMO}}(T),\quad
 \mu_{\mathrm{HAO}}(T)=\rho Y_{\mathrm{AOB}}q_{\mathrm{AMO}}(T),\quad
 b_{\mathrm{AOB}}(T)=b_A(T),
\end{equation}
with $Y_{\mathrm{AOB}}=0.18$\,g\,COD\,(g\,N)$^{-1}$ and $\rho=0.61/(0.18\times1.20)=2.824074$.
Retaining this intermediate-oxidation capacity ratio is a mapping assumption.
The AMO and HAO oxygen half-saturation constants are both 0.5\,mg\,O$_2$\,L$^{-1}$.
The benchmark total-ammonium constant of 1.0\,mg\,N\,L$^{-1}$ is expressed as free ammonia using the adopted pH 7.2 and p$K_a$ 9.25, giving $K_{\mathrm{FA}}=1/(1+10^{9.25-7.2})=0.008834$\,mg\,N\,L$^{-1}$.

NOB kinetics are retained from the extended parameter set: yield 0.08\,g\,COD\,(g\,N)$^{-1}$, growth 0.61\,d$^{-1}$ and decay 0.096\,d$^{-1}$ at 15\,$^\circ$C.
The NOB and two AOB N$_2$O-pathway rate coefficients receive the extended temperature multiplier $1.116^{T-15}$ once.
The two N$_2$O-pathway reference coefficients are retained at 0.01 and 1.0; they are not scaled with the mapped AMO capacity.

\subsubsection{Denitrification kinetics}
Four-step denitrification is mapped to the benchmark's single-step capacity while allowing intermediates to be consumed in subsequent reaction steps.
For heterotrophs, the NO$_3^-$, NO$_2^-$, NO and N$_2$O step factors are 0.32, 0.32, 0.64 and 0.80.
The first factor follows $0.8(8/7)/(20/7)=0.32$, matching the electron-equivalent capacity of the benchmark nitrate-reduction row.
The capacity margins for subsequent steps are declared mapping choices, consistent with the ordering used in ASMG1 \citep{guo2014asmg1}.
For phosphorus-accumulating organisms (PAOs), the factors are scaled by the benchmark PAO-to-heterotroph anoxic factor ratio, $0.6/0.8$, giving 0.24, 0.24, 0.48 and 0.60.
The heterotrophic anoxic carbon half-saturation constants for fermentable substrate and acetate are 4.0\,mg\,COD\,L$^{-1}$, and the heterotroph and PAO oxygen-inhibition constants are 0.2\,mg\,O$_2$\,L$^{-1}$.
NO feedback on nitrite reduction multiplies both heterotrophic and PAO rates by $0.5/(0.5+S_{\mathrm{NO}})$, with concentrations in mg\,N\,L$^{-1}$ \citep{hiatt2008updated}.
The NO-reduction step retains the Haldane term $S_{\mathrm{NO}}/(0.05+S_{\mathrm{NO}}+S_{\mathrm{NO}}^2/0.30)$.
NO inhibition of N$_2$O reduction is omitted.

Gross nitrification growth matches the benchmark within 0.2--0.7\% between 8 and 15\,$^\circ$C, and N$_2$ production and COD use match single-step denitrification within 1--4\%.
The combined AOB/NOB yield is 0.26 against the benchmark's lumped 0.24\,g\,COD\,(g\,N)$^{-1}$.

\subsection{Digester temperature and energy equipment}

The AD plant uses biogas for both heat and electricity. The heat needed to hold the digester at 35\,$^\circ$C affects how much gas is available for electricity generation. DD has no active digester, combined heat and power (CHP) unit or boiler.
\subsubsection{Heat balance}
Digester temperature follows
\begin{equation}
 C_T(T_{k+1}-T_k)=\Delta t_h\left(P_{\mathrm{del},k}+P_{\mathrm{adv},k}+P_{\mathrm{rxn},k}-P_{\mathrm{loss},k}\right),
\end{equation}
where $C_T$ is the liquid heat capacity (kWh\,K$^{-1}$), $\Delta t_h$ is the interval in hours, and the powers in kW are delivered heating, feed heat transfer, reaction heat and losses.
Heat losses follow \citet{pedersen2020heat}.
Hydrolysis uses an activation energy of 64\,000\,J\,mol$^{-1}$ relative to 35\,$^\circ$C.
Methanogenesis is multiplied by $\exp[-\ln2((T-T_a)/5)^2]$, where $T_a$ follows temperature with a 30-day time constant; these three values follow \citet{yuki2024digestion}.
The digester is operated under 35\,$^\circ$C temperature control, at which both factors equal one.

Reaction heat combines 14 enthalpy classes tabulated by \citet{yuki2024digestion} and 11 engineering estimates for added reactions.
COD rates are converted to molar substrate-consumption rates; decay uses a C$_5$H$_7$O$_2$N biomass basis.
Positive enthalpy denotes heat absorption.
Standard 298.15\,K coefficients are retained without heat-capacity correction; proxy species represent biomass and selected solids.
Unresolved acid--base and phase-transfer heats, the latent heat of water vapor and the sensible heat of the outlet gas are omitted.
The electricity results therefore apply to this temperature-controlled heat-demand representation.

\subsubsection{Energy storage and dispatch}
The equipment settings follow the BSM2 energy-management model and its code \citep{miederer2025energy}.
Gas storage holds 1500\,Nm$^3$, initially 600\,Nm$^3$.
Each of two CHP units accepts up to 610\,kW fuel input, with operating load fractions 0.54--1.0 and a six-hour load-change commitment.
The boiler accepts 720\,kW fuel input, with minimum load 0.30, thermal efficiency 0.90 and a one-hour commitment.
A 50\,m$^3$ heat buffer operates between 70 and 80\,$^\circ$C, initially 75\,$^\circ$C; cooler capacity is 500\,kW.
Maintenance outages are disabled.
In every AD simulation, the heat demand is met in every evaluation window.
Over the main evaluation period, the boiler supplies 29.0--34.4\,MWh in addition to CHP heat.

The same supervisor operates all AD cases. It uses measured inventories, current gas production and heat demand to choose CHP and boiler loads. It projects storage levels assuming constant gas inflow, composition and heat demand, without forecasts of influent or electricity demand.

The supervisor can keep the current CHP loads or select new ones. Each candidate must satisfy all existing and new commitments. Predicted gas storage must stay above 150\,Nm$^3$. A change in load also requires a 300\,Nm$^3$ reserve when the starting inventory permits it. The heat buffer must cover demand until the boiler can restart. The boiler request covers both the current step and the one-hour commitment.

\section{Influent and initialization}
\label{sec:si_initialization}

\subsection{Influent composition}
The original influent is generated by the dynamic approach of \citet{gernaey2011influent}, with Flanders rainfall forcing \citep{waterinfo2026data}.
The generator supplies the diurnal, weekly and seasonal shape of flow and composition.
Its load levels are scaled so that the resulting regional archetype matches the public aggregate influent loads reported for Flemish urban wastewater treatment plants \citep{vmm2026loads}.
BOD$_5$ is not calibrated to its aggregate target, and the influent phosphorus speciation follows assumed ratios.
Mean flow is 20\,000\,m$^3$\,d$^{-1}$; flow-weighted COD, TN and TP are 674.102, 56.017 and 10.633\,mg\,L$^{-1}$.
We multiplied influent acetate ($S_A$) from day zero by 1, 1.5, 2, 2.76 or 3.5, leaving flow and all other influent components unchanged. We chose the enrichment factor of 2.76 so that the extra acetate supplied 1.5 times the external carbon dose in a 14-day development run (AD, fixed DO setpoint of 2.2, days 365--379). The simulation used the unrounded factor 2.7590940105663586, raising flow-weighted COD to 720.957\,mg\,L$^{-1}$.

\subsection{Weather data and wastewater temperature}
All external inputs cover 1 January 2023 to 1 September 2024, excluding the endpoint.
Air temperature from Open-Meteo \citep{openmeteo2026historical} and rainfall from Waterinfo \citep{waterinfo2026data} determine the wastewater-temperature proxy.

The most recent 15-minute value is held over each five-minute plant step.
The wastewater-temperature proxy has a 13\,$^\circ$C baseline, 0.45 air-temperature coupling, 72-hour air smoothing, one-hour rainfall lag and six-hour rainfall smoothing.
Rainfall cooling is 0.25\,$^\circ$C per mm\,h$^{-1}$, capped at 2\,$^\circ$C; wastewater temperature is bounded by 6--35\,$^\circ$C.
The smoothing represents heat exchange in the sewer \citep{durrenmatt2014sewer,abdelaal2021sewer}. The resulting temperatures range from 6.8 to 17.6\,$^\circ$C (mean 12.6\,$^\circ$C) over 609 days.
Neither the nutrient controllers nor the energy dispatch use grid intensity.

\subsection{Initial conditions and numerical integration}
Each 609-day simulation starts from the common cold physical state of its sludge route, with nonzero biomass and fresh control memory.
AD and DD share the initial treatment-reactor states while retaining their respective sludge-processing and energy states.
Initial digester and adaptation temperatures are 35\,$^\circ$C.
Within each sludge route, one-time DO-integral compensation gives the simulations the same first actuator commands before their strategies diverge.

The coupled biological system is stiff and is integrated with CVODES through CasADi \citep{andersson2019casadi}, with absolute and relative tolerances of $10^{-10}$ and $10^{-8}$; chemical speciation uses residual tolerance $10^{-12}$.
The plant and equipment interval is $\Delta=1/288$\,d.

\subsection{Evaluation windows}
We use the final 52 weeks of the BSM2 time horizon to include seasonal variability and complete weekly cycles while reducing the influence of initialization. We separately check the effect of including earlier days (Table~\ref{tab:periods}). We evaluate the first 28 days separately because solids accumulate during startup; with the reference DO setpoint, the solids inventory reached about 99\% of its target by day 28. Each interval includes the first day and excludes the upper endpoint.
\begin{table}[!htbp]\small
\caption{Evaluation periods for each 609-day simulation.}\label{tab:periods}
\noindent\begin{tabularx}{\linewidth}{@{}llrX@{}}
\toprule
Window & Days & Length (d) & Purpose\\
\midrule
Startup & $[0,28)$ & 28 & Initial build-up of solids\\
Post-startup & $[28,609)$ & 581 & All operation after startup\\
Main & $[245,609)$ & 364 & Default for all reported comparisons\\
Whole run & $[0,609)$ & 609 & Effect of including startup\\
\bottomrule
\end{tabularx}\end{table}
The combined mass of solids in the reactors and settler starts at 37.7\,t. At a fixed DO setpoint of 2.0, it reaches 98.6--99.3\% of the 65.5\,t target by day 28. This observation motivates our 28-day startup check. The remaining days before day 245 contribute to the post-startup analysis.

\section{Regulatory control and aeration strategies}
\label{sec:si_control}

The TN controller can change its dose when the DO setpoint changes, even with a fixed TN target. All 24 runs share the same settings (Table~\ref{tab:si_control_parameters}).

\subsection{Feedback control laws}
The proportional--integral (PI) controller uses the signed error $e_k$. For example, effluent TN above 10\,mg\,N\,L$^{-1}$ raises the carbon request. A fraction $f_s>0.115$ of solids in the settler raises the return-sludge request.

At each five-minute step ($\Delta=1/288$\,d), gain $K$, bias $b$ and integral state $I_k$ determine the requested action $v_k$. The operator $\sat$ clips a value to the specified interval. We first limit the rate of change to $r$ where applicable, then apply the actuator limits $l$ and $h$. The final term tracks the difference between the applied action $u_k$ and the request. For the flow and DO loops,

\begin{align}
 \delta I_k&=K\Delta e_k/T_i,&
 v_k&=b+Ke_k+I_k+\delta I_k,\notag\\
 v_k^r&=\operatorname{sat}_{[u_{k-1}-r\Delta,\,u_{k-1}+r\Delta]}(v_k),&
 u_k&=\operatorname{sat}_{[l,h]}(v_k^r),\label{eq:si_PI}\\
 I_{k+1}&=I_k+\delta I_k+\Delta(u_k-v_k)/T_t.\notag
\end{align}
Without a rate limit, $v_k^r=v_k$. The times $T_i$ and $T_t$ govern integration and tracking, respectively. The iron controller uses a separate update below.
The return-sludge PI starts without an actuator jump by matching its first command to the common initial command.

\begin{table}[htbp]
\centering\small
\caption{Feedback settings. A positive error increases the requested action.}
\label{tab:si_control_parameters}
\setlength{\tabcolsep}{3pt}
\begin{tabularx}{\textwidth}{@{}>{\raggedright\arraybackslash}Xrrrrrl@{}}
\toprule
Loop and error & $K$ & $b$ & $T_i$ & $T_t$ & Rate & Bounds \\
\midrule
DO: $r_{DO}-S_{O,6}$ & 25 & 120 & 0.002 & 0.001 & None & 0--360 \\
Internal recycle: $4-NO_{x,4}$ & 10000 & 90000 & 0.25 & 0.05 & 100000 & 60000--102230 \\
Carbon: $TN_e-10$ & 0.08 & 0 & 0.2 & 0.1 & None & 0--6 \\
Return sludge: $f_s-0.115$ & 200000 & 20446 & 1 & 0.25 & 100000 & 15000--40000 \\
Waste sludge: $M_s-65500$ & 0.04 & 200 & 2 & 0.5 & 300 & 150--450 \\
Post-precipitation Fe: $TP_e-0.7$ & 12.5 & $F$ & 0.5 & 0.1 & None & 0--900 \\
\bottomrule
\end{tabularx}
\par\smallskip{\footnotesize\raggedright Flows in m$^3$\,d$^{-1}$; Fe in kg\,Fe\,d$^{-1}$; aeration as $K_La_6$ in d$^{-1}$; times in d; rate limits in action units per day; concentration errors in mg\,L$^{-1}$ of the named element. Iron dosing is defined in the text.\par}
\end{table}

\subsection{Aeration, carbon dosing and sludge flows}
The DO controller tracks reactor~6 and sets $K_La_5=K_La_6$ and $K_La_7=0.5K_La_6$. Gain, time constants, open-loop bias (120\,d$^{-1}$) and bounds follow BSM2 \citep{gernaey2014benchmarking}.
Reactors 1--4 are unaerated.
Aeration energy is $E_{\mathrm{aer}}=\sum_i S_{O,\mathrm{sat}}V_iK_La_i/(1.8\times1000)$ in kWh\,d$^{-1}$. We use $S_{O,\mathrm{sat}}=8$\,mg\,O$_2$\,L$^{-1}$, reactor volume $V_i$ and commanded $K_La_i$ at 15\,$^\circ$C \citep{nopens2010bsm2}.
The carbon stream supplies $4\times10^5$\,g\,COD\,m$^{-3}$ as acetate-equivalent $S_A$. Methanol represents supply emissions only. The original BSM2 supplies carbon to its first anoxic tank, the first of five \citep{gernaey2014benchmarking}. In the seven-reactor layout the corresponding point is R3.

We chose upstream dosing as the reference because it gives PAOs access to added acetate before denitrification. Downstream dosing bypasses this opportunity for storage. The same effluent TN controller and iron dosing rules apply at both dosing points. We compared the two dosing points at a DO setpoint of 2.0 for both sludge routes and influents (Section~\ref{si:dosing_point}).

$M_s$ is combined reactor--settler TSS in kg; with 11.5\% of it in the settler, its 65\,500\,kg target corresponds to about 4.1\,g\,TSS\,L$^{-1}$ in the reactors.
NO$_x$ is nitrate plus nitrite nitrogen.
The return-sludge bias equals the default BSM2-PSFe return and reference influent flow of 20\,446\,m$^3$\,d$^{-1}$ \citep{solon2017phosphorus}. The recycle pump limit is five times that flow \citep{gernaey2014benchmarking}.
The recycle gain is that of the BSM2-GHG nitrate loop \citep{floresalsina2014balancing}, and the upper waste-sludge bound is the BSM2 high waste flow \citep{gernaey2014benchmarking}.
Development runs set the reactor-4 NO$_x$ target (days 0--245), $f_s$ target and return-sludge tuning (storm, cold and dry tests), waste-sludge minimum and TN target.

\subsection{Iron dosing at primary clarification and post-precipitation}
Both commands are expressed in kg elemental Fe per day. The first uses the flow and phosphate concentration at primary clarification (subscript $p$). Only phosphate above 1.25\,mg\,P\,L$^{-1}$ enters the load calculation, with $[x]_+=\max(x,0)$. For a molar Fe:P ratio of 1.3 and a phosphorus-to-iron molar mass ratio $\chi=31/55.845$, the command is

\begin{equation}
 M_{Fe,p}=\operatorname{sat}_{[50,250]}
 \left\{\frac{1.3Q_p[PO_{4,p}-1.25]_+}{1000\chi}\right\}.
\end{equation}
At the inlet to post-precipitation (subscript $pre$), the estimated load sets a feedforward dose $F$. This stage assumes 95\% capture of the precipitate, giving
\begin{equation}
 F=\frac{1.3Q_{pre}[PO_{4,pre}-0.1]_+}{0.95\times1000\chi},
\end{equation}
where concentrations are mg\,P\,L$^{-1}$ and flows m$^3$\,d$^{-1}$.
The upper primary bound is the BSM2-PSFe primary metal flow of 0.10\,m$^3$\,d$^{-1}$ at $2.5\times10^6$\,g\,Fe\,m$^{-3}$ \citep{solon2017phosphorus}; the primary Fe:P ratio, the primary floor and the post-precipitation gain were selected in 7- to 28-day development screens.\par Whenever iron is dosed at primary clarification, the primary clarifier uses a chemically enhanced parameter set: the removal-efficiency parameter of the Otterpohl--Freund clarifier model rises from 0.65 to 1.00, with all other parameters unchanged. Because the primary command never falls below 50\,kg\,Fe\,d$^{-1}$, this setting applied throughout every run and in both sludge routes. More particulate COD therefore leaves with primary sludge, which lowers the organic carbon reaching the biological reactors and raises the digester feed in AD. The secondary settler uses the same parameters with and without iron.

The post-precipitation correction uses the signed error $e=TP_e-0.7$:
\begin{equation}
 v=F+12.5e+I,\qquad u=\operatorname{sat}_{[0,900]}(v).
\end{equation}
After command submission, the integral follows the actual command when it differs from the request or the process is unavailable.
Otherwise, integration is held if the signed error would drive an already saturated request further beyond its bound; in all other conditions $I_{k+1}=I_k+\Delta(12.5/0.5)e$.
This rule permits integral recovery when TP falls below target.

\subsection{Ammonium-based aeration control}
The inner DO loop always uses reactor~6. Its setpoint is either fixed at 2.2, 2.0 or 1.5\,mg\,O$_2$\,L$^{-1}$, or supplied by an outer ABAC loop \citep{rieger2014ammonia}. The latter blends the current reactor-7 ammonium measurement $S_k$ with a one-day filtered measurement,

\begin{equation}
 \widehat S_{k+1}=\widehat S_k+(1-e^{-\Delta/\tau_N})(S_k-\widehat S_k),
 \qquad \widetilde S_k=0.5S_k+0.5\widehat S_{k+1}.
\end{equation}
Here $\tau_N=1$\,d, and the filter starts at the first measured reactor-7 ammonium value.
The DO setpoint is $\operatorname{sat}_{[1.5,2.7]}[2.0+1.0(\widetilde S_k-0.8)]$ in mg\,O$_2$\,L$^{-1}$, with ammonium in mg\,N\,L$^{-1}$.
The outer loop has no integral action, and no other signal enters the DO setpoint.

Before the main comparisons we tested gains of 0.10, 0.20, 0.35, 0.50, 0.75 and 1.00 during days 277--291. For each influent, all tests started from the same day-277 state. We retained settings meeting preset tolerances for ammonium, TN and TP relative to the best fixed setpoint. We compared operating emissions with a fixed DO setpoint of 2.0 and ranked each gain by its worst ratio across the two influents and two iron products.

The lowest worst-case ratio occurred at a gain of 1.00. Among fixed DO setpoints of 1.5, 1.8, 2.0, 2.1, 2.2 and 2.7\,mg\,O$_2$\,L$^{-1}$, the same criterion selected 1.5. Both choices lie at the edges of the tested ranges. We had fixed the ABAC bounds, base setpoint and measurement blend in advance. Comparing ABAC with its lower bound of 1.5 tests whether raising the setpoint when ammonium accumulates limits peaks while retaining the savings from lower aeration. The 0.8\,mg\,N\,L$^{-1}$ reference follows \citet{lei2026netzero}.

\section{Emission accounting}
\label{sec:si_ghg}

\subsection{Operating boundary and emission factors}
\label{si:ghg_factors}

Operating greenhouse gas (GHG) emissions include direct gas releases, purchased electricity and the supply of carbon and iron. For the separate off-site treatment scenario, we apply a common emission factor to the dry mass of dewatered sludge (cake) from both routes. Table~\ref{tab:si_GHG_factors} lists the factors for each calculation.

In Eq.~(2) of the main text, $M_{\mathrm{N_2O}}$ and $M_{\mathrm{CH_4}}$ are the masses (kg) released during treatment. The grid term sums purchases over the five-minute steps $k$ of the evaluation period $W$: the purchase rate $E_{\mathrm{imp},k}$ (kWh\,d$^{-1}$) times the step duration $\Delta t=1/288$\,d and the grid intensity $\gamma_k$ of that quarter hour (kg\,CO$_2$e\,kWh$^{-1}$).

\begin{table}[htbp]
\centering\small
\caption{Emission factors for plant operation and the separate sludge treatment scenario.}
\label{tab:si_GHG_factors}
\begin{tabularx}{\textwidth}{@{}>{\raggedright\arraybackslash}p{2.5cm}>{\raggedright\arraybackslash}p{3.6cm}>{\raggedright\arraybackslash}X@{}}
\toprule
Term & Factor & Basis \\
\midrule
N$_2$O and CH$_4$ & 267 and 25.3\,kg\,CO$_2$e/kg gas & Corrected 100-year factors \citep{ipcc2021metrics,ipcc2025errata}; applied to represented emissions \\
Purchased electricity & Time-varying $\gamma_k$ & Belgian generation-weighted proxy; no export credit \\
External carbon & $1.54/1.5$\,kg\,CO$_2$e/kg COD & Methanol-equivalent supply, including production and transport \citep{shahabadi2008thesis,epa2010nutrient} \\
Fe, PA reference & 0.978\,kg\,CO$_2$e/kg Fe & Pickling-acid product \citep{incopa2014coagulants} \\
Fe, IO reference & 2.86\,kg\,CO$_2$e/kg Fe & Iron-oxide product \citep{incopa2014coagulants} \\
\midrule
Sludge treatment & 0.322\,kg\,CO$_2$e/kg dry solids & Incineration, fuel use and transport \\
Post-precipitation solids & Unassigned & Receiving route, moisture and composition unspecified \\
\bottomrule
\end{tabularx}
\par\smallskip{\footnotesize\raggedright Calculations used the unrounded ratios $0.135/0.138$ for PA and $0.395/0.138$ for IO. The sludge treatment factor is derived below.\par}
\end{table}

\Needspace{7\baselineskip}
We integrate gas releases over time. To convert N$_2$O--N mass to N$_2$O mass we multiply by $44/28$.
CHP self-consumption reduces purchased electricity without an additional credit, and exports receive no avoided-emission credit.
The electricity proxy is $\gamma_k=\sum_jP_{j,k}EF_j/\sum_jP_{j,k}$, where $P_j$ is generation by fuel category.
Technology factors draw on \citet{ipcc2014annex3}, with declared mappings to the broader generation categories.
The proxy is a production-based average intensity.

The only represented CH$_4$ emission path is flare slip, configured as zero.
Biogenic CO$_2$ is excluded.
The external-carbon factor also excludes CO$_2$ from reagent oxidation, so it is a lower bound for a fossil reagent.
We included iron added at primary clarification and after biological treatment.

\subsection{Off-site treatment of dewatered sludge}
The off-site sludge treatment scenario starts with the digested-sludge incineration inventory of \citet{tonini2019phosphorus}: per wet tonne at 25\% dry solids, 0.26\,kg N$_2$O, 38.1609\,MJ natural gas, 66\,kWh demand and 67\,kWh generation.
The self-use-first convention covers this electricity demand, with no credit for the remaining 1\,kWh.
Adding a 100-km haul \citep{ravi2022sludge} gives the following factor in kg\,CO$_2$e per kg of dry solids. The three terms cover N$_2$O, fuel and transport, respectively.
\begin{equation}
 e_{\mathrm{cake}}^{\mathrm{ref}}=
 \frac{0.26}{250}267+
 \frac{38.1609}{250}(0.0656027778)+
 \frac{100}{1000(0.28)}(0.09502)\approx 0.32162956.
\end{equation}
The fuel factor is kg\,CO$_2$e/MJ natural gas and the freight factor kg\,CO$_2$e/tonne-km, combining UK factors for direct and supply-chain emissions \citep{uk2025ghgfactors}.
The treatment inventory's 25\% solids fraction normalizes its dry-solids basis; transport separately assumes 28\% solids and wet density 1000\,kg\,m$^{-3}$.
We used the simulated mass of suspended solids in the dewatered sludge as its dry mass and applied the same emission factor to both sludge routes.
Post-precipitation solids remain a separate unassigned disposal term, as do unquantified auxiliaries and other residual activities.

\section{Effluent quality}
\label{sec:si_events}
\label{si:events}

\subsection{Daily and interval criteria}\enlargethispage{8pt}
All 24 runs met the daily criteria after startup. In every run, however, at least one five-minute ammonium peak exceeded 4\,mg\,N\,L$^{-1}$ during the final 52 weeks.

Main-text Table~4 uses the Directive's sample concentrations for five-day biochemical oxygen demand (BOD$_5$), COD and TSS \citep{eu2024uwwtd}. We applied the benchmark's instantaneous ammonium threshold \citep{gernaey2014benchmarking,solon2017phosphorus} to daily means. All daily tests use flow-weighted means over $[d,d+1)$ from day zero. Equality passes.

For TN and TP we use the annual-mean criteria in Table~3. Each longer-term test accepts either concentration or percentage removal. Removal compares loads over the same interval. Inflow excludes internal returns and purchased carbon. Final discharge includes unstored bypass after post-precipitation.

All daily exceedances involved ammonium during startup (Table~\ref{tab:si_daily_events}). The first entry gives a daily mean of 10.631\,mg\,N\,L$^{-1}$ on day zero. Only the last four runs used downstream dosing.

\begingroup\small\setlength{\tabcolsep}{4pt}\renewcommand{\arraystretch}{0.91}
\begin{longtable}{@{}lllp{9.1cm}@{}}
\caption{Days with mean ammonium above 4\,mg\,N\,L$^{-1}$. Parentheses give the daily mean in mg\,N\,L$^{-1}$.}\label{tab:si_daily_events}\\
\toprule Route & Acetate factor & DO control & Exceedance day (concentration) \\ \midrule
\endfirsthead
\toprule Route & Acetate factor & DO control & Exceedance day (concentration) \\ \midrule
\endhead
\multicolumn{4}{l}{\bfseries Sludge route comparison, upstream dosing (R1)}\\*
AD & 1 & 2.0 & 0 (10.631), 1 (4.873), 2 (4.549), 3 (6.830), 4 (4.363), 9 (4.271) \\
AD & 1 & 2.2 & 0 (10.288), 1 (4.523), 2 (4.169), 3 (6.371) \\
AD & 1 & ABAC & 0 (9.588), 3 (5.493) \\
DD & 1 & 2.0 & 0 (10.139), 3 (4.932) \\
DD & 1 & 2.2 & 0 (9.799), 3 (4.629) \\
DD & 1 & ABAC & 0 (9.105), 3 (4.057) \\
AD & 2.76 & 2.0 & 0 (10.121), 3 (6.179), 4 (4.044), 9 (4.173) \\
AD & 2.76 & 2.2 & 0 (9.754), 3 (5.776) \\
AD & 2.76 & ABAC & 0 (9.003), 3 (5.011) \\
DD & 2.76 & 2.0 & 0 (9.630), 3 (4.234) \\
DD & 2.76 & 2.2 & 0 (9.268) \\
DD & 2.76 & ABAC & 0 (8.530) \\
\multicolumn{4}{l}{\bfseries Additional acetate levels, upstream dosing (R1)}\\*
AD & 1.5 & 2.0 & 0 (10.483), 1 (4.571), 2 (4.335), 3 (6.648), 4 (4.275), 9 (4.242) \\
AD & 1.5 & 2.2 & 0 (10.131), 1 (4.231), 3 (6.207) \\
AD & 2.0 & 2.0 & 0 (10.338), 1 (4.289), 2 (4.124), 3 (6.463), 4 (4.184), 9 (4.214) \\
AD & 2.0 & 2.2 & 0 (9.980), 3 (6.038) \\
AD & 3.5 & 2.0 & 0 (9.911), 3 (5.904), 9 (4.135) \\
AD & 3.5 & 2.2 & 0 (9.537), 3 (5.522) \\
\multicolumn{4}{l}{\bfseries Additional low fixed setpoint, upstream dosing (R1)}\\*
AD & 1 & 1.5 & 0 (11.726), 1 (6.019), 2 (5.823), 3 (8.335), 4 (5.751), 9 (5.350), 10 (4.254), 11 (4.461), 18 (4.245), 22 (4.706), 25 (4.153) \\
AD & 2.76 & 1.5 & 0 (11.283), 1 (5.055), 2 (4.752), 3 (7.493), 4 (5.330), 9 (5.226), 10 (4.161), 11 (4.469), 18 (4.272), 22 (4.695), 25 (4.108) \\
\multicolumn{4}{l}{\bfseries Downstream dosing (R3)}\\*
AD & 1 & 2.0 & 0 (10.587), 1 (4.851), 2 (4.602), 3 (6.922), 4 (4.462), 9 (4.422) \\
AD & 2.76 & 2.0 & 0 (10.086), 3 (6.228), 4 (4.096), 9 (4.227) \\
DD & 1 & 2.0 & 0 (10.095), 3 (4.971) \\
DD & 2.76 & 2.0 & 0 (9.596), 3 (4.235) \\
\bottomrule
\end{longtable}
\endgroup

\Needspace{0.88\textheight}
\subsection{Five-minute peaks}
Table~\ref{tab:si_short_peaks} reports the maxima for the same 24 simulations. In AD with original influent and upstream dosing, ABAC lowers the peak from 8.263 to 6.862\,mg\,N\,L$^{-1}$ relative to a fixed DO setpoint of 1.5 (Fig.~\ref{fig:si_DO_episode}). Post-startup maxima also include days 28--244.
\begingroup\renewcommand{\arraystretch}{0.92}\setlength{\intextsep}{7pt}\begin{table}[H]\centering\small
\caption{Five-minute peaks for ammonium and TN (mg\,N/L) and TP (mg\,P/L).}\label{tab:si_short_peaks}
\setlength{\tabcolsep}{4pt}
\begin{tabularx}{\textwidth}{@{}ll>{\raggedright\arraybackslash}Xrrrr@{}}
\toprule Route & Acetate & DO control & \shortstack{Post-startup\\NH$_4$--N} & \shortstack{Main\\NH$_4$--N} & \shortstack{Main\\TN} & \shortstack{Main\\TP} \\ \midrule
\multicolumn{7}{l}{\bfseries Sludge route comparison, upstream dosing (R1)}\\*
AD & 1 & 2.0 & 8.516 & 7.629 & 15.395 & 0.961 \\
AD & 1 & 2.2 & 8.290 & 7.431 & 15.456 & 0.952 \\
AD & 1 & ABAC & 7.842 & 6.862 & 15.803 & 1.035 \\
DD & 1 & 2.0 & 7.421 & 5.380 & 14.359 & 1.881 \\
DD & 1 & 2.2 & 7.419 & 5.156 & 14.424 & 1.924 \\
DD & 1 & ABAC & 7.428 & 4.835 & 14.168 & 1.746 \\
AD & 2.76 & 2.0 & 8.126 & 7.078 & 14.930 & 1.253 \\
AD & 2.76 & 2.2 & 7.948 & 6.856 & 14.974 & 1.246 \\
AD & 2.76 & ABAC & 7.565 & 6.294 & 15.282 & 1.272 \\
DD & 2.76 & 2.0 & 7.432 & 6.075 & 12.082 & 1.174 \\
DD & 2.76 & 2.2 & 7.429 & 5.866 & 12.174 & 1.179 \\
DD & 2.76 & ABAC & 7.440 & 5.510 & 12.171 & 1.114 \\
\multicolumn{7}{l}{\bfseries Additional acetate levels, upstream dosing (R1)}\\*
AD & 1.5 & 2.0 & 8.468 & 7.461 & 15.263 & 1.086 \\
AD & 1.5 & 2.2 & 8.296 & 7.260 & 15.320 & 1.082 \\
AD & 2.0 & 2.0 & 8.324 & 7.299 & 15.130 & 1.101 \\
AD & 2.0 & 2.2 & 8.155 & 7.093 & 15.182 & 1.095 \\
AD & 3.5 & 2.0 & 7.962 & 7.024 & 14.762 & 1.288 \\
AD & 3.5 & 2.2 & 7.778 & 6.774 & 14.795 & 1.278 \\
\multicolumn{7}{l}{\bfseries Additional low fixed setpoint, upstream dosing (R1)}\\*
AD & 1 & 1.5 & 8.972 & 8.263 & 15.289 & 1.064 \\
AD & 2.76 & 1.5 & 8.557 & 7.793 & 14.729 & 1.237 \\
\multicolumn{7}{l}{\bfseries Downstream dosing (R3)}\\*
AD & 1 & 2.0 & 7.483 & 6.050 & 15.546 & 2.187 \\
AD & 2.76 & 2.0 & 7.606 & 6.633 & 14.938 & 1.578 \\
DD & 1 & 2.0 & 7.420 & 5.322 & 14.128 & 2.477 \\
DD & 2.76 & 2.0 & 7.432 & 6.074 & 12.062 & 1.176 \\
\bottomrule\end{tabularx}\end{table}
\setlength{\intextsep}{3pt}
\begin{figure}[H]\small
\centering
\includegraphics[width=0.71\textwidth]{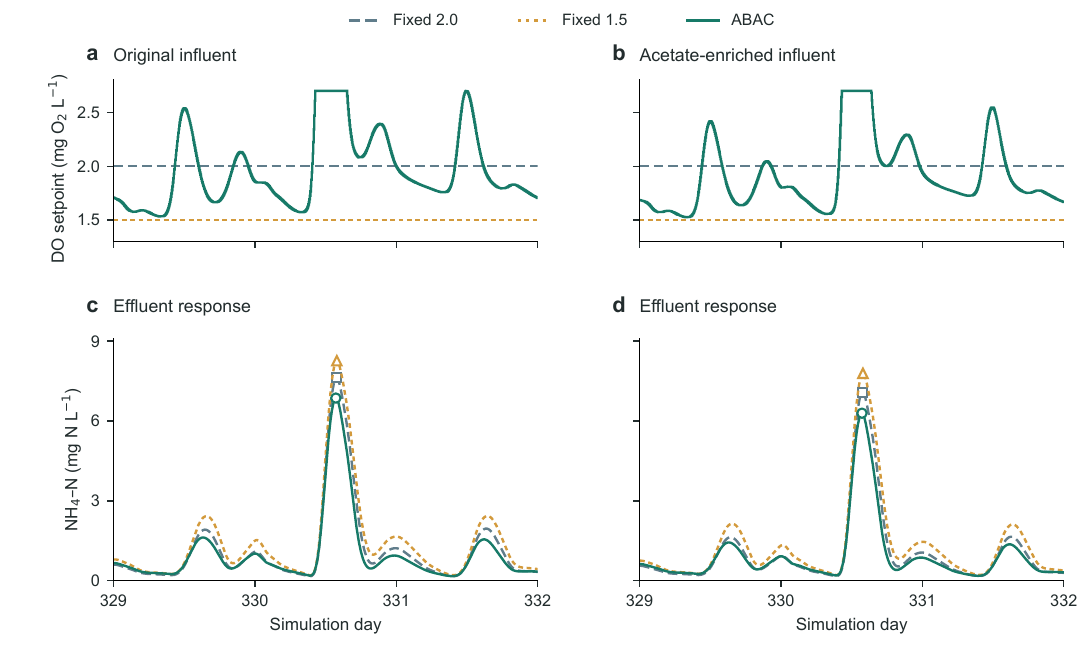}
\caption{DO setpoints and effluent ammonium during the largest peaks in the six AD runs (days 329--332).}
\label{fig:si_DO_episode}
\end{figure}\endgroup

\FloatBarrier
\clearpage
\section{Sludge routes and carbon dosing}
\label{sec:si_results}

\subsection{Sludge route comparison at a fixed DO setpoint of 2.2 and under ABAC}
\label{si:route_accounts}

AD has higher operating emissions than DD for both influents and both iron products (Table~\ref{tab:si_route22}). With digestion, total electricity demand is higher but grid purchases are lower because biogas supplies part of the demand. The extra carbon and direct N$_2$O emissions outweigh the saving on purchased electricity. The final two rows show how adding off-site sludge treatment changes the result for enriched influent.

\begin{table}[htbp]
\centering\small
\caption{AD minus DD with upstream dosing. Negative values indicate a smaller quantity with AD.}
\label{tab:si_route22}
\setlength{\tabcolsep}{4pt}
\begin{tabularx}{\textwidth}{@{}>{\raggedright\arraybackslash}Xrrrr@{}}
\toprule & \multicolumn{2}{c}{Setpoint 2.2} & \multicolumn{2}{c}{ABAC} \\
Quantity & Original & Acetate-enriched & Original & Acetate-enriched \\
\midrule
Electricity demand (MWh) & $528.18$ & $458.59$ & $518.56$ & $441.10$ \\
Purchased electricity (MWh) & $-1668.07$ & $-1730.81$ & $-1605.75$ & $-1671.92$ \\
Aeration electricity (MWh) & $288.57$ & $225.99$ & $281.11$ & $209.05$ \\
External carbon (t COD) & $700.00$ & $360.61$ & $645.41$ & $296.02$ \\
Fe (t Fe) & $-3.47$ & $27.06$ & $3.70$ & $27.71$ \\
N$_2$O (kg gas) & $219.00$ & $161.95$ & $265.42$ & $195.87$ \\
$G_{op}^{PA}$ (t CO$_2$e) & $544.44$ & $202.16$ & $516.41$ & $153.59$ \\
$G_{op}^{IO}$ (t CO$_2$e) & $537.89$ & $253.13$ & $523.38$ & $205.79$ \\
Cake-reference term (t CO$_2$e) & $-309.81$ & $-373.90$ & $-320.12$ & $-382.71$ \\
$G_{op}^{PA}+G_{cake}^{ref}$ (t CO$_2$e) & $234.63$ & $-171.74$ & $196.29$ & $-229.12$ \\
$G_{op}^{IO}+G_{cake}^{ref}$ (t CO$_2$e) & $228.09$ & $-120.77$ & $203.26$ & $-176.92$ \\
\bottomrule
\end{tabularx}
\par\smallskip{\footnotesize\raggedright $G_{op}$ excludes off-site sludge treatment. PA and IO denote the two iron products defined in Table~\ref{tab:si_GHG_factors}. For a fixed DO setpoint of 2.0 see Table~\ref{tab:si_dosing}.\par}
\end{table}

\Needspace{14\baselineskip}
\subsection{Influent acetate and dosing point at a fixed DO setpoint of 2.0}
\label{si:process_accounts}
\label{si:dosing_point}

Table~\ref{tab:si_dosing} separates the AD minus DD difference (panel A) from the quantities for AD and DD (panels B and C). For the original influent in AD, switching from upstream to downstream dosing cuts external carbon from 709.68 to 360.79\,t\,COD while total iron increases from 65.12 to 97.71\,t\,Fe. Mean TN changes by only 0.001\,mg\,N\,L$^{-1}$.

\clearpage
With the original influent and PA iron, the operating emissions gap between AD and DD falls from 537.66 to 174.41\,t\,CO$_2$e. The reduction is $(537.66-174.41)/537.66=67.6\%$. The four combinations of influent and iron product give the 57--83\% range in the main text.

With upstream dosing in AD, enrichment adds about 339\,t\,COD in the wastewater, while external dosing falls by $709.68-341.39=368.29$\,t\,COD. The two inputs together supply about 29\,t\,COD less. Net nitrogen gas formation changes little because heterotrophs produce 9.25\,t more N as gas while phosphorus-accumulating organisms (PAOs) produce 8.36\,t less.

\begingroup\renewcommand{\arraystretch}{1.15}
\begin{table}[!htbp]
\centering\small
\caption{Upstream dosing (R1) and downstream dosing (R3) at a fixed DO setpoint of 2.0. Panel A gives AD minus DD. Panels B and C report the corresponding plant totals.}
\label{tab:si_dosing}
\setlength{\tabcolsep}{4pt}
\begin{tabularx}{\textwidth}{@{}>{\raggedright\arraybackslash}Xrrrr@{}}
\toprule & \multicolumn{2}{c}{Original} & \multicolumn{2}{c}{Acetate-enriched} \\
Quantity & R1 & R3 & R1 & R3 \\
\midrule
\multicolumn{5}{@{}l}{\bfseries A. AD minus DD at the same dosing point} \\
Purchased electricity (MWh) & $-1656.52$ & $-1626.24$ & $-1719.19$ & $-1703.91$ \\
External carbon (t COD) & 680.74 & 337.59 & 339.65 & 199.18 \\
Fe (t Fe) & $-1.50$ & 28.74 & 27.26 & 35.37 \\
N$_2$O (kg gas) & 253.86 & 87.72 & 181.63 & 101.85 \\
$G_{op}^{PA}$ (t CO$_2$e) & 537.66 & 174.41 & 187.84 & 32.06 \\
$G_{op}^{IO}$ (t CO$_2$e) & 534.83 & 228.55 & 239.20 & 98.70 \\
Cake-reference term (t CO$_2$e) & $-312.69$ & $-377.13$ & $-376.51$ & $-400.34$ \\
$G_{op}^{PA}+G_{cake}^{ref}$ (t CO$_2$e) & 224.97 & $-202.72$ & $-188.66$ & $-368.28$ \\
$G_{op}^{IO}+G_{cake}^{ref}$ (t CO$_2$e) & 222.14 & $-148.58$ & $-137.30$ & $-301.63$ \\
$g^*$, PA/IO (kg CO$_2$e\,kWh$^{-1}$) & 0.462/0.460 & 0.245/0.278 & 0.247/0.276 & 0.156/0.195 \\
$g^*$ with export credit, PA/IO & 0.379/0.378 & 0.206/0.234 & 0.203/0.228 & 0.130/0.163 \\
Required cut in supply factor, PA/IO (\%) & 76.9/76.5 & 50.3/65.9 & 53.9/68.6 & 15.7/48.3 \\
\bottomrule
\end{tabularx}
\par\smallskip{\footnotesize\raggedright $g^*$ is the grid intensity at which operating emissions are equal. The last row shows how much the emission factor per kg COD of external carbon must fall for AD and DD to break even at Belgian grid intensities, with doses held fixed. Each pair gives PA then IO.\par}
\end{table}
\clearpage
\noindent\textbf{Table~\ref{tab:si_dosing} (continued).} Values for AD and DD at a fixed DO setpoint of 2.0 by influent and dosing point.
\par\medskip
\small\setlength{\tabcolsep}{4pt}\renewcommand{\arraystretch}{1.10}
\noindent\begin{tabularx}{\textwidth}{@{}>{\raggedright\arraybackslash}Xrrrr@{}}
\toprule & \multicolumn{2}{c}{Original} & \multicolumn{2}{c}{Acetate-enriched} \\
Quantity & R1 & R3 & R1 & R3 \\
\midrule
\multicolumn{5}{@{}l}{\bfseries B. Digestion plant (AD)} \\
Extra influent acetate relative to original (t COD) & 0 & 0 & 339 & 339 \\
Operating emissions, PA (t CO$_2$e) & 921.22 & 553.46 & 536.57 & 380.68 \\
Operating emissions, IO (t CO$_2$e) & 1043.90 & 737.55 & 659.74 & 519.15 \\
External carbon (t COD) & 709.68 & 360.79 & 341.39 & 200.85 \\
Primary clarification Fe (t Fe) & 65.05 & 52.32 & 64.53 & 60.22 \\
Post-precipitation Fe (t Fe) & 0.07 & 45.39 & 0.85 & 13.27 \\
Total Fe (t Fe) & 65.12 & 97.71 & 65.37 & 73.49 \\
Aeration electricity (MWh) & 1462.84 & 1401.82 & 1458.64 & 1433.32 \\
Heterotrophic aerobic $S_F/S_A$ uptake (t COD) & 1986.31 & 2127.67 & 2006.25 & 2062.47 \\
Heterotrophic anoxic $S_F/S_A$ uptake (t COD) & 1290.72 & 1782.78 & 1363.68 & 1572.72 \\
PAO acetate storage as PHA (t COD) & 953.38 & 139.19 & 845.36 & 500.17 \\
PAO net polyphosphate formation (t P) & 36.43 & 6.64 & 35.53 & 26.30 \\
Heterotrophic net N$_2$ formation (t N) & 152.47 & 214.35 & 161.72 & 188.08 \\
PAO net N$_2$ formation (t N) & 57.47 & 7.92 & 49.11 & 27.57 \\
Total net N$_2$ formation (t N) & 209.94 & 222.27 & 210.83 & 215.65 \\
Dewatering-liquor NH$_4$--N (t N) & 83.22 & 75.07 & 82.44 & 79.17 \\
Dewatering-liquor PO$_4$--P (t P) & 35.77 & 18.43 & 34.98 & 28.70 \\
Cake P (t P) & 67.66 & 46.60 & 66.79 & 60.10 \\
Post-precipitation captured P (t P) & 6.88 & 26.49 & 7.25 & 12.66 \\
Effluent P (t P) & 2.64 & 4.51 & 3.10 & 4.35 \\
N$_2$O (kg gas) & 425.03 & 255.89 & 401.04 & 321.09 \\
N$_2$O emission factor (\% of boundary-influent N) & 0.067 & 0.040 & 0.063 & 0.050 \\
Mean effluent TN (mg\,N\,L$^{-1}$) & 9.902 & 9.901 & 9.918 & 9.909 \\
Mean effluent TP (mg\,P\,L$^{-1}$) & 0.358 & 0.612 & 0.420 & 0.590 \\
Five-minute NH$_4$--N peak (mg\,N\,L$^{-1}$) & 7.63 & 6.05 & 7.08 & 6.63 \\
Five-minute TP peak (mg\,P\,L$^{-1}$) & 0.96 & 2.19 & 1.25 & 1.58 \\
\midrule
\multicolumn{5}{@{}l}{\bfseries C. Direct dewatering plant (DD)} \\
External carbon (t COD) & 28.93 & 23.20 & 1.74 & 1.67 \\
Fe (t Fe) & 66.62 & 68.98 & 38.11 & 38.12 \\
Mean effluent TN (mg\,N\,L$^{-1}$) & 8.829 & 8.758 & 7.478 & 7.475 \\
Mean effluent TP (mg\,P\,L$^{-1}$) & 0.621 & 0.619 & 0.384 & 0.385 \\
\bottomrule
\end{tabularx}
\par\smallskip{\footnotesize\raggedright Totals use unrounded inputs. $S_F$ and $S_A$ denote fermentable substrate and acetate. PAO denotes phosphorus-accumulating organism. PHA denotes polyhydroxyalkanoate. The N$_2$O emission factor is the share of influent nitrogen emitted as N$_2$O--N.\par}
\endgroup

We integrated model rates and applied the corresponding stoichiometric coefficients. Uptake includes biomass formation. Net polyphosphate formation includes storage and decay. Gross polyhydroxyalkanoate (PHA) storage includes carbon from the wastewater and the external dose. It counts carbon each time it is stored, even if it is consumed later.

For the original influent in Fig.~5c of the main text, switching to downstream dosing reduces phosphorus in cake by $67.66-46.60=21.06$\,t\,P. Capture at post-precipitation increases by $26.49-6.88=19.61$\,t\,P. These entries are phosphorus masses. The effluent TP row reports a concentration.

\FloatBarrier

\Needspace{0.24\textheight}
\subsection{Corrections for unequal nutrient removal}
\label{si:equal_tn}

DD achieved lower mean effluent TN in every paired comparison. Table~\ref{tab:si_equal_tn} estimates the minimum extra carbon needed for AD to match that removal. This is a calculation on the recorded loads, with no controller retuning.

We estimate the extra nitrogen load as $\Delta N=(R_{\mathrm{DD}}-R_{\mathrm{AD}})L_{\mathrm{TN},i}/100$. Here $R$ is the percentage of TN removed over the interval. We approximate the incoming load $L_{\mathrm{TN},i}$ from mean flow and flow-weighted influent TN over 364 days. For a heterotrophic yield $Y_H=0.625$, the minimum carbon dose is $\Delta M_C=2.86\Delta N/(1-Y_H)$. This ignores carbon consumed aerobically or stored by PAOs.

With original influent, upstream dosing and a fixed DO setpoint of 2.0, removing an extra 7.97\,t\,N requires at least 60.8\,t\,COD, adding 62.4\,t\,CO$_2$e. In the simulated comparison the two routes differed by 680.74\,t\,COD of external carbon and 41.05\,t\,N of net N$_2$ formation. Their ratio, 16.59\,g\,COD per g N, is about twice the stoichiometric minimum. Per unit of additional nitrogen returned in dewatering liquor (80.82\,t\,N), the extra dose was 8.42\,g\,COD per g N, or 8.65\,kg\,CO$_2$e per kg N from carbon supply. The two ratios differ because the returned nitrogen circulates. In AD, nitrogen that DD sent off site with the dewatered sludge returned to the water line instead; AD converted 41.05\,t\,N more to N$_2$ and discharged slightly more in the effluent. Both describe the response of this plant and controller, not a stoichiometric requirement that transfers to other plants.

With enriched influent and downstream dosing, matching TN adds at least 141.4\,t\,CO$_2$e to AD. The uncorrected gap is only 32.06\,t\,CO$_2$e (Table~\ref{tab:si_dosing}, PA). The correction therefore exceeds four times that gap.

\begin{table}[htbp]
\centering\small\renewcommand{\arraystretch}{0.98}
\caption{Minimum additional carbon and emissions for AD to match DD nitrogen removal.}
\label{tab:si_equal_tn}
\setlength{\tabcolsep}{4pt}
\begin{tabularx}{\textwidth}{@{}>{\raggedright\arraybackslash}Xrrrrrr@{}}
\toprule
Case & TN AD & TN DD & $\Delta N$ & $\Delta M_C$ & $\Delta G$ & Share \\
\midrule
\multicolumn{7}{@{}l}{\emph{Upstream dosing (R1)}}\\*
Original, DO 2.0 & 9.902 & 8.829 & 7.97 & 60.8 & 62.4 & 11.6 \\
Original, DO 2.2 & 9.911 & 8.881 & 7.66 & 58.4 & 60.0 & 11.0 \\
Original, ABAC & 9.908 & 8.699 & 8.99 & 68.5 & 70.4 & 13.6 \\
Acetate-enriched, DO 2.0 & 9.918 & 7.478 & 18.10 & 138.1 & 141.8 & 75.5 \\
Acetate-enriched, DO 2.2 & 9.919 & 7.542 & 17.64 & 134.5 & 138.1 & 68.3 \\
Acetate-enriched, ABAC & 9.921 & 7.321 & 19.29 & 147.2 & 151.1 & 98.4 \\
\midrule
\multicolumn{7}{@{}l}{\emph{Downstream dosing (R3)}}\\*
Original, DO 2.0 & 9.901 & 8.758 & 8.50 & 64.8 & 66.5 & 38.2 \\
Acetate-enriched, DO 2.0 & 9.909 & 7.475 & 18.06 & 137.7 & 141.4 & 441.1 \\
\bottomrule
\end{tabularx}
\par\smallskip{\footnotesize\raggedright TN in mg\,N\,L$^{-1}$; $\Delta N$ in t\,N, $\Delta M_C$ in t\,COD and $\Delta G$ in t\,CO$_2$e added to AD at the stoichiometric minimum; share, $\Delta G$ as a percentage of the reported $G_{op}^{PA}$ increase.\par}
\end{table}

At a fixed DO setpoint of 2.0 with the original influent and upstream dosing, DD discharged 1.94\,t\,P more than AD. At a molar Fe:P ratio of 1.3 and 95\% capture, removing it would add 4.77\,t\,Fe or 4.7--13.7\,t\,CO$_2$e (PA/IO) to DD.

With enriched influent, AD discharged more total phosphorus. Mean TP was 0.420 versus 0.384\,mg\,P\,L$^{-1}$ with upstream dosing and 0.590 versus 0.385\,mg\,P\,L$^{-1}$ with downstream dosing. The same calculation adds 3.74\,t\,Fe to AD for downstream dosing.

\section{Aeration and external carbon demand}
\label{sec:si_oxygen}

\subsection{Oxygen returned with the internal recycle}

The decrease in recycled oxygen primarily reflects lower oxygen concentrations in the return flow. With the original influent, lowering the DO setpoint from 2.2 to 2.0 slightly increases mean recycle flow. Yet the oxygen load falls from 58.43 to 51.29\,t and the external dose falls by 21.48\,t\,COD (Table~\ref{tab:oxygen}). The same pattern appears with enriched influent.

We used the recorded internal recycle flow $Q_{\mathrm{int},k}$ (m$^3$\,d$^{-1}$) from reactor 7 to reactor 3 and the end-of-step reactor-7 DO concentration $S_{\mathrm{O},7,k}$ (mg\,L$^{-1}$). Over 104\,832 five-minute steps, the oxygen load in tonnes was
\begin{equation}
 L_{\mathrm{O_2}}=10^{-6}\sum_{k\in W} Q_{\mathrm{int},k} S_{\mathrm{O},7,k}\,\Delta t .
\end{equation}
Here $W$ is the main evaluation period and $\Delta t=1/288$\,d. The NO$_x$ calculation uses nitrate plus nitrite as N. These loads include repeated passes through the reactors. Replacing end-of-step DO by start-of-step DO changed each total by less than 0.002\,t. Recycle flow and reactor DO are time means. Effluent values are flow-weighted means.

\begin{table}[ht!]
\centering\small
\caption{Internal recycle, purchased carbon and effluent quality in AD with upstream dosing.}
\label{tab:oxygen}
\setlength{\tabcolsep}{4pt}
\begin{tabular}{@{}lrrrrrrr@{}}
\toprule
DO control & Flow & O$_2$ & NO$_x$ & DO in R3 & Dose & TN & NH$_4$--N\\
 & m$^3$/d & t O$_2$ & t N & mg O$_2$/L & t COD & mg N/L & mg N/L\\
\midrule
\multicolumn{8}{@{}l}{\emph{Original influent}}\\
Fixed 2.2 & 98\,962 & 58.43 & 267.99 & 0.0226 & 731.16 & 9.911 & 0.534\\
Fixed 2.0 & 99\,085 & 51.29 & 266.79 & 0.0197 & 709.68 & 9.902 & 0.572\\
Fixed 1.5 & 99\,326 & 34.25 & 263.02 & 0.0129 & 632.18 & 9.898 & 0.710\\
ABAC & 98\,991 & 39.12 & 267.18 & 0.0147 & 669.50 & 9.908 & 0.538\\
\midrule
\multicolumn{8}{@{}l}{\emph{Acetate-enriched influent}}\\
Fixed 2.2 & 97\,220 & 58.26 & 266.04 & 0.0226 & 362.65 & 9.919 & 0.475\\
Fixed 2.0 & 97\,310 & 51.20 & 265.19 & 0.0196 & 341.39 & 9.918 & 0.509\\
Fixed 1.5 & 97\,408 & 34.22 & 261.23 & 0.0129 & 271.17 & 9.916 & 0.637\\
ABAC & 97\,286 & 38.46 & 265.22 & 0.0144 & 297.44 & 9.921 & 0.490\\
\bottomrule
\end{tabular}
\end{table}

\FloatBarrier

\subsection{Local oxygen sensitivity at matched reactor states}

To isolate the immediate effect of DO, we calculated carbon uptake twice for each daily snapshot of R3 and R4 (days 245--608).

For each reactor, we first used its state at the start of the day in the 2.2 run. We then replaced only its DO with the value recorded at the same time in the 2.0 run. We repeated the calculation with the runs reversed, holding temperature, biomass and all other concentrations fixed within each pair.

We summed aerobic uptake of fermentable substrate and acetate (processes 5--6) and their uptake for denitrification (processes 7--14), weighting each reactor by volume. At local DO $S$, the respective rate multipliers are $S/(K+S)$ and $K/(K+S)$, with $K=0.2$\,mg\,O$_2$\,L$^{-1}$.

\begin{table}[ht!]
\centering\small
\caption{Mean uptake in R3 and R4 (kg COD\,d$^{-1}$) at 364 daily snapshots per influent. The column headings identify the source run for local DO, not the local concentration.}
\label{tab:uptake}
\begin{tabular}{@{}llrrrr@{}}
\toprule
 & Other states & \multicolumn{2}{c}{Aerobic uptake} & \multicolumn{2}{c}{Denitrifying uptake}\\
\cmidrule(lr){3-4}\cmidrule(l){5-6}
Influent & setpoint & 2.2 & 2.0 & 2.2 & 2.0\\
\midrule
Original & 2.2 & 173.65 & 153.15 & 1765.62 & 1779.35\\
 & 2.0 & 172.63 & 152.26 & 1754.41 & 1768.04\\
Enriched & 2.2 & 182.17 & 160.99 & 1771.77 & 1785.84\\
 & 2.0 & 181.06 & 160.02 & 1760.30 & 1774.25\\
\bottomrule
\end{tabular}
\end{table}

For the original influent in Table~\ref{tab:uptake}, with all other states from the 2.2 run, substituting local oxygen from the 2.0 run lowers aerobic uptake by $173.65-153.15=20.50$\,kg\,COD\,d$^{-1}$ and increases denitrifying uptake by $1779.35-1765.62=13.73$\,kg\,COD\,d$^{-1}$. All four rows show this pattern. More of the available carbon can therefore support nitrogen removal even as the external dose falls.

The rates include carbon from both the wastewater and the external dose. The annual simulations also capture subsequent biomass and controller responses, so this test cannot quantify the contribution of oxygen alone to annual carbon savings. 
\FloatBarrier

\section{Comparison of aeration strategies}
\label{sec:policies}
\subsection{Ammonium peaks and external carbon use}
In AD with upstream dosing, ABAC reduced five-minute ammonium peaks relative to a fixed DO setpoint of 1.5 (Fig.~\ref{fig:si_DO_episode} and Table~\ref{tab:si_short_peaks}). The comparison includes both the higher mean DO setpoint under ABAC and the timing of the increases.

With both influents, ABAC used less external carbon than a fixed DO setpoint of 2.0 but more than a fixed setpoint of 1.5 (Table~\ref{tab:oxygen}). Compared with the lower fixed setpoint, ABAC reduced N$_2$O emissions by 22.9\% with the original influent and 20.4\% with the enriched influent.

\subsection{Operating emissions and electricity use}
\label{si:outer_windows}

Table~\ref{tab:si_outer_windows} compares all three strategies over the main evaluation period and tracks the difference between ABAC and the lower fixed setpoint across periods.
ABAC reduced emissions during startup but increased them slightly over the remaining 581 days. In the final 364 days, the ranking depended on the influent.

\begin{table}[!htb]
\centering\small
\caption{Aeration strategies in AD with upstream dosing. Changes are relative to the fixed DO setpoint indicated in each panel.}
\label{tab:si_outer_windows}
\setlength{\tabcolsep}{4pt}
\begin{tabularx}{\textwidth}{@{}Xrrrr@{}}
\toprule
\multicolumn{5}{@{}l}{\textbf{A. Main evaluation period, relative to a fixed DO setpoint of 2.0}}\\
& \multicolumn{2}{c}{Original influent} & \multicolumn{2}{c}{Acetate-enriched influent}\\
\cmidrule(lr){2-3}\cmidrule(lr){4-5}
Quantity & Fixed 1.5 & ABAC & Fixed 1.5 & ABAC\\
\midrule
Mean DO setpoint & $1.500$ & $1.672$ & $1.500$ & $1.645$ \\
Aeration electricity use (\%) & $-7.67$ & $-4.30$ & $-7.51$ & $-4.75$ \\
Total electricity use (\%) & $-4.90$ & $-2.76$ & $-4.81$ & $-3.04$ \\
External carbon supply & $-79.56$ & $-41.25$ & $-72.10$ & $-45.12$ \\
Grid purchases & $-4.96$ & $-2.02$ & $-4.73$ & $-1.83$ \\
Direct N$_2$O & $+44.40$ & $+8.23$ & $+42.95$ & $+12.35$ \\
Iron supply & $-0.08$ & $-0.03$ & $+0.14$ & $+0.12$ \\
Net operating emissions & $-40.21$ & $-35.07$ & $-33.74$ & $-34.48$ \\
Savings offset by N$_2$O (\%) & $52.5$ & $19.0$ & $55.9$ & $26.3$ \\
\bottomrule
\end{tabularx}
\par\smallskip{\footnotesize\raggedright Mean DO setpoints are absolute values in mg\,O$_2$\,L$^{-1}$. Electricity changes are percentages. Emission changes are in t\,CO$_2$e using PA iron. The last row gives the share of savings from external carbon and grid purchases offset by extra N$_2$O.\par}
\par\medskip
\begin{tabularx}{\textwidth}{@{}Xrr@{}}
\toprule
\multicolumn{3}{@{}l}{\textbf{B. ABAC minus a fixed DO setpoint of 1.5 (t\,CO$_2$e per period)}}\\
Period & Original influent & Acetate-enriched influent \\
\midrule
Startup, $[0,28)$ & $-19.3/{-19.3}$ & $-22.9/{-22.8}$ \\
Post-startup, $[28,609)$ & $+2.01/{+2.17}$ & $+2.75/{+2.74}$ \\
Main, $[245,609)$ & $+5.14/{+5.24}$ & $-0.74/{-0.78}$ \\
Whole simulation, $[0,609)$ & $-17.3/{-17.2}$ & $-20.1/{-20.1}$ \\
\bottomrule
\end{tabularx}
\par\smallskip{\footnotesize\raggedright Each pair gives PA then IO. Negative values favor ABAC. The main evaluation period is part of the post-startup period.\par}
\end{table}

\FloatBarrier
\Needspace{10\baselineskip}
\section{Sensitivity and break-even analysis}
\label{sec:sensitivity}
\subsection{Sludge treatment and direct nitrous oxide emissions}
\label{si:multipliers}

We keep the recorded plant operation fixed and change the emissions assigned to it. For each pair, $\Delta G$ is the first case minus the second. A negative value favors the first case.

We express the difference as $\Delta G=A+nB+cC$. Here $A$ collects all other operating terms, $B$ is the difference in modeled N$_2$O emissions expressed as CO$_2$ equivalents, and $C$ is the difference in emissions from off-site sludge treatment at the reference factor. The multipliers $n$ and $c$ apply equally to both cases. We varied each from 0 to 2.

The upper panel of Table~\ref{tab:si_sensitivity} holds $n=1$. Moving from $c=0$ to $c=1$ adds off-site sludge treatment to operating emissions. With enriched influent, a fixed DO setpoint of 2.0 and PA iron, the AD minus DD difference changes from $+187.84$ to $-188.66$\,t\,CO$_2$e. The routes break even at $c_{\rm crit}=0.499$, about half the reference factor.

The lower panel holds $c=0$. Raising $n$ from 1 to 2 doubles the N$_2$O contribution. For the original influent with PA iron, lowering DO from 2.2 to 2.0 still saves 3.41\,t\,CO$_2$e at $n=2$. The saving vanishes at $n_{\rm crit}=2.319$.

\begin{table}[!htbp]
\centering\small
\caption{Changing the off-site sludge treatment factor (top) or N$_2$O factor (bottom) with upstream dosing.}
\label{tab:si_sensitivity}
\setlength{\tabcolsep}{4pt}
\begin{tabularx}{\textwidth}{@{}>{\raggedright\arraybackslash}Xrrr@{}}
\toprule
AD minus DD & $G_{op}$ & $G_{op}+G_{cake}^{ref}$ & $c_{crit}$ \\
\midrule
Original, DO 2.0 & $537.66/534.83$ & $224.97/222.14$ & $1.719/1.710$ \\
Original, DO 2.2 & $544.44/537.89$ & $234.63/228.09$ & $1.757/1.736$ \\
Original, ABAC & $516.41/523.38$ & $196.29/203.26$ & $1.613/1.635$ \\
Acetate-enriched, DO 2.0 & $187.84/239.20$ & $-188.66/{-137.30}$ & $0.499/0.635$ \\
Acetate-enriched, DO 2.2 & $202.16/253.13$ & $-171.74/{-120.77}$ & $0.541/0.677$ \\
Acetate-enriched, ABAC & $153.59/205.79$ & $-229.12/{-176.92}$ & $0.401/0.538$ \\
\midrule
DO 2.0 minus DO 2.2 & $G_{op}$, $n=1$ & $G_{op}$, $n=2$ & $n_{crit}$ \\
\midrule
Acetate factor 1.0 & $-14.13/{-14.17}$ & $-3.41/{-3.46}$ & $2.319/2.322$ \\
1.5 & $-15.88/{-15.91}$ & $-5.49/{-5.53}$ & $2.529/2.532$ \\
2.0 & $-14.92/{-14.94}$ & $-4.69/{-4.70}$ & $2.458/2.459$ \\
2.76 & $-14.82/{-14.78}$ & $-4.69/{-4.65}$ & $2.462/2.459$ \\
3.5 & $-11.88/{-11.79}$ & $-1.45/{-1.36}$ & $2.139/2.130$ \\
\bottomrule
\end{tabularx}
\par\smallskip{\footnotesize\raggedright Each pair gives PA then IO. Emissions are differences in t\,CO$_2$e. The final column gives the dimensionless multiplier at equal emissions. The lower panel uses AD only.\par}
\end{table}

\subsection{Sensitivity of the sludge route comparison}

The 5th to 95th percentile range for the global warming potential of N$_2$O is $267\pm124$ \citep{ipcc2025errata}, giving $n$ from $143/267$ to $391/267$ (approximately 0.54--1.46). Across the three paired aeration strategies with upstream dosing and PA iron, AD operating emissions remain higher than DD by 484--572\,t\,CO$_2$e for the original influent and 129--222\,t\,CO$_2$e for the enriched influent.

Including off-site sludge treatment ($c=1$) changes the comparison. With upstream dosing, AD emits more than DD for the original influent and less for the enriched influent throughout $n=0.5$--2. This holds for the main evaluation period, the period after startup and the whole run. With downstream dosing, AD emits less for both influents in the main evaluation period.

For operating emissions alone ($c=0$), with downstream dosing and PA iron, the AD minus DD difference across the N$_2$O global warming potential range in Section~\ref{sec:sensitivity} is 163.5--185.3\,t\,CO$_2$e for the original influent and 19.4--44.7 for enriched influent. Crediting AD exports at the mean DD purchase intensity would reduce the original and enriched gaps by 41.79 and 46.49\,t\,CO$_2$e, respectively. Only the latter exceeds its baseline gap of 32.06\,t\,CO$_2$e.

\subsection{Sensitivity of aeration strategies to nitrous oxide emissions}
Table~\ref{tab:policy_sensitivity} compares aeration strategies in AD with upstream dosing and PA iron. The break-even multiplier $n$ (Eq.~(4) of the main text) is reported only where the two strategies differ in N$_2$O emissions and the crossing is positive. For the reduction from 2.2 to 2.0, the $n$ column covers all five acetate levels, while the 1.6\% column uses only the original influent. In the remaining rows, both columns cover the original and acetate-enriched influents. The 1.6\% column sets the N$_2$O emission factor at the reference DO setpoint of 2.0 to the IPCC default \citep{ipcc2019refinement}. Each pair shares a multiplier to preserve the relative N$_2$O response.

\begin{table}[!htbp]\centering\small
\caption{Differences in operating emissions under two assumptions about nitrous oxide. Negative values favor the first strategy.}\label{tab:policy_sensitivity}
\begin{tabularx}{\linewidth}{@{}Xrr@{}}
\toprule
Change in operating emissions (t\,CO$_2$e) & $n\approx 0.54$--1.46 & 1.6\% reference (PA)\\
\midrule
Setpoint 2.0 minus 2.2 & $-20.7$ to $-7.0$ & $+232.4$ (original)\\
Setpoint 1.5 minus 2.0 & $-60.8$ to $-13.8$ & $+981.7$ to $+1016.4$\\
ABAC minus setpoint 2.0 & $-40.2$ to $-28.7$ & $+154.4$ to $+267.5$\\
ABAC minus setpoint 1.5 & $-14.9$ to $+21.9$ & $-827.2$ to $-748.8$\\
\bottomrule
\end{tabularx}\end{table}
At $n=2$, lowering the setpoint from 2.2 to 2.0 still saves emissions at all five acetate levels. The highest level comes closest to reversal ($n_{\rm crit}=2.13$--2.14). Lowering it from 2.0 to 1.5 breaks even at 0.11--0.13\%.

N$_2$O--N accounts for 0.03--0.09\% of incoming nitrogen across all 24 runs and 0.06--0.07\% in the AD reference runs (upstream dosing, fixed DO setpoint 2.0). For Fig.~8b we multiply each influent's exact reference factor by $n_{\rm crit}$.

\subsection{Break-even grid and carbon supply factors}
The break-even grid intensity depends on the emissions associated with supplying external carbon (main-text Fig.~8a). For each 52-week AD minus DD comparison,

\begin{equation}
 \Delta G(g,e)=\Delta G_{\mathrm{N_2O}}+\Delta G_{\mathrm{CH_4}}+\Delta G_{\mathrm{Fe}}^{s}+e\,\Delta M_C+g\,\Delta E_{\mathrm{imp}},
 \label{eq:si_breakeven}
\end{equation}
where $\Delta M_C$ is the difference in purchased carbon (kg COD) and $\Delta E_{\mathrm{imp}}$ the difference in electricity imports (kWh). The supply factors $e$ and $g$ are in kg\,CO$_2$e per kg COD and per kWh, respectively. Superscript $s$ identifies the iron product. All terms here are in kg\,CO$_2$e.
The N$_2$O, CH$_4$ and Fe terms are held at their simulated values, and the decomposition reproduces the reported $G_{\mathrm{op}}$ difference when $e=1.54/1.5$ and the time-varying grid term replaces $g\,\Delta E_{\mathrm{imp}}$.
The break-even intensity $g^\ast(e)$ solves $\Delta G(g^\ast(e),e)=0$. With an export credit at the same intensity, $\Delta E_{\mathrm{imp}}$ is replaced by $\Delta E_{\mathrm{imp}}-\Delta E_{\mathrm{exp}}$.
The break-even carbon factor $e^\ast$ solves the same equation with the reported time-varying grid term.

With upstream dosing across three aeration strategies and both iron products, the break-even grid intensity is 0.46 for the original influent and 0.23--0.28\,kg\,CO$_2$e\,kWh$^{-1}$ for enriched influent. Crediting exports lowers these values to 0.37--0.39 and 0.18--0.24\,kg\,CO$_2$e\,kWh$^{-1}$, respectively. At the reported grid intensities, emissions from the additional carbon supply would need to fall by 75--79\% and 51--69\%, respectively, to reach parity. Table~\ref{tab:si_dosing} gives the values for downstream dosing.

Dividing Eq.~(\ref{eq:si_breakeven}) at $\Delta G=0$ by the avoided purchases $-\Delta E_{\mathrm{imp}}$ gives $g^\ast$ as the sum of a carbon, an iron and an N$_2$O term per kWh (main-text Fig.~8c). Table~\ref{tab:si_decomposition} lists these terms for the four combinations of influent and dosing point at a fixed DO setpoint of 2.0. To test how far the dominance of the carbon term depends on the simulated N$_2$O level, we multiplied the N$_2$O emissions of both routes by a common factor $n$. The N$_2$O term equals the carbon term at $n=e\,\Delta M_C/\Delta G_{\mathrm{N_2O}}$. We express this factor as the N$_2$O emission factor of the AD run, $n\,\mathrm{EF}_{\mathrm{AD}}$, and also report $g^\ast$ when $\mathrm{EF}_{\mathrm{AD}}$ is scaled to the IPCC default of 1.6\%.

\begin{table}[htbp]
\centering\footnotesize
\caption{Terms of the break-even grid intensity per kWh of avoided purchases at a fixed DO setpoint of 2.0.}
\label{tab:si_decomposition}
\setlength{\tabcolsep}{3pt}
\begin{tabular}{@{}lllrrrrrrrrrr@{}}
\toprule
Influent & Dosing & Fe & $-\Delta E_{\mathrm{imp}}$ & Carbon & Fe & N$_2$O & $g^\ast$ & Carbon & EF$_{\mathrm{AD}}$ & $n$ & $n\,\mathrm{EF}_{\mathrm{AD}}$ & $g^\ast$ at\\
 & & & (GWh) & & & & & share (\%) & (\%) & & (\%) & 1.6\%\\
\midrule
Original & Upstream & PA & 1.66 & 0.422 & $-0.001$ & 0.041 & 0.462 & 91 & 0.067 & 10.3 & 0.69 & 1.40 \\
Original & Upstream & IO & 1.66 & 0.422 & $-0.003$ & 0.041 & 0.460 & 92 & 0.067 & 10.3 & 0.69 & 1.40 \\
Original & Downstream & PA & 1.63 & 0.213 & 0.017 & 0.014 & 0.245 & 87 & 0.040 & 14.8 & 0.59 & 0.80 \\
Original & Downstream & IO & 1.63 & 0.213 & 0.051 & 0.014 & 0.278 & 77 & 0.040 & 14.8 & 0.59 & 0.84 \\
Enriched & Upstream & PA & 1.72 & 0.203 & 0.016 & 0.028 & 0.247 & 82 & 0.063 & 7.2 & 0.45 & 0.94 \\
Enriched & Upstream & IO & 1.72 & 0.203 & 0.045 & 0.028 & 0.276 & 73 & 0.063 & 7.2 & 0.45 & 0.97 \\
Enriched & Downstream & PA & 1.70 & 0.120 & 0.020 & 0.016 & 0.156 & 77 & 0.050 & 7.5 & 0.38 & 0.65 \\
Enriched & Downstream & IO & 1.70 & 0.120 & 0.059 & 0.016 & 0.195 & 61 & 0.050 & 7.5 & 0.38 & 0.69 \\
\bottomrule
\end{tabular}
\par\smallskip{\footnotesize\raggedright Carbon, Fe, N$_2$O and $g^\ast$ in kg\,CO$_2$e per kWh of avoided purchases (AD minus DD). EF$_{\mathrm{AD}}$, N$_2$O--N emitted by the AD run as a share of influent nitrogen. $n$, factor on the N$_2$O emissions of both routes at which the N$_2$O term equals the carbon term.\par}
\end{table}

\Needspace{20\baselineskip}
\subsection{When does nitrous oxide offset aeration savings?}
\label{si:joint}

In Fig.~\ref{fig:joint}, each line crosses zero where the two aeration strategies have equal operating emissions. ABAC released more N$_2$O than a fixed DO setpoint of 2.0 but less than a fixed setpoint of 1.5. Scaling up N$_2$O emissions therefore favors the fixed setpoint in the first comparison and ABAC in the second.

For the original influent, lowering the DO setpoint from 2.2 to 2.0 saves 14.1\,t\,CO$_2$e at the simulated factor of 0.0666\% of incoming nitrogen. The saving vanishes at 2.319 times this factor, or about 0.154\% (Table~\ref{tab:si_sensitivity}).

\begingroup\setlength{\intextsep}{3pt}\begin{figure}[H]
\centering\small
\includegraphics[width=0.98\linewidth]{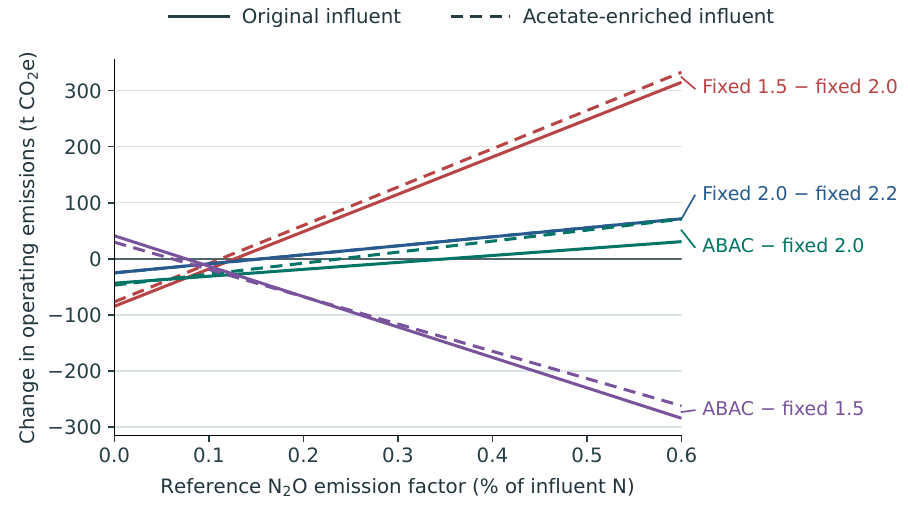}
\caption{Operating emissions for the first aeration strategy minus the second in AD with upstream dosing. All curves use PA iron. Solid lines show the original influent and dashed lines the acetate-enriched influent. The reference emission factor is the percentage of incoming nitrogen released as N$_2$O-N at a fixed DO setpoint of 2.0\,mg\,O$_2$\,L$^{-1}$. Negative values favor the first strategy.}
\label{fig:joint}
\end{figure}\endgroup

\clearpage
\section{Relative importance of operating decisions}
\label{si:control_leverage}

Both comparisons start from AD with upstream dosing and a fixed DO setpoint of 2.0. One switches to downstream dosing while retaining the setpoint. The other switches to ABAC while retaining upstream dosing (Table~\ref{tab:si_leverage}). No run combines downstream dosing with ABAC.

\begin{table}[!htbp]\renewcommand{\arraystretch}{1.24}
\centering\small
\caption{Change in operating emissions relative to the stated baseline (t\,CO$_2$e). Negative values indicate savings.}
\label{tab:si_leverage}
\setlength{\tabcolsep}{4pt}
\begin{tabularx}{\textwidth}{@{}>{\raggedright\arraybackslash}Xrr@{}}
\toprule
Change & Original & Acetate-enriched \\
\midrule
\multicolumn{3}{@{}l}{\bfseries A. Two alternatives to upstream dosing at a fixed DO setpoint of 2.0 in AD}\\
Downstream instead of upstream dosing (AD, setpoint 2.0) & $-367.8$ / $-306.3$ & $-155.9$ / $-140.6$ \\
ABAC instead of setpoint 2.0 (AD, R1) & $-35.1$ / $-35.1$ & $-34.5$ / $-34.3$ \\
\midrule
\multicolumn{3}{@{}l}{\bfseries B. Other comparisons, each with its own baseline}\\
AD instead of DD (setpoint 2.0, R1) & 537.7 / 534.8 & 187.8 / 239.2 \\
Setpoint 2.0 instead of 2.2 (AD, R1) & $-14.1$ / $-14.2$ & $-14.8$ / $-14.8$ \\
Setpoint 1.5 instead of 2.0 (AD, R1) & $-40.2$ / $-40.4$ & $-33.7$ / $-33.5$ \\
Acetate-enriched instead of original influent (AD, setpoint 2.0, R1) & \multicolumn{2}{c}{$-384.6$ / $-384.2$} \\
IO instead of PA Fe product (AD, setpoint 2.0, R1) & 122.7 & 123.2 \\
\midrule
\multicolumn{3}{@{}l}{\bfseries C. Effect of using the actual timing of grid purchases}\\
Purchase timing, AD (setpoint 2.0, R1) & $-1.58$ & $-1.50$ \\
Purchase timing, DD (setpoint 2.0, R1) & $-1.91$ & $-1.96$ \\

\bottomrule
\end{tabularx}
\par\smallskip{\footnotesize\raggedright R1 and R3 denote upstream and downstream dosing, respectively. Paired entries give PA then IO. The merged entry compares enriched with original influent. The IO minus PA row compares the two iron products. Purchase timing is independent of the iron product. Each row is a separate comparison.\par}
\end{table}
\FloatBarrier

\subsection{Carbon dosing point and ABAC}
For the original influent with PA iron, the two savings give $367.8/35.1\approx10.5$. Unrounded values give 10.49 (PA) and 8.72 (IO) for the original influent and 4.52 (PA) and 4.10 (IO) for enriched influent. The denominator includes the lower mean DO setpoint under ABAC. The ratios describe the two alternatives starting with upstream dosing and cannot be applied to a plant already using downstream dosing. 

\subsection{Timing of electricity purchases}
We held total purchases fixed and compared their actual emissions with purchases valued at the window mean of 0.1376\,kg\,CO$_2$e\,kWh$^{-1}$. Multiplying purchased electricity by the difference between the purchase-weighted intensity and this mean gives the timing effect. A negative value means that purchases tended to occur in cleaner periods.

Purchase-weighted intensities were 0.125 for AD and 0.136\,kg\,CO$_2$e\,kWh$^{-1}$ for DD. AD exports occurred at 0.142\,kg\,CO$_2$e\,kWh$^{-1}$ and receive no credit.

\section{Control functions and coordination}
\label{si:control_functions}

\subsection{Replacing feedback loops with constant actions}
\label{si:substitution}
We tested what four feedback loops contribute by replacing each with a constant action in AD with upstream dosing and a fixed DO setpoint of 2.0 (Table~\ref{tab:si_substitution}). Each test ran for 14 days from the plant state saved on day 239 or day 395 of the corresponding year-long simulation. These states were saved in an earlier set of simulations with a different return-sludge controller. At the start of each window, all controllers were switched to those of Section~\ref{sec:si_control}, and every variant in a window started from the same state. Each constant equaled the time-weighted mean action of the same loop in a separate 14-day run with all loops active (days 277--290), so no data from the test windows set the constants. Only the replaced loop changed. The iron feedforward remained active when the TP feedback was replaced. Treatment criteria are those of Section~\ref{sec:si_events}.

A constant air supply met the criteria in the first window, but daily mean ammonium exceeded 4\,mg\,N\,L$^{-1}$ on days 402--404 with both influents. N$_2$O emissions rose about sixfold, and operating emissions increased in three of the four windows. The constant carbon dose, taken for each influent from its own run with all loops active, under-dosed the original influent: between days 395 and 409, mean TN reached 10.28\,mg\,N\,L$^{-1}$ and removal 79.5\%, missing both alternatives of the TN criterion. With enriched influent it over-dosed, using 2.7--3.0\,t\,COD more than feedback and adding 2.7--2.9\,t\,CO$_2$e in 14 days. A constant internal recycle met all criteria and reduced grid purchases, but N$_2$O increased and operating emissions rose by 0.12--0.68\,t\,CO$_2$e. A constant TP correction met all criteria while using 8--103\,kg more iron and lowering effluent TP. A failed test shows that this constant could not replace the loop under these loads, not that every fixed action would fail.

\begin{table}[!htbp]
\centering\footnotesize
\caption{Replacing one feedback loop with a constant action for 14 days (AD, upstream dosing, fixed DO setpoint of 2.0).}
\label{tab:si_substitution}
\setlength{\tabcolsep}{3pt}
\begin{tabularx}{\textwidth}{@{}>{\raggedright\arraybackslash}Xcrrrrrrr@{}}
\toprule
Loop replaced & Met & NH$_4$-N & TN & TN rem. & Carbon & N$_2$O & Fe & $G_{\mathrm{op}}$ \\
 & & mg\,L$^{-1}$ & mg\,L$^{-1}$ & \% & t\,COD & kg & kg & t\,CO$_2$e \\
\midrule
\multicolumn{9}{@{}l}{\emph{Original influent, days 239--252}}\\
None (reference) & yes & 2.51 & 9.98 & 82.2 & 23.54 & 12.0 & 2444 & 30.77 \\
DO (constant air supply) & yes & 3.42 & 9.37 & 83.3 & 7.00 & 76.9 & 2808 & 30.49 \\
TN (constant carbon dose) & yes & 2.51 & 10.35 & 81.5 & 21.09 & 12.0 & 2475 & 28.28 \\
NO$_x$ (constant internal recycle) & yes & 2.50 & 9.97 & 82.2 & 23.27 & 13.6 & 2445 & 30.89 \\
TP (constant correction) & yes & 2.51 & 9.98 & 82.2 & 23.54 & 12.0 & 2478 & 30.80 \\
\addlinespace
\multicolumn{9}{@{}l}{\emph{Original influent, days 395--408}}\\
None (reference) & yes & 1.50 & 9.92 & 80.2 & 23.24 & 15.7 & 2597 & 31.27 \\
DO (constant air supply) & no & 5.15 & 9.48 & 81.1 & 12.26 & 79.8 & 2574 & 36.54 \\
TN (constant carbon dose) & no & 1.53 & 10.28 & 79.5 & 21.09 & 15.8 & 2631 & 29.09 \\
NO$_x$ (constant internal recycle) & yes & 1.47 & 9.93 & 80.2 & 23.14 & 16.7 & 2596 & 31.42 \\
TP (constant correction) & yes & 1.50 & 9.92 & 80.2 & 23.24 & 15.7 & 2605 & 31.27 \\
\addlinespace
\multicolumn{9}{@{}l}{\emph{Acetate-enriched influent, days 239--252}}\\
None (reference) & yes & 2.50 & 10.04 & 82.1 & 7.83 & 11.3 & 2600 & 14.53 \\
DO (constant air supply) & yes & 3.51 & 8.44 & 84.9 & 0.60 & 79.2 & 2405 & 24.13 \\
TN (constant carbon dose) & yes & 2.50 & 9.58 & 82.9 & 10.85 & 11.2 & 2393 & 17.38 \\
NO$_x$ (constant internal recycle) & yes & 2.49 & 10.04 & 82.1 & 8.06 & 13.1 & 2572 & 15.16 \\
TP (constant correction) & yes & 2.50 & 10.04 & 82.1 & 7.83 & 11.3 & 2703 & 14.63 \\
\addlinespace
\multicolumn{9}{@{}l}{\emph{Acetate-enriched influent, days 395--408}}\\
None (reference) & yes & 1.39 & 9.95 & 80.2 & 8.11 & 14.3 & 2752 & 15.59 \\
DO (constant air supply) & no & 5.48 & 9.18 & 81.7 & 1.45 & 80.8 & 2578 & 25.71 \\
TN (constant carbon dose) & yes & 1.47 & 9.65 & 80.8 & 10.85 & 14.5 & 2638 & 18.29 \\
NO$_x$ (constant internal recycle) & yes & 1.37 & 9.97 & 80.1 & 8.55 & 15.4 & 2731 & 16.27 \\
TP (constant correction) & yes & 1.39 & 9.95 & 80.2 & 8.11 & 14.3 & 2822 & 15.66 \\
\bottomrule
\end{tabularx}
\par\smallskip{\raggedright Met: all daily and interval criteria met. NH$_4$-N: maximum daily mean. TN: mean concentration; TN rem.: removal over the window. N$_2$O in kg N$_2$O. $G_{\mathrm{op}}$: operating emissions with PA iron. Days 239--252 and 395--408.\par}
\end{table}

\subsection{Timing of the extra resources under ABAC}
\label{si:abac_timing}
Over the main evaluation period, ABAC used 37.3 and 26.3\,t\,COD more external carbon and 49.2 and 40.3\,MWh more electricity than a fixed DO setpoint of 1.5 with the original and enriched influent, respectively. We grouped the five-minute steps by the ammonium concentration in R7 under ABAC, using the 0.8\,mg\,N\,L$^{-1}$ reference of the outer loop as the boundary, and summed the differences between the two simulations over the same steps (Table~\ref{tab:si_abac_timing}).

Most of the extra electricity was used in the 12--13\% of the time when ammonium exceeded 0.8\,mg\,N\,L$^{-1}$. Most of the extra carbon was dosed when ammonium was below this value. Of the extra carbon, 4.8 and 3.7\,t\,COD were dosed while the ABAC setpoint had returned to 1.5, the setpoint of the comparison. The TN controller responds to effluent TN after the carbon has passed through the reactors, and the two simulations differed in biomass and controller states. These amounts are therefore not carbon that coordination would save. They show that a change in one loop raised resource use in another loop at a later time.

\begin{table}[!htbp]
\centering\small
\caption{ABAC minus a fixed DO setpoint of 1.5 over the main evaluation period, grouped by ammonium in R7 under ABAC.}
\label{tab:si_abac_timing}
\begin{tabular}{@{}lrrrr@{}}
\toprule
 & \multicolumn{2}{c}{Original influent} & \multicolumn{2}{c}{Enriched influent}\\
\cmidrule(lr){2-3}\cmidrule(lr){4-5}
NH$_4$-N in R7 (mg\,N\,L$^{-1}$) & $\le 0.8$ & $>0.8$ & $\le 0.8$ & $>0.8$ \\
\midrule
Share of time (\%) & 86.6 & 13.4 & 88.4 & 11.6 \\
Extra electricity demand (MWh) & 9.35 & 39.85 & 8.09 & 32.23 \\
Share of extra electricity (\%) & 19.0 & 81.0 & 20.1 & 79.9 \\
Extra external carbon (t\,COD) & 28.26 & 9.06 & 20.44 & 5.83 \\
Share of extra carbon (\%) & 75.7 & 24.3 & 77.8 & 22.2 \\
\bottomrule
\end{tabular}
\par\smallskip{\footnotesize\raggedright AD with upstream dosing, days 245--608. Differences are summed over the same five-minute steps in both simulations. \par}
\end{table}
\FloatBarrier

\clearpage\phantomsection